\documentclass[
  aps,
  prx,
  reprint,
  superscriptaddress,
  amsmath,
  amssymb
]{revtex4-2}

\usepackage[T1]{fontenc}
\usepackage[utf8]{inputenc}
\usepackage{graphicx}
\usepackage{bm}
\usepackage{amsthm}
\usepackage{tikz}
\usepackage{booktabs}
\usetikzlibrary{arrows.meta,calc,positioning,decorations.pathreplacing}
\usepackage[hidelinks]{hyperref}
\graphicspath{{figures/}}

\theoremstyle{plain}
\newtheorem{mainresult}{Theorem}
\theoremstyle{plain}
\newtheorem{theorem}{Theorem}[section]
\newtheorem{lemma}[theorem]{Lemma}
\newtheorem{proposition}[theorem]{Proposition}

\theoremstyle{definition}

\theoremstyle{remark}

\theoremstyle{plain}
\newcommand{\restatedname}{}
\newtheorem*{restatedthm}{\restatedname}
\newenvironment{restated}[2]
  {\renewcommand{\restatedname}{Theorem~\ref*{#1}}%
   \begin{restatedthm}[#2]}
  {\end{restatedthm}}

\DeclareMathOperator{\Tr}{Tr}
\DeclareMathOperator{\spec}{spec}
\newcommand{\id}{\mathrm{id}}
\newcommand{\ii}{\mathrm{i}}
\newcommand{\Lcal}{\mathcal{L}}
\newcommand{\Hcal}{\mathcal{H}}
\newcommand{\Dcal}{\mathcal{D}}
\newcommand{\norm}[1]{\left\lVert #1 \right\rVert}
\newcommand{\abs}[1]{\left\lvert #1 \right\rvert}
\newcommand{\ket}[1]{\lvert #1\rangle}
\newcommand{\bra}[1]{\langle #1\rvert}

\DeclareMathOperator{\ev}{ev}

\begin{document}

\title{Undecidability of rapid-mixing and stability in open quantum many-body systems}

\author{Suyang Lin}
\email[Contact author: ]{sl5549@princeton.edu}
\affiliation{Department of Physics, Princeton University, Princeton, New Jersey 08544, USA}
\affiliation{Department of Physics, University of Science and Technology of China, Hefei 230026, China}

\date{\today}

\begin{abstract}

We ask whether a single algorithm can decide if a family of local
Lindbladians mixes rapidly, and whether this rapid mixing is stable
against weak local perturbations. We show that both questions are
undecidable, even for families that are promised to have a unique
stationary state. For rapid mixing, we construct purely dissipative,
translation-invariant families with a unique pure stationary state and
a uniform Liouvillian gap. In two dimensions, with nearest-neighbor
interactions and open or periodic boundaries, a finite obstruction to
Wang tiling becomes a local erasure source. In one dimension, with a
fixed onsite dimension, a finite rewriting certificate of the word
problem becomes a local completion channel. A certificate gives
relaxation in a time logarithmic in the system size; without one,
relaxation must enter from the boundary and takes a time linear in the
linear system size. For stability, we construct one-dimensional
families with a fixed onsite dimension that are strongly rapidly mixing
for every input, and show that it is undecidable whether they remain
rapidly mixing under all local Lindblad perturbations within a radius
independent of the system size. This construction relies on a cascaded
quantum model with strongly non-normal dynamics. To prove stability, we
use quantum Wasserstein costs and update matrices to show that uniform
local decay stabilizes rapid mixing. These results reveal the
algorithmic complexity of rapid mixing and of its robustness.
\end{abstract}

\maketitle

\section{Introduction}
\label{sec:introduction}

A central problem in many-body physics is to understand stable phases.
A phase is stable if its emergent many-body behavior is robust against
the local noise and perturbations that are unavoidable in experiments.

For isolated quantum many-body systems with local interactions, gapped
ground states provide a natural setting for studying stable phases.
Along a smooth path of local Hamiltonians, a spectral gap above the
ground-state sector allows the ground-state sectors to be connected by
quasi-local unitary transformation, preserving their
phase~\cite{HastingsWen2005,Bachmann2012}.
Under suitable additional assumptions, the gap itself is also stable
against sufficiently weak local
perturbations~\cite{Bravyi2010,Michalakis2013}.
Once a system interacts with an environment, however, the Hamiltonian
framework no longer describes its full dynamics, and one must turn
to the theory of open quantum systems. Under the Markovian
approximation, the reduced dynamics is generally described by a
Lindbladian~\cite{Gorini1976,Lindblad1976}.
Although Lindbladian dynamics can exhibit rich long-lived transient
behavior, including metastable phases~\cite{Macieszczak2016,Rose2016}
and topological metastability~\cite{Flynn2021,Flynn2023}, we focus on the long-time limit and the stationary states, or fixed points, of the Lindbladian as the definition of phase in quantum open systems here.
These states can be mixed states and can exhibit many-body behavior with
no ground-state counterpart, such as intrinsically mixed topological
order~\cite{WangWuWang2025,SohalPrem2025,EllisonCheng2025}. Such possibilities have attracted
growing interest in phases of open quantum
systems~\cite{Coser2019,Sang2024,MaTurzillo2025,EllisonCheng2025}.

Despite the rich properties of mixed-state phases, establishing
their stability remains challenging. Lindbladians are generally
non-normal, which can lead to strong system-size dependence in
long-time dynamics and singular behavior in the thermodynamic
limit~\cite{Haga2021,MoriShirai2020}.
To obtain a condition for the stability, the Liouvillian gap is a direct analog of the Hamiltonian spectral
gap. However, it may be unstable under local perturbations,
and Liouvillian gap alone does not guarantee the
stability of stationary-state properties~\cite{Rakovszky2024,Bardyn2013,Budich2015}.
These difficulties have motivated the search for criteria that
ensure the stability of stationary-state phases.
An important early result~\cite{Lucia2015,Cubitt2015} establishes
that rapid mixing, together with a unique stationary state,
protects local observables and correlation functions against
local perturbations. This supports the intuition that faster
state preparation can favor stability.
Understanding mixing times is therefore important for studying
the stability of phases in open systems. This connection also
appears in recent approaches to defining phases of open
systems~\cite{Coser2019,Rakovszky2024}.

Beyond its relevance to phases of open systems, rapid mixing
provides quantitative bounds on the time required to prepare
quantum many-body states, with applications to quantum simulation
and quantum computation~\cite{Verstraete2009}.
Recent work has made substantial progress in estimating the
efficiency of Gibbs-state
preparation~\cite{Chen2023Gibbs,Chen2025Thermal,Rouze2026}.
When mixing time is itself regarded as a physical property,
a natural question is whether it is stable against noise.
Recent work~\cite{Montana2026} shows that rapid mixing can be
destroyed by arbitrarily weak local perturbations. This motivates
the search for criteria for the stability of rapid mixing and
for understanding whether state-preparation efficiency estimates
remain reliable in the presence of noise.

Determining whether a system exhibits rapid mixing, and whether this property is stable under perturbations, is challenging. For particular models, one may be able to prove
rapid mixing and its stability. In seeking general criteria,
however, we must ask how broadly such criteria can apply.
More precisely, how broad a class of Lindbladian families admits
a single algorithm that terminates after finitely many steps
and determines whether rapid mixing holds and whether it is
stable? This question connects the scope of general physical
criteria to undecidability in physics~\cite{PeralesEceiza2025}.
A major advance in this direction is the proof that the
spectral-gap problem for local, translation-invariant
Hamiltonians is undecidable~\cite{CubittGap2015}.

Thus, in this paper, we study the complexity of rapid-mixing and its stability. We show not only that rapid mixing is
undecidable for local Lindbladian families, but also that
its perturbative stability can be undecidable even when
the unperturbed dynamics is guaranteed to mix rapidly.
This demonstrates an algorithmic obstruction to determining
the robustness of an already established physical property.
We expect these results to inform future work on the complexity
of preparing quantum states with Lindbladians, the definition
of stable phases in open systems, and the robustness of
algorithmic efficiency.

\section{Main results}
\label{sec:mainresults}

\subsection{Decision problems and reductions}
\label{sec:reductions}

To clarify the meaning of these results, we briefly introduce the notion of a decision problem and the basic strategy for proving undecidability in physical systems. Let $A$ be a set of finitely encoded inputs and let
$P:A\to\{0,1\}$ be a predicate. The decision problem $(A,P)$ asks
whether $P(x)=1$ for a given input $x\in A$. The problem is decidable
if there is a single algorithm that, for every $x\in A$, halts after
finitely many steps and returns $P(x)$.

To prove that a physical decision problem is undecidable, we construct
a computable reduction from a problem $(A,P)$ that is known to be
undecidable. Let $A_{\mathrm{phys}}$ be a set of finitely specified
physical systems, and let
$P_{\mathrm{phys}}:A_{\mathrm{phys}}\to\{0,1\}$ encode the physical
property of interest. A reduction is a map
$f:A\to A_{\mathrm{phys}}$ that can be computed in finitely many steps
for every input and satisfies
\begin{equation}
    P_{\mathrm{phys}}\bigl(f(x)\bigr)=P(x)
    \qquad \text{for every } x\in A.
    \label{eq:reduction}
\end{equation}
If the physical problem were decidable, one could decide $(A,P)$ by
first computing $f(x)$ and then applying the physical decision
algorithm. This contradicts the undecidability of $(A,P)$, so the
physical problem is undecidable as well.
In practice, $A_{\mathrm{phys}}$ is usually a specific class contained in
the larger class we want to study, and undecidability for
$A_{\mathrm{phys}}$ implies undecidability for the larger class. However,
this does not mean that the more constrained the specific class is, the
stronger the result is. The point is that, if the specific class has an
extra property $P'$, then we do not learn anything about the decidability
for inputs with the property $\neg P'$. If this extra property is strong,
the proof is not helpful for most of the physical inputs we care about.
So, in evaluating a reduction, besides checking that the specific class
belongs to the larger class we care about, its extra properties should
be examined carefully. Thus, constructing a reasonable reduction with clear physical meaning is the key step.

\subsection{Main results}
\label{sec:theorems}

We state our results informally here; precise statements are given in
Secs.~\ref{sec:rapid-mixing} and~\ref{sec:stability}. Throughout,
``gapped'' means that the Liouvillian gap is bounded below uniformly in the system size.

\begin{mainresult}[Rapid mixing in two dimensions]
\label{thm:2d}
Consider families of local Lindbladians on two-dimensional lattices with either periodic or open boundary conditions (PBC or OBC), finite onsite dimension, fixed interaction range, and translation-invariant bulk interactions.
Suppose that each finite system has a unique stationary state and that the family has a uniform Liouvillian gap.
It is undecidable whether a given family in this class is rapidly mixing.
\end{mainresult}

\begin{mainresult}[Rapid mixing in one dimension]
\label{thm:1d}
Consider families of local Lindbladians on one-dimensional chains with OBC, fixed onsite dimension, finite interaction range, and translation-invariant bulk interactions.
Suppose that each finite system has a unique stationary state and that the family has a uniform Liouvillian gap.
It is undecidable whether a given family in this class is rapidly mixing.
\end{mainresult}

\begin{mainresult}[Stability of rapid mixing]
\label{thm:stability}
Consider rapidly mixing families of local Lindbladians on one-dimensional chains with OBC, fixed onsite dimension, and finite interaction range.
Suppose that each finite system has a unique stationary state.
It is undecidable whether there exists a perturbation radius, independent of system size, such that rapid mixing persists under every local Lindblad perturbation within this radius.
\end{mainresult}

For each input, the onsite dimension and interaction range are finite and independent of system size. When either quantity is called "fixed," a single constant bound applies to all inputs, ruling out the complexity coming from these input-dependent freedoms. Table~\ref{tab:results} summarizes the three results.

\begin{table*}[t]
\caption{Summary of the main results. }
\label{tab:results}
\begin{ruledtabular}
\begin{tabular}{lllll}
Result & Geometry & Fixed & Property & Reduced from \\
\colrule
Theorem~\ref{thm:2d} & 2D, periodic or open & interaction range
  & rapid mixing & Wang tiling \\
Theorem~\ref{thm:1d} & 1D, open & onsite dimension
  & rapid mixing & word problem \\
Theorem~\ref{thm:stability} & 1D, open & onsite dimension
  & stability of rapid mixing & word problem \\
\end{tabular}
\end{ruledtabular}
\end{table*}

It should be noted that analyzing a Lindbladian at a fixed system size does not by itself establish rapid mixing, which requires a mixing bound with size-independent constants for the entire family. Thus, finite-size computability does not rule out the undecidability of rapid mixing.

\paragraph*{Outline.}
Section~\ref{sec:framework} fixes the notation, defines rapid mixing,
the Wang tiling problem, and the word problem, and gives an overview of
the proofs. Section~\ref{sec:rapid-mixing} proves
Theorems~\ref{thm:2d} and~\ref{thm:1d}, and Sec.~\ref{sec:stability}
proves Theorem~\ref{thm:stability}. Technical details are collected in
the appendices.

\section{Framework and definitions}
\label{sec:framework}

In this section, we fix the notation and give precise definitions of
rapid mixing, the Wang tiling problem, and the word problem, which serve
as the starting points of our reductions.

\subsection{Basic notation}
\label{sec:formalframework}
Let $\Lambda_L$ be a chain or a square with $N=|\Lambda_L|$
physical sites and Hilbert space $\Hcal_L=(\mathbb C^d)^{\otimes N}$.
We consider time-independent Lindblad dynamics~\cite{Gorini1976,Lindblad1976},
\begin{equation}
 \begin{aligned}
 \Lcal_L(\rho)&=-\ii[H_L,\rho]+\sum_\alpha\Dcal[J_\alpha](\rho),\\
 \Dcal[J](\rho)&=J\rho J^\dagger-\tfrac12\{J^\dagger J,\rho\},
 \end{aligned}
 \label{eq:generator}
\end{equation}
with $H_L=H_L^\dagger$, $\hbar=1$.
Write $\Phi_{L,t}=e^{t\Lcal_L}$ for the completely positive,
trace-preserving (CPTP) semigroup. When its stationary state
$\sigma_L$ is unique, define
\begin{align}
 d_L(t)&:=\sup_\rho\tfrac12\norm{\Phi_{L,t}(\rho)-\sigma_L}_1,
 \label{eq:distance}\\
 t_{\rm mix}^{(L)}(\epsilon)&:=\inf\{t\ge0:d_L(t)\le\epsilon\}.
\end{align}
The supremum is over all initial density operators, $0<\epsilon<1$.
The family is strongly rapidly mixing if
\begin{equation}
 d_L(t)\le C N^a e^{-\gamma t},
 \qquad C,a,\gamma>0\ \text{independent of }N,t,
 \label{eq:srm}
\end{equation}
which implies logarithmic mixing at fixed accuracy.
The Liouvillian gap, on the full operator space, is
\begin{equation}
 \Delta_L:=\min_{\substack{\lambda\in\spec(\Lcal_L)\\\lambda\ne0}}
                 [-\operatorname{Re}\lambda].
\end{equation}

For operators, we use the trace norm
$\norm{X}_1:=\Tr\sqrt{X^\dagger X}$ and the operator norm
$\norm{X}_\infty:=\sqrt{\lambda_{\max}(X^\dagger X)}$, where $\lambda_{\max}(A)$ is the largest eigenvalue of $A$.
For a linear superoperator $\mathcal F$, define
\begin{equation}
 \begin{aligned}
 \norm{\mathcal F}_{1\to1}
 &:=\sup_{X\ne0}\frac{\norm{\mathcal F(X)}_1}{\norm{X}_1},\\
 \norm{\mathcal F}_\diamond
 &:=\sup_R\norm{\mathcal F\otimes\id_R}_{1\to1},
 \end{aligned}
 \label{eq:norms}
\end{equation}
where $R$ ranges over finite-dimensional reference systems
and $\id_R$ is the identity map.
For vectors and matrices, instead use
\begin{equation}
 \norm{v}_{\ell^1}:=\sum_a|v_a|,
 \qquad
 \norm{M}_{\ell^1\to\ell^1}:=\max_b\sum_a|M_{ab}|.
 \label{eq:vecnorms}
\end{equation}

\subsection{Two source problems}
\label{sec:sources}
Let $\mathcal T$ be a finite nonempty Wang alphabet. Each element of
$\mathcal T$ has four components and corresponds to a tile with four
edges, each edge carrying a natural number as its label. The algorithmic question in Wang tiling is whether there exists a single algorithm that, given any finite tile set $\mathcal T$, decides in finitely many steps whether $\mathcal T$ can tile the plane $\mathbb Z^2$ under the edge-matching rule: adjacent tiles must carry identical labels on their shared edge. A natural conjecture, originally proposed by Wang~\cite{Wang1961}, is that every tile set admitting a plane tiling also admits a periodic one. If true, this would make the tiling problem decidable~\cite{Robinson1971}. This
guess is correct for tilings in 1D because of the pigeonhole principle,
but it fails in 2D: there are alphabets that tile $\mathbb Z^{2}$ only
aperiodically~\cite{JeandelRao2021}. This aperiodic
structure is important for our reduction in the 2D PBC case, where it
keeps the stationary state of the Lindbladian unique, and it makes a direct extension to the 1D PBC case harder.
We therefore explicitly use the product alphabet $\mathcal B=\mathcal T\times\mathcal A$, whose legal plane tilings, whenever they exist, are necessarily aperiodic. This property is enforced by the fixed tileable aperiodic alphabet $\mathcal A$~\cite{Robinson1971,JeandelRao2021}, making the role of aperiodicity explicit in the construction.

The rigorous description of the Wang tiling problem, and an important
equivalent description, are as follows.
Write $\mathsf P_R(\mathcal T)$ for the set of internally
matching patterns on $Q_R=\{0,\ldots,R-1\}^2$, and
$\Omega(\mathcal T)$ for the set of matching configurations on
$\mathbb Z^2$. The decision problem asks whether there is a universal
algorithm that, given any alphabet $\mathcal T$, tells in finitely many
steps whether $\Omega(\mathcal T)\ne\varnothing$ and it is undecidable
\cite{Berger1966,Robinson1971}. Moreover, an equivalent statement is
\begin{equation}
 \Omega(\mathcal T)=\varnothing
 \quad\Longleftrightarrow\quad
 \exists R<\infty:\mathsf P_R(\mathcal T)=\varnothing.
 \label{eq:compactness}
\end{equation}
This statement provides the intuition that the two answers of the
decision problem correspond to a finite defect and to a plane without
defects. Here, a defect is an unmatched edge on the square lattice. This
intuition is important for our proof.

Since the tiling problem in 1D is decidable, we use another
"string-like" undecidable problem as our source in 1D. To keep the
alphabet explicit, we do not use Turing machines, and choose the word
problem as the source for the 1D case.

Fix a finitely presented group
\begin{equation}
 \mathsf G=\langle a_1,\ldots,a_q\mid r_1,\ldots,r_s\rangle,
\end{equation}
where the $a_i$ are generators and each relator $r_j$ is
required to represent the identity element $e$.
For example, the relator $a_1^2$ imposes $a_1^2=e$.
Let $\Sigma=\{a_1^{\pm1},\ldots,a_q^{\pm1}\}$ and let
$\Sigma^*$ denote the set of finite words over $\Sigma$,
including the empty word $\varepsilon_{\mathrm w}$.
For an input word $\omega\in\Sigma^*$, write
$\operatorname{ev}(\omega)$ for the group element it represents.

The word problem asks whether $\operatorname{ev}(\omega)=e$.
For suitable fixed finitely presented groups, this problem
is undecidable: no single algorithm halts and answers
correctly for every input word~\cite{Novikov1955,Boone1959}.
Such a group can already be chosen with only three generators
and nine relators~\cite{KegelLiRen2026}.

More rigorous statement is as follows. A legal rewrite inserts or deletes $aa^{-1}$ or $r_j^{\pm1}$
inside an arbitrary surrounding word, where $a\in\Sigma$
and $j=1,\ldots,s$. Write $u\leftrightarrow v$ for one
such step. The key equivalence is~\cite{McCool1969}
\begin{equation}
 \begin{gathered}
 \operatorname{ev}(\omega)=e
 \\
 \Longleftrightarrow
 \\
 \exists\,K\in\mathbb N_0:\quad
 \omega=\omega_0\leftrightarrow\cdots
 \leftrightarrow\omega_K=\varepsilon_{\mathrm w},
 \end{gathered}
 \label{eq:word-finite-certificate}
\end{equation}
where $\mathbb N_0=\{0,1,\ldots\}$ and every intermediate
word belongs to $\Sigma^*$.
Thus equality to the identity has a finite rewriting
certificate. Once chosen, its number of steps and maximum
intermediate word length are finite constants independent
of the physical system size, playing the role of the finite
obstruction scale in the tiling reduction.

\subsection{Overview of the proofs}
\label{sec:strategy}

With these definitions, we now outline the three reductions. The
general lemmas and the precise statements are given in
Secs.~\ref{sec:rapid-mixing} and~\ref{sec:stability}.

\paragraph*{Theorems~\ref{thm:2d} and~\ref{thm:1d}.}
In both source problems, one of the two answers has a finite
certificate. A set of Wang tiles that cannot tile the plane has a
finite square that cannot be tiled consistently, by
Eq.~\eqref{eq:compactness}. A word that equals the identity in
$\mathsf G$ has a finite sequence of insertions and deletions of
relators that proves it (Sec.~\ref{sec:sources}). We encode such a certificate as
a local defect in a purely dissipative dynamics, which acts as a local
source of relaxation: a local erasure source in two dimensions, and a
local completion channel in one dimension.
\begin{itemize}
\item If a certificate exists, then near every site a relaxation source
  either is already present or can be created by a bounded number of
  local updates. In two dimensions, every square of a fixed size contains
  an erased site or a mismatched edge; in one dimension, the erasure source on every site will
  be generated after finite step update and every site therefore relaxes in a time
  independent of the system size, and the family is rapidly mixing.
\item If no certificate exists, there is an initial state with no
  relaxation source in the bulk. In two dimensions, it is a patch of a
  plane tiling. With open boundaries, its mismatches can only sit at the
  boundary; on a torus, they must sit on the seam of lattice because of
  the aperiodic construction. In one dimension, no completion can ever occur in finite time, so
  erasure enters only at the two ends. In both cases erasure must travel
  a distance proportional to the linear size, and so does the mixing
  time.
\end{itemize}

\paragraph*{Theorem~\ref{thm:stability}.}
This result uses two mechanisms. First, sufficiently strong
local dissipation can stabilize rapid mixing~\cite{Montana2026}.
For our construction, we establish stability by combining
uniform local decay with bounds on the evolution of quantum
Wasserstein costs, using update
matrices~\cite{DePalma2021,Bakshi2025}.
Second, the cascaded dynamics of Sec.~\ref{sec:cascade}
is non-normal. Arbitrarily weak local feedback connecting
the endpoints of a long folded chain creates slow modes.
With the chosen chain lengths and replication, these modes
destroy strong rapid mixing, although the unperturbed family
remains strongly rapidly mixing.

The reduction from the word problem of Sec.~\ref{sec:sources}
selects between these mechanisms. A controller layer uses
local rewriting rules adapted from Theorem~\ref{thm:1d} and the controlled layer is a replicated cascade model.
Completion activates local cuts and losses in the controlled layer. If the input word represents the identity,
finite rewriting certificates yield the uniform local decay
needed for stability. Otherwise, the controller layer decays to a unique steady state in which no completion occurs and the controlled layer remain
uncut, allowing arbitrarily weak local feedback
to destroy strong rapid mixing.

\section{Undecidability of rapid mixing}
\label{sec:rapid-mixing}

In this section, we reduce the Wang tiling problem to the rapid-mixing
problem in two dimensions (Theorem~\ref{thm:2d}), and the word problem
to the rapid-mixing problem in one dimension (Theorem~\ref{thm:1d}).
Both constructions are built from the same kind of dynamics, so we first
collect the general lemmas that both proofs use.

\subsection{General lemmas for absorbing jump dynamics}
\label{sec:rm-lemmas}

We collect the common tools for the two absorbing constructions
below. We consider Lindbladians with $H=0$ built from unit-rate
local update jumps. The onsite alphabet contains a distinguished
absorbing symbol $F$: jumps may create $F$, but never replace
an existing $F$ with another symbol. The all-$F$ pure state
is therefore stationary. For the two constructions below,
we will prove that every initial state converges to this state.

We first derive their effective diagonal dynamics, then relate
diagonal estimates to the full quantum mixing distance.
Index the channels by $\alpha\in\mathcal J$. Each jump has the form
\begin{equation}
 J_\alpha
 =(\ket{v_\alpha}\bra{u_\alpha})_{S_\alpha}
   \otimes I_{S_\alpha^c},
 \qquad u_\alpha\ne v_\alpha,
 \label{eq:rankone}
\end{equation}
where $S_\alpha$ is its support and $u_\alpha,v_\alpha$ are
local product-basis words. For basis configurations
$\eta,\xi$, write $X_{\eta\xi}=\ket\eta\bra\xi$.
Let $\chi_\alpha(\eta)\in\{0,1\}$ indicate whether $\eta$
agrees with $u_\alpha$ on $S_\alpha$.
For a fixed channel $\alpha$, let $\eta'$ be obtained by
replacing that local word by $v_\alpha$, and define $\xi'$
similarly. Then
\begin{equation}
 \begin{aligned}
 \Dcal[J_\alpha](X_{\eta\xi})
 &=
 \chi_\alpha(\eta)\chi_\alpha(\xi)X_{\eta'\xi'}\\
 &\quad
 -\tfrac12\bigl[\chi_\alpha(\eta)+\chi_\alpha(\xi)\bigr]
 X_{\eta\xi}.
 \end{aligned}
 \label{eq:matrixunit}
\end{equation}
Thus diagonal states remain diagonal.
If $\eta\ne\xi$ and both configurations enable the same
channel, they differ outside its support, so $\eta'\ne\xi'$.
Off-diagonal entries therefore cannot contribute to diagonal
entries.

Write $p(\eta,t)=\bra\eta\rho_t\ket\eta$ and collect these
entries into a column vector $p(t)$. For arbitrary quantum
initial states,
\begin{equation}
 \dot p=Gp,\qquad
 G_{\xi\eta}=
 \begin{cases}
 q(\eta,\xi),&\xi\ne\eta,\\
 -\displaystyle\sum_{\zeta\ne\eta}q(\eta,\zeta),&\xi=\eta,
 \end{cases}
 \label{eq:population}
\end{equation}
where $q(\eta,\xi)$ is the total rate of enabled channels
taking $\eta$ to $\xi$. So $G$ has nonnegative off-diagonal entries and zero column sums.

The absorbing constructions share a symbol $F$ that no
rule removes. Let $f(\eta)$ count the sites carrying $F$.
Partition the channels as
$\mathcal J=\mathcal J_0\sqcup\mathcal J_+$:
channels in $\mathcal J_0$ preserve $f$ whenever they act,
whereas those in $\mathcal J_+$ strictly increase it.
We call the latter erasure channels and define
\begin{equation}
 r_+(\eta)
 :=\sum_{\alpha\in\mathcal J_+}\chi_\alpha(\eta).
 \label{eq:exitrate}
\end{equation}
Since all channels have unit rate, $r_+(\eta)$ is their
total enabled erasure rate.

In our construction used, the all-$F$ state is stationary. Write
\begin{equation}
 P_F=\ket{F^N}\bra{F^N},\qquad
 E_x=(\ket F\bra F)_x,\qquad n_x=I-E_x,
 \label{eq:PF}
\end{equation}
with identities understood on all other sites.
For every density matrix $\rho$ and every site $x$,
\begin{equation}
 \begin{aligned}
 \Tr(n_x\rho)
 &\le\tfrac12\norm{\rho-P_F}_1,\\
 \tfrac12\norm{\rho-P_F}_1
 &\le\sqrt{1-\Tr(P_F\rho)}
 \le\sqrt{\sum_x\Tr(n_x\rho)}.
 \end{aligned}
 \label{eq:purebridge}
\end{equation}
The lower bound follows by measuring $n_x$.
The upper bounds use the trace-distance inequality for
a pure reference state and $I-P_F\le\sum_xn_x$.
Thus diagonal estimates control the full quantum trace
distance, including arbitrary initial coherences.

The following lemmas first establish uniqueness and the
spectral gap, then derive rapid mixing from local decay
and slow mixing from boundary-limited erasure propagation.
Finally, we control finite local update sequences in the
presence of competing updates, including those crossing
the boundary of the working region.

\paragraph*{Gap and stationary state.}

\begin{lemma}[Column-sum bound~{\cite[Sec.~6.1]{HornJohnson2013}}]
\label{lem:columnsum}
Let $C$ be a real square matrix with nonnegative off-diagonal entries,
and suppose every column sum of $C$ is at most $-a$. Then every
eigenvalue $\lambda$ of $C$ satisfies $\operatorname{Re}\lambda\le-a$.
\end{lemma}

\noindent This lemma is meant for the dynamical matrix of a subspace whose
weight decays, rather than for a full Markov generator, whose column sums
are zero.

\begin{proposition}[Gap from a positive exit]
\label{prop:triangular-gap}
Suppose that $r_+(\eta)\ge1$ for every configuration $\eta\ne F^N$.
Then $P_F$ is the unique stationary state, and every other eigenvalue satisfies
$\operatorname{Re}\lambda\le-1/2$.
\end{proposition}
\begin{proof}
Since there is a channel to $F$ on every site and $F$ cannot be removed,
$P_{F}$ is the natural unique stationary state. Specifically, the proof
orders the matrix units $\ket{\eta}\bra{\xi}$ by $f(\eta)+f(\xi)$. The
label $f(\eta)+f(\xi)$ is degenerate, but by Eq.~\eqref{eq:matrixunit},
and because no rule removes the symbol $F$, the generator is block
triangular. Applying Lemma~\ref{lem:columnsum} to each diagonal block
finishes the proof, because every diagonal block with
$f(\eta)+f(\xi)\neq 2N$ has a uniform positive exit rate
(Appendix~\ref{app:triangular}).
\end{proof}

\paragraph*{Fast and slow relaxation.}

\begin{lemma}[Uniform local decay implies rapid mixing]
\label{lem:localdecay}
Suppose there are $C\ge1$ and $c>0$, independent of the system size,
such that for every site $x$ and every basis configuration $\eta$,
\begin{equation}
 q_x^\eta(t):=\Tr\bigl[n_x\Phi_t(\ket\eta\bra\eta)\bigr]
 \le Ce^{-ct},\qquad t\ge0.
 \label{eq:localdecay}
\end{equation}
Then $\Tr[n_x\Phi_t(\rho)]\le Ce^{-ct}$ for every density matrix $\rho$,
and $d(t)\le\min\{1,\sqrt{CN}\,e^{-ct/2}\}$. In particular, the family
is strongly rapidly mixing.
\end{lemma}
\begin{proof}
Since the Lindbladian considered here is purely dissipative and the
stationary state is pure, Eq.~\eqref{eq:purebridge} gives the bound on
$d(t)$ directly from the local decay rate of $n_{x}$. For the local decay
from an arbitrary initial state
$\rho=\rho_{\rm diag}+\rho_{\rm off}$, note that $n_{x}$ is diagonal and
that the off-diagonal part evolves independently, so only the diagonal
part of $\rho$ contributes. Thus
$\Tr[n_x\Phi_t(\rho)]=\sum_\eta\bra\eta\rho\ket\eta\,q_x^\eta(t)$, which
finishes the proof (Appendix~\ref{app:localdecay}).
\end{proof}

For the slow side, we need the reverse inequalities. Instead of the
non-erased weight $\Tr(n_z\rho_t)$, we follow the erased weight
$a_z(t)=\Tr(E_z\rho_t)$ and bound it from above. A lower bound on the
mixing time needs only one initial state and one site that stays
unerased, with large weight, for a time that grows with the system size.
Applying the lower bound in Eq.~\eqref{eq:purebridge}
to $\rho_t$ gives, for every site $x$,
\begin{equation}
 \begin{aligned}
 d(t)
 &\ge\tfrac12\norm{\rho_t-P_F}_1\\
 &\ge\Tr(n_x\rho_t)=1-a_x(t).
 \end{aligned}
 \label{eq:singlesite}
\end{equation}
Thus an upper bound on the erased weight $a_x(t)$
at a suitable site gives a lower bound on the
mixing distance.

\begin{lemma}[Erasure light cone]
\label{lem:lightcone}
Consider a lattice $\Lambda$ with nearest-neighbor edges. Write $w\sim z$
when $w$ and $z$ are nearest neighbors, let $\Delta$ be the maximal number
of nearest neighbors of a site, and let $\operatorname{dist}(z,S)$ be the
graph distance from $z$ to a set $S\subseteq\Lambda$. Let $\rho_t$ be an
evolution with $a_z(0)=0$ for all $z$, and suppose that
\begin{equation}
 a_z'(t)\le\sum_{w\sim z}a_w(t)\qquad\text{for every }z\notin S.
 \label{eq:lightcone-hyp}
\end{equation}
Then $a_z(t)\le(\Delta t)^j/j!$ whenever $\operatorname{dist}(z,S)\ge j$.
\end{lemma}
\begin{proof}
Since $a_z(0)=0$, integrating Eq.~\eqref{eq:lightcone-hyp} gives, for
$z\notin S$,
\begin{equation}
 a_z(t)\le\int_0^t\sum_{z_1\sim z}a_{z_1}(s_1)\,ds_1 .
 \label{eq:lightcone-once}
\end{equation}
If $\operatorname{dist}(z,S)\ge j$, then every site $z_k$ reached from $z$
in $k<j$ nearest-neighbor steps satisfies $\operatorname{dist}(z_k,S)\ge
j-k\ge1$, so $z_k\notin S$ and Eq.~\eqref{eq:lightcone-once} applies
again to $a_{z_k}$. Substituting it $j$ times,
\[
 a_z(t)\le\sum_{z\sim z_1\sim\cdots\sim z_j}\
 \int_{0\le s_j\le\cdots\le s_1\le t}a_{z_j}(s_j)\,ds_j\cdots ds_1 ,
\]
where the sum runs over all nearest-neighbor paths of length $j$
starting at $z$. There are at most $\Delta^j$ such paths, the ordered
time region has volume $t^j/j!$, and $a_{z_j}\le1$. Hence
$a_z(t)\le(\Delta t)^j/j!$.
\end{proof}

When the erasure enters only from the boundary, we choose $S$ to be the
boundary region and $z$ a site near the center of the system. If
Eq.~\eqref{eq:lightcone-hyp} holds in the bulk, then
$j=\operatorname{dist}(z,S)\propto L$, and Stirling's bound
$j!\ge(j/e)^j$ gives
\begin{equation}
 a_z(t)\le\Bigl(\frac{e\Delta t}{j}\Bigr)^j\le2^{-j}
 \qquad\text{for } t\le\frac{j}{2e\Delta}.
 \label{eq:lightcone-cone}
\end{equation}
The erasure thus spreads like a front with finite speed of order
$2e\Delta$, and the central site remains unerased with weight close to
one until a time proportional to $L$. By Eq.~\eqref{eq:singlesite}, the
mixing time is then at least of order $L=N^{1/D}$, where $D\in\{1,2\}$
is the spatial dimension.

\paragraph*{A finite local computation among competing channels.}
In the 1D case, a large number of channels represent the update process
of the word problem starting from every site, so a specific successful
path is interrupted in many ways. This part introduces results that
control these interruptions.

A matrix with nonnegative off-diagonal entries is called a \emph{rate
matrix}; its column sums need not vanish.

\begin{lemma}[Weight of a finite route]
\label{lem:pathweight}
Let $G$ be a rate matrix whose diagonal entries are at least $-\Lambda$.
Suppose there is a sequence of configurations
$a_0\to a_1\to\cdots\to a_k$ with $G_{a_{j+1}a_j}\ge1$ for every step.
Then, whatever the other entries of $G$ are,
\begin{equation}
 \bigl(e^{tG}\bigr)_{a_k a_0}\ge e^{-\Lambda t}\frac{t^k}{k!},
 \qquad t\ge0.
 \label{eq:pathweight-general}
\end{equation}
\end{lemma}

\begin{proof}
The matrix $B=G+\Lambda I$ is entrywise nonnegative, and
\[
 e^{tG}=e^{-\Lambda t}\sum_{j\ge0}\frac{t^j}{j!}B^j .
\]
Every term is nonnegative, so keeping only $j=k$ gives
$(e^{tG})_{a_ka_0}\ge e^{-\Lambda t}\frac{t^k}{k!}(B^k)_{a_ka_0}$.
Since $B$ is entrywise nonnegative, $(B^k)_{a_ka_0}$ is at least the product of the
$k$ entries along the route, $\prod_jG_{a_{j+1}a_j}\ge1$.
\end{proof}

\noindent The lemma needs only the existence of one route with unit
rates. All other channels, including those that compete with the route, enter only through
the bound $\Lambda$ on the total exit rate.

In this lemma, it is thus important that $\Lambda$ is independent of the
system size. For a configuration on the full lattice, the exit rate (the
number of enabled channels) is proportional to the system size. To solve
this problem, since we only care about the local decay rate of
$\Tr[n_{x}\rho(t)]$, we provide a lemma that is controlled locally.

\begin{lemma}[Exterior comparison]
\label{lem:exterior}
Split the sites into an interval $I$ and its complement $I^c$, and write
$G=G_I\otimes\mathrm{Id}+\mathrm{Id}\otimes G_{I^c}+G_\partial$, where
$G_I$ contains the channels inside $I$, $G_{I^c}$ those inside $I^c$,
and $G_\partial$ those crossing the boundary of $I$. Suppose $G_I$ and
$G_\partial$ are rate matrices, $G_{I^c}$ is a rate matrix with zero
column sums, and every diagonal entry of $G_\partial$ is at least
$-\beta$. Then, for every nonnegative vector $p(0)$, the
marginal $p_I(a,t)=\sum_b p((a,b),t)$ of $p(t)=e^{tG}p(0)$ satisfies
\begin{equation}
 p_I(t)\ge e^{-\beta t}\,e^{tG_I}\,p_I(0)\quad\text{entrywise}.
 \label{eq:exterior-general}
\end{equation}
\end{lemma}

\noindent Lemma~\ref{lem:pathweight} shows that one selected sequence of
updates keeps a positive weight however many other channels compete with
it inside $I$. Lemma~\ref{lem:exterior} shows that the channels crossing
the boundary of $I$ reduce this weight by at most a factor $e^{-\beta t}$,
whatever the state outside $I$ is. The proof of
Lemma~\ref{lem:exterior} is in Appendix~\ref{app:pathweight}.

\subsection{Two dimensions: reduction from Wang tiling}
\label{sec:proof-2d}
\label{sec:wang}

For this construction, we take the linear size of the square lattice to
be $L\ge3$; a finite number of smaller systems does not affect the
decision problem of rapid mixing.
\begin{restated}{thm:2d}{Two-dimensional rapid mixing, precise form}
A finite Wang alphabet $\mathcal T$ can be mapped, by a computable map,
to a 2D nearest-neighbor, purely dissipative family with
translation-invariant bulk rules and either OBC or PBC, such that
every finite system has the unique stationary pure state $P_F$ and
$\Delta_L\ge1/2$. Its local dimension is finite and depends on
$\mathcal T$. Moreover,
\begin{equation}
 \Omega(\mathcal T)=\varnothing
 \quad\Longleftrightarrow\quad
 \{\Lcal_L^{\mathcal T}\}_L\text{ is strongly rapidly mixing}.
 \label{eq:wangreduction}
\end{equation}
If $\Omega(\mathcal T)\ne\varnothing$, there exists an initial state with
$t_{\rm mix}^{(L)}(1/4)\ge cL$ for constant $c>0$ and all large
$L$. Thus rapid mixing is undecidable on this promised class.
\end{restated}

The proof consists of three parts: how to map the input to the
Lindbladian, how to prove that the mapped
Lindbladian belong to the promised class, and how to prove
the equivalence in Eq.~\eqref{eq:wangreduction}. Our propositions are
organized around these three questions.

\paragraph*{Map from a Wang tiling alphabet to a Lindbladian.}
Let $\mathcal B=\mathcal T\times\mathcal A$ be the product of the input
alphabet $\mathcal T$ with a fixed tileable aperiodic Wang alphabet
$\mathcal A$, for example the Jeandel--Rao alphabet
\cite{JeandelRao2021,Labbe2021}. We use this product because a
tileable $\mathcal T$ may admit periodic tilings, whereas $\mathcal B$
admits none. We will show that this matters in the proof of PBC case. It should be mentioned that the product preserves the
answer, since
$\Omega(\mathcal B)\ne\varnothing$ if and only if
$\Omega(\mathcal T)\ne\varnothing$~\cite{JeandelRao2021,Labbe2021}.
The onsite basis is $\{\ket{s}_{i}\}$, where
$s\in\mathcal S=\mathcal B\sqcup\{F\}$. Here $F$ labels the erased state,
and the stationary state is designed to be
$P_{F}=\ket{F^N}\bra{F^N}$. Thus, the onsite dimension is
$d=1+|\mathcal B|$.

The Hamiltonian part of the mapped Lindbladian is
zero, and the jump operators are defined as follows.
For an oriented nearest-neighbor pair $(z,w)$ of lattice sites, and for
$a\in\mathcal B$, $b\in\mathcal S$, let
$\beta_{z\leftarrow w}(a,b)\in\{0,1\}$ equal one if $b=F$, or if
$b\in\mathcal B$ and the facing edges of $a$ at $z$ and $b$ at $w$
mismatch; otherwise it is zero. Define
\begin{equation}
 J_{z\leftarrow w;a,b}
   =\beta_{z\leftarrow w}(a,b)(\ket F\bra a)_z\otimes(\ket b\bra b)_w.
 \label{eq:tilejump}
\end{equation}
The nonzero operators among these, over all $\{(z,w),a,b\}$, are all the jump
operators of the Lindbladian. With OBC, retain only the bonds
inside the square and add the onsite dissipators $\Dcal[\ket F\bra a_z]$
for every boundary site $z$ and every $a\in\mathcal B$.
One reads off directly that this Lindbladian is translation invariant in
the bulk and has nearest-neighbor interactions.

The dynamics of this Lindbladian is a locally updated conditional erasure
channel. For a state with all
$b_{i}\in \mathcal B$, the erased state $F$ can appear in two ways: from
the boundary, or from an unmatched edge. Once an erased state appears,
the local erasure channel gradually propagates from the erasure source
to every other point, and finally drives the full system to the fully
erased state $P_{F}$.

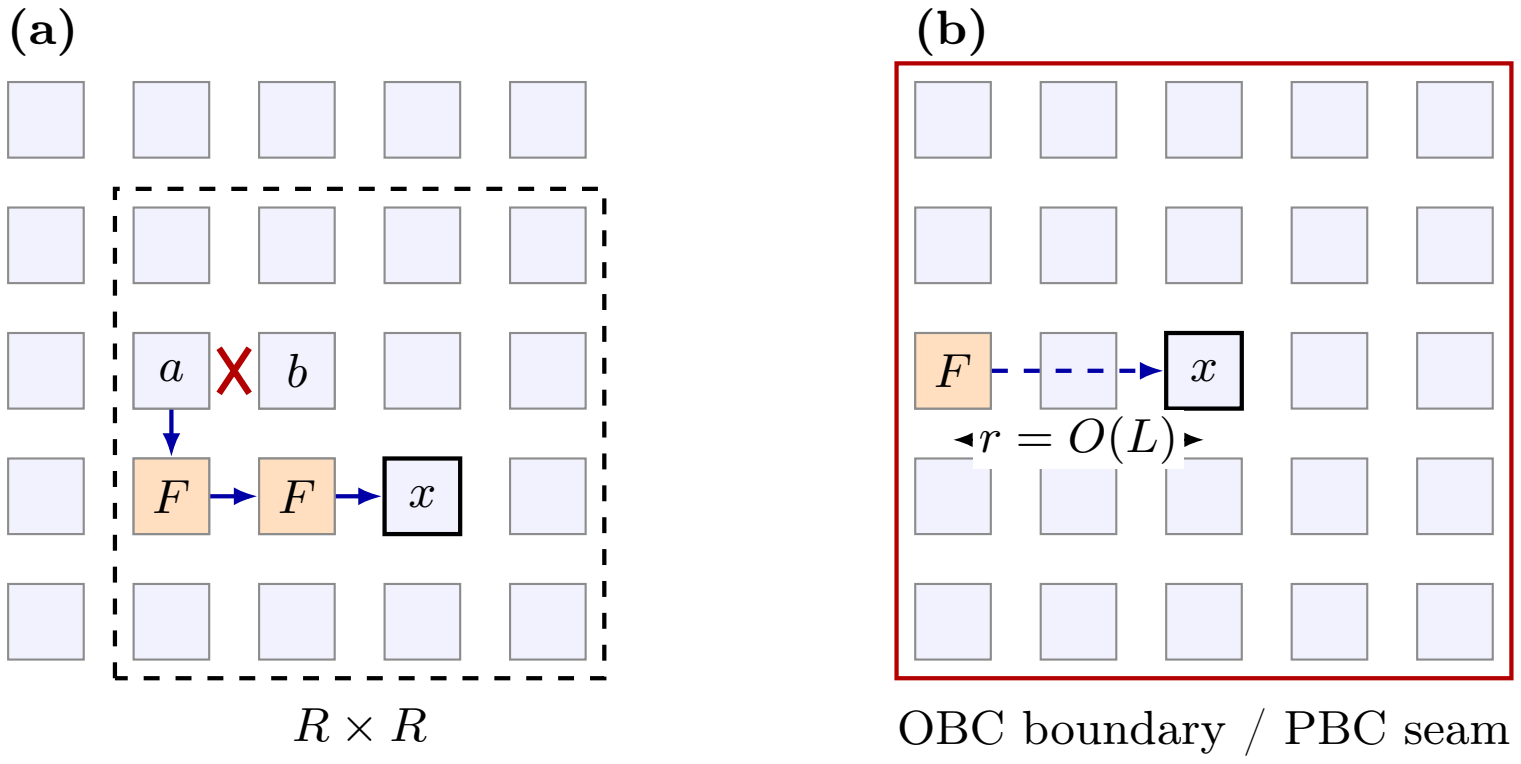
\begin{figure*}[t]
\centering
\begin{tikzpicture}[
  x=.83cm,y=.83cm,font=\small,
  tile/.style={draw=black!45,fill=blue!5,
               minimum size=5mm,inner sep=0pt},
  er/.style={tile,fill=orange!25},
  arr/.style={-{Latex[length=1.6mm]},thick,draw=blue!65!black}
]

\begin{scope}
  \node[anchor=west,font=\bfseries] at (-.45,4.7) {(a)};
  \foreach \x in {0,...,4}
    \foreach \y in {0,...,4}
      \node[tile] at (\x,\y) {};

  \draw[dashed,thick] (.55,-.45) rectangle (4.45,3.45);
  \node[anchor=north] at (2.5,-.55) {$R\times R$};

  \node[tile] (a) at (1,2) {$a$};
  \node[tile] at (2,2) {$b$};
  \draw[red!70!black,very thick]
    (1.38,1.82)--(1.62,2.18)
    (1.38,2.18)--(1.62,1.82);

  \node[er] (f1) at (1,1) {$F$};
  \node[er] (f2) at (2,1) {$F$};
  \node[tile,draw=black,thick] (targetA) at (3,1) {$x$};
  \draw[arr] (a)--(f1);
  \draw[arr] (f1)--(f2);
  \draw[arr] (f2)--(targetA);
\end{scope}

\begin{scope}[xshift=6cm]
  \node[anchor=west,font=\bfseries] at (-.45,4.7) {(b)};
  \foreach \x in {0,...,4}
    \foreach \y in {0,...,4}
      \node[tile] at (\x,\y) {};

  \draw[red!70!black,thick] (-.45,-.45) rectangle (4.45,4.45);
  \node[anchor=north] at (2,-.55) {OBC boundary / PBC seam};

  \node[er] (sourceB) at (0,2) {$F$};
  \node[tile,draw=black,thick] (targetB) at (2,2) {$x$};
  \draw[arr,dashed] (sourceB)--(targetB);

  \draw[{Latex[length=1.3mm]}-{Latex[length=1.3mm]}]
    (0,1.45)--(2,1.45)
    node[midway,fill=white,inner sep=1pt] {$r=O(L)$};
\end{scope}

\end{tikzpicture}
\caption{Conditional erasure on a square lattice.
(a) A finite tiling obstruction guarantees an erasure source
near every site. (b) For a patch cut from a legal plane tiling,
erasure starts only at the open boundary or the periodic seam.}
\label{fig:wang}
\end{figure*}

\paragraph*{Liouvillian gap and unique stationary state.}
Every enabled jump in Eq.~\eqref{eq:tilejump} creates an $F$. To apply
Proposition~\ref{prop:triangular-gap}, it therefore suffices to show
that every configuration $\eta\ne F^N$ enables at least one jump. If
$\eta$ contains both $F$ and tiles, there is an edge between an $F$ and
a tile, which enables a propagation of the erasure. If $\eta$ contains
only tiles, a mismatched edge enables a mismatch erasure. A tile-only configuration without mismatches has an enabled
boundary erasure under OBC. For PBC, since our choice of tiles
enforces aperiodicity, a tile-only configuration without
mismatched edges cannot exist: no finite torus admits a
matching $\mathcal B$-configuration, even when $\mathcal B$
can tile the infinite plane $\mathbb Z^2$. Hence $r_+(\eta)\ge1$ for every
$\eta\ne F^N$, with either boundary condition.

\begin{proposition}[Unique stationary state and the Liouvillian gap]
\label{prop:wanggap}
For either boundary condition,
$P_F=\ket{F^N}\bra{F^N}$ is the unique stationary state, and every other eigenvalue satisfies
$\operatorname{Re}\lambda\le-1/2$.
\end{proposition}

\noindent The proposition follows directly from $r_+(\eta)\ge1$ and
Proposition~\ref{prop:triangular-gap}.

\paragraph*{Equivalence between tiling and rapid mixing.}

The local form of the Wang tiling problem,
Eq.~\eqref{eq:compactness}, directly connects finite tiling
obstructions to local erasure sources, as illustrated in
Fig.~\ref{fig:wang}.
If some fixed finite square admits no fully matched tiling,
translation invariance of the matching rules ensures that
every product-basis initial configuration contains either
an $F$ site or a mismatched edge in a
neighborhood of every site. These local sources yield
rapid mixing for arbitrary initial states.

Conversely, if the infinite plane can be tiled, restricting
a plane tiling to the finite sample gives an initial
configuration with all internal edges matched.
Under OBC, erasure then begins only at the physical boundary.
Under PBC, aperiodicity prevents a fully matched torus
tiling, and the mismatched edges should appear on the periodic seams. In either case, a central site is at distance
of order $L$ from the erasure sources, yielding a mixing-time
lower bound of order $L$.
The precise statements follow.

\begin{lemma}[A finite obstruction gives a nearby erasure source]
\label{lem:wang-source}
Suppose that $\mathsf P_R(\mathcal B)=\varnothing$ for some fixed integer
$R\ge1$, and let $L>2R+3$. For either boundary condition, every site $x$,
and every basis configuration $\eta$,
\begin{equation}
 q_x^\eta(t)\le\min\{1,2^{2R}e^{-t/2}\}\,q_x^\eta(0),
 \qquad t\ge0.
 \label{eq:wang-basis-decay}
\end{equation}
\end{lemma}

\begin{proposition}[A finite obstruction implies rapid mixing]
\label{prop:wangfast}
Suppose that $\mathsf P_R(\mathcal B)=\varnothing$ for some fixed
integer $R\ge1$.
For either boundary condition and every $L>2R+3$,
\begin{equation}
 d_L(t)\le\min\{1,2^R\sqrt{N}\,e^{-t/4}\},
 \qquad t\ge0,\quad N=L^2.
 \label{eq:wang-rapid-bound}
\end{equation}
\end{proposition}

\noindent The proposition follows from Lemma~\ref{lem:wang-source} and
Lemma~\ref{lem:localdecay}; both proofs are in
Appendix~\ref{app:wang-local-decay}.

\begin{proposition}[Boundary propagation gives a mixing-time lower bound]
\label{prop:wangslow}
Suppose that $\Omega(\mathcal T)\ne\varnothing$.
For either boundary condition and every $L\ge8$,
\begin{equation}
 t_{\rm mix}^{(L)}(1/4)
 \ge \frac{L}{64e}
 =\frac{\sqrt{N}}{64e},
 \qquad N=L^2.
 \label{eq:wang-slow-mixing-time}
\end{equation}
In particular, this system family is not rapidly mixing.
\end{proposition}

\begin{proof}
Since
$\Omega(\mathcal B)\ne\varnothing$, we take a tiling of the plane by
$\mathcal B$, restrict it to the sample, and let $\eta$ be the resulting
tile-only basis configuration and $\rho_t=\Phi_{L,t}(\ket\eta\bra\eta)$.
Every internal edge of $\eta$ matches; with PBC, only the edges across
the seams joining opposite sides may mismatch. Let $S$ be the set of
sites in the boundary of the square.

We now check the hypothesis of Lemma~\ref{lem:lightcone}. By
definition,
$a_z'(t)=\sum_J\Tr[\Dcal[J]^*(E_z)\rho_t]$ with
$\Dcal[J]^*(O)=J^\dagger OJ-\tfrac12\{J^\dagger J,O\}$, where $J$
runs over the jumps $\ket F\bra a_u\otimes\ket b\bra b_w$ of
Eq.~\eqref{eq:tilejump}, with target $u$ and neighbor $w$.
For $z\notin S$, there are no boundary erasures at $z$, and the jumps
fall into two classes.
\begin{itemize}
\item If $u\ne z$, then $J$ acts on $z$ trivially or by the diagonal
  projector $\ket b\bra b_z$, so it commutes with $E_z$, and
  $\Dcal[J]^*(E_z)=0$. These jumps do not change whether $z$ is
  erased.
\item If $u=z$, then $E_zJ=J$ and $J^\dagger JE_z=0$. Hence
  $\Dcal[J]^*(E_z)=J^\dagger J$, and the jump contributes the
  weight of its source.
\end{itemize}
Summing the second class over $a\in\mathcal B$ and over the allowed
states $b$ of the neighbor gives
\begin{equation}
 a_z'(t)=\sum_{w\sim z}\Tr(n_zE_w\rho_t)
 +\sum_{w\sim z}\Tr(M_{z\leftarrow w}\rho_t),
 \label{eq:wang-az}
\end{equation}
where the first sum comes from $b=F$, and
$M_{z\leftarrow w}=\sum_{(a,b)}\ket a\bra a_z\otimes\ket b\bra b_w$, with
the sum over mismatched tile pairs across the edge $(z,w)$, comes from
the mismatch erasures.

For $z\notin S$, all edges at
$z$ are internal and not seam edges, and they match in $\eta$, so the
second sum in Eq.~\eqref{eq:wang-az} vanishes. Since
$\Tr(n_zE_w\rho_t)\le\Tr(E_w\rho_t)=a_w(t)$, we obtain
\[
 a_z'(t)\le\sum_{w\sim z}a_w(t),\qquad z\notin S,
\]
which is Eq.~\eqref{eq:lightcone-hyp} with $\Delta=4$. Lemma~\ref{lem:lightcone}
and Eq.~\eqref{eq:singlesite}, applied at a central site, then give
Eq.~\eqref{eq:wang-slow-mixing-time} (Appendix~\ref{app:wang-slow}).
\end{proof}

\begin{proof}[Proof of Theorem~\ref{thm:2d}]
The local rules are computed from $\mathcal T$ by comparing finitely
many edge labels. Proposition~\ref{prop:wanggap} gives the promised
stationary state and gap. If $\Omega(\mathcal T)=\varnothing$,
Eq.~\eqref{eq:compactness} gives an $R$ with
$\mathsf P_R(\mathcal T)=\varnothing$, hence
$\mathsf P_R(\mathcal B)=\varnothing$, and
Proposition~\ref{prop:wangfast} gives strong rapid mixing. If
$\Omega(\mathcal T)\ne\varnothing$, Proposition~\ref{prop:wangslow}
excludes it. An algorithm that decides rapid mixing on this class would
therefore decide the tiling problem.
\end{proof}

\subsection{One dimension: reduction from the word problem}
\label{sec:proof-1d}
\label{sec:word}

\begin{restated}{thm:1d}{One-dimensional rapid mixing, precise form}
There is a fixed onsite dimension $d$ such that every input word
$\omega$ can be mapped, by an algorithm with finitely many steps, to a
purely dissipative one-dimensional OBC
family with translation-invariant bulk rules, finite interaction
range independent of chain length, unique stationary state $P_F$,
and Liouvillian gap at least $1/2$, satisfying
\begin{equation}
 \ev(\omega)=e
 \quad\Longleftrightarrow\quad
 \{\Lcal_N^{(\omega)}\}_N\text{ is strongly rapidly mixing}.
 \label{eq:wordreduction}
\end{equation}
For nonidentity input,
$t_{\rm mix}^{(N)}(\varepsilon)\ge(1-\varepsilon)N/2$ for $0<\varepsilon<1$.
The interaction range may depend on $\omega$.
\end{restated}
\noindent Here $\ev:\Sigma^{*}\to\mathsf G$ is the
evaluation map, which sends a word to its value in the group $\mathsf G$,
whose identity element is denoted by $e$.

\paragraph*{From an input word to a Lindblad generator.}
Fix the group $\mathsf G$ with $q$ group elements.
For an input word $\omega\in\Sigma^*$ of length $m$, use
\begin{equation}
 \mathcal S=\Sigma\sqcup\{0,L,R,F\},
 \qquad
 \mathcal O=\mathcal S\setminus\{F\}.
 \label{eq:word-alphabet}
\end{equation}
The local Hilbert space is
$\mathsf h=\operatorname{span}\{\ket a:a\in\mathcal S\}$,
with fixed dimension $d=2q+4$, and
$\mathcal H_N=\mathsf h^{\otimes N}$.
Here $L,R$ are tag symbols, $0$ is a blank, and $F$ is the erasure symbol.

Set $H=0$ and define
\begin{equation}
 \Lcal_N^{(\omega)}
 =
 \Lcal_{\mathrm{init},N}^{(\omega)}
 +\Lcal_{\mathrm{update},N}
 +\Lcal_{\mathrm{erase},N}.
 \label{eq:word-generator}
\end{equation}
All channels have unit rate.
For a local operator $J$ supported on $\ell$ consecutive sites,
write
\begin{equation}
 \begin{aligned}
 J^{[i]}
 &:=I^{\otimes(i-1)}\otimes J
 \otimes I^{\otimes(N-i-\ell+1)},\\
 \Dcal_N[J]
 &:=\sum_{i=1}^{N-\ell+1}\Dcal[J^{[i]}],
 \end{aligned}
 \label{eq:word-translates}
\end{equation}
where the sum is empty if $\ell>N$.

\emph{Initialization.}
The input word enters through
\begin{equation}
 \Lcal_{\mathrm{init},N}^{(\omega)}
 :=
 \sum_{\substack{u\in\mathcal O^{m+2}\\u\ne L\omega R}}
 \Dcal_N[\ket{L\omega R}\bra u].
 \label{eq:wordinit}
\end{equation}
Thus, at every allowed starting site $x$, an $F$-free block can
be initialized to $L\omega R$, with $L$ at $x$ and $\omega R$
to its right.

\emph{Local updates.}
Let $\mathcal J_{\mathrm{update}}$ be the finite indexed list
of local jump operators
\begin{align}
 &\ket{0^{|r_j|}}\bra{r_j^\epsilon},
 \quad
 \ket{r_j^\epsilon}\bra{0^{|r_j|}},
 &&j=1,\ldots,s,\quad \epsilon=\pm1,
 \nonumber\\
 &\ket{00}\bra{aa^{-1}},
 \quad
 \ket{aa^{-1}}\bra{00},
 &&a\in\Sigma,
 \nonumber\\
 &\ket{0a}\bra{a0},
 \quad
 \ket{a0}\bra{0a},
 &&a\in\Sigma,
 \label{eq:wordrewrite}\\
 &\ket{0R}\bra{Rb},
 &&b\in\mathcal O,
 \label{eq:wordgrowth}\\
 &\ket{R0}\bra{0R},
 \label{eq:wordreturn}
\end{align}
where $r_{j}$ is the relator in group $\mathsf G$.
Define
\begin{equation}
 \Lcal_{\mathrm{update},N}
 :=
 \sum_{J\in\mathcal J_{\mathrm{update}}}\Dcal_N[J].
 \label{eq:word-update-generator}
\end{equation}

The first three lines implement group-relation rewriting,
inverse-pair insertion and cancellation, and blank exchange.
The last two lines enlarge the workspace by moving $R$ right
and delete blanks in the workspace by moving $R$ left.
These are all fixed local updates.

\emph{Erasure.}
Let $\partial_N=\{1,N\}$. Define
\begin{align}
 \Lcal_{\mathrm{erase},N}
 :={}&
 \Dcal_N[\ket{FF}\bra{LR}]
 \nonumber\\
 &+\sum_{b\in\mathcal O}
 \left(
  \Dcal_N[\ket{FF}\bra{Fb}]
  +\Dcal_N[\ket{FF}\bra{bF}]
 \right)
 \nonumber\\
 &+\sum_{i\in\partial_N}\sum_{b\in\mathcal O}
 \Dcal[(\ket F\bra b)^{[i]}].
 \label{eq:worderase}
\end{align}
The first term detects adjacent $LR$ and produces $F$.
The second propagates erasure to neighboring sites,
and the last supplies erasure at the physical boundary.
Every channel preserves any $F$ already present.

This specifies the entire generator.
Only the initialization term depends on $\omega$; the update
and erasure rules are fixed by the chosen group presentation.
The bulk is translation invariant, the boundary rule is fixed,
and the largest interaction range is
\begin{equation}
 r_\omega=\max\{2,m+2,\max_j|r_j|\}.
 \label{eq:word-range}
\end{equation}
Hence the local dimension is fixed, while the interaction range
may depend on the input.

\begin{figure*}[t]
\centering
\begin{tikzpicture}[x=.8cm,y=.8cm,font=\small,
 cell/.style={draw=black!45,fill=blue!5,minimum width=6mm,minimum height=6mm,inner sep=0},
 tag/.style={cell,fill=orange!20},
 arr/.style={-{Latex[length=2mm]},thick}]
 \draw[thick] (-.5,-1.6)--(15,-1.6);
 \foreach \x in {0,...,14} \node[cell] at (\x,-1.6) {};
 \draw[dashed,very thick,blue!60!black]
      (1.5,-2.1) rectangle (10.5,-1.1);
 \node[tag] at (2,-1.6) {$L$};
 \node[cell] at (3,-1.6) {$w_1$};
 \node[cell] at (4,-1.6) {$\cdots$};
 \node[cell] at (5,-1.6) {$w_j$};
 \node[cell] at (6,-1.6) {$0$};
 \node[tag] at (7,-1.6) {$R$};
 \draw[arr] (7.5,-1.6)--(9.5,-1.6);
 \node[anchor=north] at (2,-2.2) {$x$ (fixed $L$)};
 \node[anchor=north] at (7.8,-2.2) {growth / return};
 \draw[arr,red!65!black] (0,-.8)--(2,-1.2);
 \draw[arr,red!65!black] (12,-.8)--(10,-1.2);

\end{tikzpicture}
\caption{Initialization and local rewriting of $L\omega R$ on a
one-dimensional chain. The dashed box marks the working region,
and the red arrows indicate updates crossing its boundary.}
\label{fig:word}
\end{figure*}
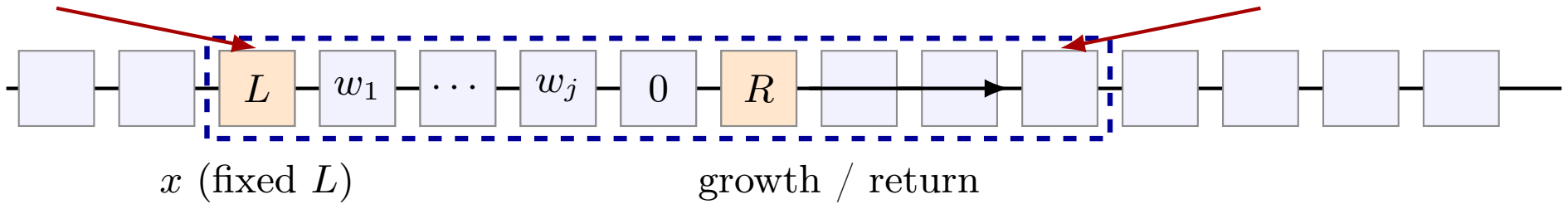

The physical picture of the dynamics of this Lindbladian is the
following. A computation workspace sits to the right of every site, and
all possible update rules act simultaneously. Since a workspace starts
from every site, the workspaces may overlap, which makes the dynamics
complicated. If
$\ev(\omega)=e$, there is a finite path that reaches
$\ket{LR}$ and thus creates an erasure channel at every site. If
$\ev(\omega)\neq e$, the center of the OBC chain cannot
create an erasure by bulk update process, and the erasure has to
come from the boundary source. The proof must therefore bound the effect of competing updates
on a successful rewriting sequence, including updates within
its working region and those that cross its boundary. The picture is shown in
Fig.~\ref{fig:word}.

For chains we index the family by $N$ and write
$\Phi_{N,t}=e^{t\Lcal_N^{(\omega)}}$, $d_N(t)$, and
$t_{\rm mix}^{(N)}(\varepsilon)$ for the quantities of
Sec.~\ref{sec:formalframework}.

\paragraph*{Unique stationary state and Liouvillian gap.}

\begin{proposition}[Uniqueness and gap]
\label{prop:wordgap}
For every finite chain, $P_F=\ket{F^N}\bra{F^N}$ is the unique
stationary state, and every other
eigenvalue satisfies
\begin{equation}
 \operatorname{Re}\lambda\le-\tfrac12.
 \label{eq:wordgap}
\end{equation}
Thus $\Delta_N\ge1/2$.
\end{proposition}
\begin{proof}
Here $\mathcal J_0$ contains initialization and the local
updates, and $\mathcal J_+$ contains completion, propagation and endpoint
erasure. Every configuration other than $F^N$ has an ordinary endpoint
or an ordinary site next to an $F$, so $r_+(\eta)\ge1$, and
Proposition~\ref{prop:triangular-gap} applies.
\end{proof}

\paragraph*{Proof of the equivalence.}
The picture is the same as in two dimensions, but in one dimension we
must also control interference: many initializations and update rules run
at the same time. We first treat the identity branch, where a finite
certificate gives local decay.

\begin{lemma}[A finite local route]
\label{lem:word-route}
Suppose $\ev(\omega)=e$. There are integers
$\ell_\omega\ge2$ and $K_\omega\ge1$, independent of $N$, with the
following property. Let $x$ be a site and
$I_x=\{x,\ldots,\min(N,x+\ell_\omega-1)\}$. From every configuration on
$I_x$ there is a sequence of at most $K_\omega$ enabled updates,
supported in $I_x$, after which site $x$ carries $F$.
\end{lemma}

The details can be found in Appendix~\ref{app:wordroute}.

\begin{proposition}[Finite certificates imply rapid mixing]
\label{prop:wordfast}
If $\ev(\omega)=e$, there exists
$p_\omega\in(0,1)$, depending only on the input and the fixed
presentation, such that
\begin{equation}
 d_N(t)\le
 \min\{1,\sqrt{2N}\,e^{-p_\omega t/4}\}
 \label{eq:word-rapid-bound}
\end{equation}
for every $N\ge1$ and $t\ge0$.
Consequently, for $0<\varepsilon<1$,
\begin{equation}
 t_{\rm mix}^{(N)}(\varepsilon)
 \le
 \frac{4}{p_\omega}
 \log\!\left(\frac{\sqrt{2N}}{\varepsilon}\right).
 \label{eq:word-fast-mixing-time}
\end{equation}
The bounds hold for arbitrary quantum initial states.
\end{proposition}

\begin{proof}
Fix a site $x$, let $I=I_x$, and split the population generator as
$G_N=G_I\otimes\mathrm{Id}+\mathrm{Id}\otimes G_{I^c}+G_\partial$, as in
Lemma~\ref{lem:exterior}. Every channel of $\Lcal_N^{(\omega)}$ moves weight from one configuration
to another, so $G_{I^c}$ has zero column sums. Each site carries a bounded number of
channels, so there are constants $\Lambda_\omega,\beta_\omega$,
independent of $N$, such that the diagonal entries of $G_I$ and
$G_\partial$ are at least $-\Lambda_\omega$ and $-\beta_\omega$,
respectively (Appendix~\ref{app:localcertificate}).

Let $\eta_0=(a_0,b_0)$ be a basis configuration with $(\eta_0)_x\ne F$.
Lemma~\ref{lem:word-route} gives a route $a_0\to\cdots\to a_k$ inside
$I$ with $k\le K_\omega$ and $(a_k)_x=F$, so
Lemma~\ref{lem:pathweight} gives
$(e^{G_I})_{a_ka_0}\ge e^{-\Lambda_\omega}/K_\omega!$. Lemma~\ref{lem:exterior}
transfers this to the full chain:
\[
 \sum_{\eta:\,\eta_x=F}\bigl(e^{G_N}\bigr)_{\eta\eta_0}
 \ge e^{-\beta_\omega}\bigl(e^{G_I}\bigr)_{a_ka_0}
 \ge\frac{e^{-(\Lambda_\omega+\beta_\omega)}}{K_\omega!}=:2p_\omega.
\]
If $(\eta_0)_x=F$, the same sum equals one, since no channel removes an
$F$. We now convert this into a bound on
$q_x(t):=\Tr[n_x\Phi_{N,t}(\rho)]$ for an arbitrary initial state $\rho$. For a basis initial
configuration $\eta_0$, the columns of $e^{G_N}$ sum to one, so
\[
 q_x^{\eta_0}(1)=\sum_{\eta:\,\eta_x\ne F}\bigl(e^{G_N}\bigr)_{\eta\eta_0}
 =1-\sum_{\eta:\,\eta_x=F}\bigl(e^{G_N}\bigr)_{\eta\eta_0}.
\]
If $(\eta_0)_x\ne F$, then $q_x^{\eta_0}(0)=1$ and the previous bound
gives $q_x^{\eta_0}(1)\le1-2p_\omega$. If $(\eta_0)_x=F$, then
$q_x^{\eta_0}(0)=0$ and $q_x^{\eta_0}(1)=0$, since no channel removes an
$F$. In both cases
\[
 q_x^{\eta_0}(1)\le(1-2p_\omega)\,q_x^{\eta_0}(0).
\]
Let $p(\eta,t)=\bra\eta\rho_t\ket\eta$ be the populations of an arbitrary
initial state, as in Eq.~\eqref{eq:population}. They evolve linearly,
$p(\cdot,t)=e^{tG_N}p(\cdot,0)$, so $q_x(1)$ is the combination of the
single-configuration weights with coefficients $p(\eta_0,0)\ge0$:
\[
 \begin{aligned}
 q_x(1)&=\sum_{\eta_0}p(\eta_0,0)\,q_x^{\eta_0}(1)\\
 &\le(1-2p_\omega)\sum_{\eta_0}p(\eta_0,0)\,q_x^{\eta_0}(0)
 =(1-2p_\omega)\,q_x(0).
 \end{aligned}
\]
Iterating, and using that $q_x$ is nonincreasing and
$p_\omega\le1/2$,
\[
 q_x^\eta(t)\le(1-p_\omega)^{\lfloor t\rfloor}
 \le\frac{e^{-p_\omega t}}{1-p_\omega}\le2e^{-p_\omega t}.
\]
This is Eq.~\eqref{eq:localdecay} with $C=2$ and $c=p_\omega$, uniformly
in $x$, $\eta$ and $N$. Lemma~\ref{lem:localdecay} gives
$d_N(t)\le\sqrt{2N}e^{-p_\omega t/2}$, which implies
Eq.~\eqref{eq:word-rapid-bound}, and solving
$\sqrt{2N}e^{-p_\omega t/4}\le\varepsilon$ gives
Eq.~\eqref{eq:word-fast-mixing-time}.
\end{proof}

Next, we handle the nonidentity branch. One important point here is
that, even though the word has no successful path that generates an
erasure source in the bulk, this alone does not exclude that the
overlapping computations create a fake pair $LR$, which would generate an
erasure source.

\begin{lemma}[No false completion]
\label{prop:tag}
\label{lem:tag}
If $\ev(\omega)\ne e$, starting from the blank
product state $\rho_{0,N}=\ket{0^N}\bra{0^N}$, no bulk completion
channel $LR\to FF$ is ever enabled: for every bond $(i,i+1)$ and every
$t\ge0$,
\begin{equation}
 \Tr\bigl[(\ket{LR}\bra{LR})_{i,i+1}\,\rho_t\bigr]=0,
 \qquad \rho_t=\Phi_{N,t}(\rho_{0,N}).
 \label{eq:word-no-completion}
\end{equation}
\end{lemma}
\begin{proof}
Call an interval $LvR$ with $v\in(\Sigma\sqcup\{0\})^*$ a
\emph{workspace}, and evaluate blanks as the identity. We first identify
the only update that can create an adjacent $LR$. Rewriting does not
touch tags. After growth $Rb\to0R$, the left neighbor of $R$ is a blank.
Initialization writes $L\omega R$ with $\omega$ nonempty, and the new
pairs at its interfaces have the form $sL$ and $Rs$. Erasure,
propagation, and completion only create $F$. Hence an adjacent $LR$ can
only be created by a return $0R\to R0$ from $L0R$, that is, from a
workspace with value $e$.
It therefore suffices to show that the overlapping computations never
produce a workspace with value $e$. (Appendix~\ref{app:tags}).
\end{proof}

\begin{proposition}[Slow boundary relaxation]
\label{prop:wordslow}
Suppose that $\ev(\omega)\ne e$, and start from the blank
product state $\rho_{0,N}=\ket{0^N}\bra{0^N}$. For every $N\ge1$,
\begin{equation}
 d_N(t)\ge\max\left\{0,1-\frac{2t}{N}\right\},
 \qquad t\ge0.
 \label{eq:word-distance-lower}
\end{equation}
Consequently, for $0<\varepsilon<1$,
\begin{equation}
 t_{\rm mix}^{(N)}(\varepsilon)
 \ge\frac{1-\varepsilon}{2}N.
 \label{eq:word-slow-mixing-time}
\end{equation}
In particular, this system family is not rapidly mixing.
\end{proposition}

\noindent We check the hypothesis of Lemma~\ref{lem:lightcone} with
$S=\{1,N\}$ and $\Delta=2$. Let $\rho_t=\Phi_{N,t}(\rho_{0,N})$ and
$z\notin S$. As in two dimensions,
$a_z'(t)=\sum_J\Tr[\Dcal[J]^*(E_z)\rho_t]$, and the jumps fall into
three classes.
\begin{itemize}
\item Initialization, rewriting, and tag moves have sources and outputs
  without $F$. If $z$ lies in their support, then $E_zJ=JE_z=0$;
  otherwise $J$ commutes with $E_z$. In both cases
  $\Dcal[J]^*(E_z)=0$, whatever the range of the rule.
\item A propagation that erases $z$ from a neighbor,
  $\ket{FF}\bra{Fb}$ on $(z-1,z)$ or $\ket{FF}\bra{bF}$ on $(z,z+1)$,
  contributes. Summing over $b\in\mathcal O$
  gives $\Tr(E_{z-1}n_z\rho_t)$ and $\Tr(n_zE_{z+1}\rho_t)$. A propagation
  that only uses $z$ as its conditioning site commutes with $E_z$ and
  contributes nothing.
\item A completion on a bond containing $z$ contributes
  $\Tr[(\ket{LR}\bra{LR})\rho_t]$, which vanishes by
  Eq.~\eqref{eq:word-no-completion}.
\end{itemize}
There is no endpoint erasure at $z\notin S$. Hence, for $z\notin S$,
\[
 \begin{aligned}
 a_z'(t)&=\Tr(E_{z-1}n_z\rho_t)+\Tr(n_zE_{z+1}\rho_t)\\
 &\le a_{z-1}(t)+a_{z+1}(t),
 \end{aligned}
\]
which is Eq.~\eqref{eq:lightcone-hyp}. Lemma~\ref{lem:lightcone} then
gives a mixing time linear in $N$; the sharper bound of
Eq.~\eqref{eq:word-distance-lower} uses that at most two erasure fronts
are active (Appendix~\ref{app:wordslow}).

\begin{proof}[Proof of Theorem~\ref{thm:1d}]
The rules are computable from $\omega$, and
Proposition~\ref{prop:wordgap} gives the promised stationary state and
gap. If $\ev(\omega)=e$, Proposition~\ref{prop:wordfast}
gives strong rapid mixing. If $\ev(\omega)\ne e$,
Proposition~\ref{prop:wordslow} gives a mixing time linear in $N$. An
algorithm that decides rapid mixing on this class would therefore decide
the word problem of $\mathsf G$.
\end{proof}

The endpoint erasures are essential to the promised OBC
construction. Without them, the nonidentity branch started
from $0^N$ never produces $F$, so the same uniqueness statement
does not extend to translation-invariant PBC.

\section{Undecidability of the stability of strong rapid mixing}
\label{sec:stability}

In this section, we study the stability of strong rapid mixing in 1D.
Fix a finite perturbation-range bound $r_{\rm p}\ge0$. An allowed
perturbation is an additive family
$\mathcal V_N=\sum_Z\mathcal V_{N,Z}$, where every term is a
GKSL generator, supported on a set of
diameter at most $r_{\rm p}$, measured in the physical-chain distance
$|i-j|$. Its local strength is
\begin{equation}
 \norm{\mathcal V}_{\rm loc}
 =\sup_N\max_{i\in\Lambda_N}
       \sum_{Z\ni i}\abs Z\norm{\mathcal V_{N,Z}}_\diamond.
 \label{eq:localstrength}
\end{equation}
A strongly rapidly mixing family is
\emph{stable} if some $\epsilon_0>0$, independent of $N$, ensures
that every allowed perturbation of local strength at most
$\epsilon_0$ has a unique stationary state and satisfies
Eq.~\eqref{eq:srm}.

The rest of this section is organized as follows. We first collect the
general tools: quantum Wasserstein costs with their update matrices
(Sec.~\ref{sec:wasserstein}) and the cascade model
(Sec.~\ref{sec:cascade}). We then define the word-controlled Lindbladian
(Sec.~\ref{sec:layout}), verify its unperturbed promises
(Sec.~\ref{sec:st-promise}), and treat the identity branch
(Sec.~\ref{sec:st-stable}) and the nonidentity branch
(Sec.~\ref{sec:st-slow}).

\subsection{Quantum Wasserstein costs and update matrices}
\label{sec:wasserstein}

Our aim is to show how uniform local decay can lead to rapid mixing
of the full system. The difference between two states is
traceless, but this alone does not identify the contribution of
each site. Following the quantum Wasserstein approach~\cite{DePalma2021,Bakshi2025},
we decompose this difference into terms indexed by sites to study the local contribution. The details are as follows.

\paragraph*{Transport cost.}
A \emph{plan} of a Hermitian traceless operator $Y$ is a decomposition
\begin{equation}
 Y=\sum_iY_i,\qquad Y_i=Y_i^\dagger,\qquad \Tr_iY_i=0,
 \label{eq:plan}
\end{equation}
into pieces that are traceless on one site each. Its \emph{cost vector} $x$ is with component $x_i=\norm{Y_i}_1$, and the \emph{transport cost} is
\begin{equation}
 \mathcal W(Y)=\inf_{\text{plans}}\sum_i\norm{Y_i}_1 .
 \label{eq:transportcost}
\end{equation}
More generally, every Hermitian $\delta$ with $\Tr_Z\delta=0$ has a plan
with pieces labelled by the sites of $Z$.

\begin{lemma}[Norm relation]
\label{lem:telescope}
On a system of $N$ sites,
\begin{equation}
 \norm Y_1\le\mathcal W(Y)\le2N\norm Y_1 .
 \label{eq:Wcomparison}
\end{equation}
\end{lemma}
\noindent Thus, if the transport cost contracts rapidly, the trace norm
also contracts rapidly. Next, we analyze the effective dynamics of the
cost vector.

\paragraph*{Update matrices.}
Let $\Lcal=\sum_Z\mathcal A_Z$, where each $\mathcal A_Z$ is a GKSL
generator supported on a set $Z$ of sites.

\begin{lemma}[Local update matrix]
\label{lem:localupdate}
If $Y$ has a plan with cost vector $x$, then $e^{h\mathcal A_Z}Y$ has a
plan with cost vector $y\le(I+hB_Z)x$, where
\begin{equation}
 (B_Z)_{ji}=
 \begin{cases}
 2\norm{\mathcal A_Z}_\diamond,&i,j\in Z,\\
 0,&\text{otherwise}.
 \end{cases}
 \label{eq:localupdatematrix}
\end{equation}
\end{lemma}
The matrix $B_Z$ is nonnegative, so Lemma~\ref{lem:localupdate} alone
only bounds how cost grows and spreads; it never decreases a cost. A
decay of the cost requires terms that remove local discrepancies. One
such term is an onsite reset
\begin{equation}
 \kappa(\mathcal E_i-\id),\qquad
 \mathcal E_i(Y)=\sigma_i\otimes\Tr_iY,
 \label{eq:reset}
\end{equation}
which replaces site $i$ by a fixed state $\sigma_i$ at rate $\kappa$.
Since $e^{h\kappa(\mathcal E_i-\id)}=e^{-\kappa h}\id
+(1-e^{-\kappa h})\mathcal E_i$ and $\mathcal E_iY_i=0$ whenever
$\Tr_iY_i=0$, the reset acts on a plan as follows:
\begin{equation}
 \begin{gathered}
 e^{h\kappa(\mathcal E_i-\id)}Y_i=e^{-\kappa h}Y_i,
 \end{gathered}
 \label{eq:resetupdate}
\end{equation}
and the pieces at $j\ne i$ remain traceless on $j$. In the cost vector,
the reset therefore contributes $-\kappa$ to the diagonal entry of site
$i$.

\begin{lemma}[Update-matrix principle]
\label{lem:updatematrix}
Let $Q=\sum_ZB_Z$. If $Y$ has a plan with cost vector $x$,
then $e^{t\Lcal}Y$ has a plan with cost vector
\begin{equation}
 y(t)\le e^{tQ}x .
 \label{eq:updateprinciple}
\end{equation}
Consequently, if a weight vector $w>0$ satisfies
$\sum_jw_jQ_{ji}\le c\,w_i$ for every $i$, then
$\sum_iw_iy_i(t)\le e^{ct}\sum_iw_ix_i$.
\end{lemma}

\noindent With $w\equiv1$, the result says that if every column sum of
$Q$ is at most $c$, the total cost grows at most like $e^{ct}$. If
$c=-\gamma<0$, taking the infimum over initial plans gives
$\mathcal W(e^{t\Lcal}Y)\le e^{-\gamma t}\mathcal W(Y)$. Other weights
control where the cost goes; for example, $w_j=e^{\abs{j-i}}$ bounds the
cost that spreads far from a site $i$.

\begin{lemma}[Contraction implies rapid mixing]
\label{lem:wcontract}
Let $T_t$ be a CPTP semigroup, and suppose
$\norm Y_1\le\mathcal W(Y)\le cN\norm Y_1$. If, for some $T>0$ and
$0<\theta<1$, $\mathcal W(T_TY)\le\theta\mathcal W(Y)$ for every Hermitian
traceless $Y$, then $T_t$ has a unique stationary state, its Liouvillian
gap is at least $\log(1/\theta)/T$, and
$d_{N}(t)\le cN\theta^{\lfloor t/T\rfloor}$.
\end{lemma}

\begin{proof}
A finite-dimensional CPTP semigroup has at least one stationary state.
If $\sigma$ and $\sigma'$ are two of them, then $Y=\sigma-\sigma'$ is
Hermitian and traceless with $T_{kT}Y=Y$, so
$\mathcal W(Y)\le\theta^k\mathcal W(Y)$ for every $k$, and $Y=0$. Let
$\sigma$ be the stationary state. For $t=kT+u$ with $0\le u<T$, the trace
norm is contractive under $T_u$, so for every state $\rho$,
\[
 \begin{aligned}
 \tfrac12\norm{T_t(\rho-\sigma)}_1
 &\le\tfrac12\mathcal W\bigl(T_{kT}(\rho-\sigma)\bigr)\\
 &\le\tfrac12\theta^k cN\norm{\rho-\sigma}_1\le cN\theta^k .
 \end{aligned}
\]

For the gap, let $\Lcal V=\lambda V$ with $\lambda\ne0$ and $V\ne0$.
Trace preservation gives $\lambda\Tr V=\Tr\Lcal V=0$, so $V$ is
traceless. Its Hermitian real and imaginary parts,
$A=(V+V^\dagger)/2$ and $B=(V-V^\dagger)/(2\ii)$, are also traceless,
with $V=A+\ii B$ and $\norm{A}_1,\norm{B}_1\le\norm{V}_1$. Since
$T_{kT}V=e^{kT\lambda}V$, and $T_{kT}$ maps the Hermitian traceless
operators $A$ and $B$ to Hermitian traceless operators, the triangle
inequality and $\norm Y_1\le\mathcal W(Y)$ give
\[
 \begin{aligned}
 e^{kT\operatorname{Re}\lambda}\norm V_1
 &=\norm{T_{kT}A+\ii\,T_{kT}B}_1\\
 &\le\mathcal W(T_{kT}A)+\mathcal W(T_{kT}B)\\
 &\le\theta^k cN\bigl(\norm A_1+\norm B_1\bigr)
 \le2cN\theta^k\norm V_1 .
 \end{aligned}
\]
Taking the $k$th root and letting $k\to\infty$ removes the prefactor
$2cN$, and gives $e^{T\operatorname{Re}\lambda}\le\theta$, that is,
$\operatorname{Re}\lambda\le-\log(1/\theta)/T$.
\end{proof}
\noindent These results show the advantage of the quantum Wasserstein
cost. The reason for these neat relations is a microscopic property of
GKSL generators: $\Tr_{Z}[\mathcal A_{Z}(Y)]=0$. The proofs of
Lemmas~\ref{lem:telescope}, \ref{lem:localupdate}
and~\ref{lem:updatematrix} are in Appendix~\ref{app:wasserstein}.

\paragraph*{Stability from local decay.}
Let $R_j$ be commuting idempotent CPTP maps, each acting on site $j$.
We refine plans by splitting every piece into two kinds,
\begin{equation}
 \begin{gathered}
 Y=\sum_j\bigl(Q_j+C_j\bigr),\\
 R_jQ_j=0,\qquad R_jC_j=C_j,\qquad \Tr_jC_j=0 .
 \end{gathered}
 \label{eq:twotype}
\end{equation}
A \emph{removable} piece $Q_j$ is a discrepancy that local decay at $j$
removes; a \emph{residual} piece $C_j$ is a discrepancy that survives
it. Since $R_j$ preserves the trace on site $j$, also $\Tr_jQ_j=0$, so
Eq.~\eqref{eq:twotype} is a plan in the sense of Eq.~\eqref{eq:plan}. We
use the cost $\mathcal W(Y)=\inf\sum_j(\norm{Q_j}_1+\norm{C_j}_1)$ over
such plans. The existence of this decomposition will be shown explicitly in the proof.

\begin{proposition}[Stability from uniform local decay]
\label{prop:localstable}
Let $\{\Lcal_N\}_N$ be a family of generators on chains of $N$ sites,
and suppose $\norm X_1\le\mathcal W(X)\le cN\norm X_1$. For an additive
local perturbation $\mathcal V$ with local strength
$\norm{\mathcal V}_{\rm loc}$ as in Eq.~\eqref{eq:localstrength}, let
$\widetilde T_t=e^{t(\Lcal_N+\mathcal V_N)}$. Suppose there are
$\epsilon_0>0$, $T>0$, $\ell\ge0$ and $\delta,\eta,\zeta\ge0$, independent
of $N$ and of $\mathcal V$, such that for every $N$ and every
$\mathcal V$ with $\norm{\mathcal V}_{\rm loc}\le\epsilon_0$ the
following hold.
\begin{itemize}
\item[(i)] \emph{Local decay.} For every site $j$ and every Hermitian
  $X$,
  $\norm{(\id-R_j)\widetilde T_TX}_1\le\delta\norm X_1$.
\item[(ii)] \emph{Cost propagation.}
For every removable or residual input piece $X_i$ at site $i$
with $\norm{X_i}_1=1$, the output $\widetilde T_T X_i$ admits
a plan as in Eq.~\eqref{eq:twotype} whose total residual cost
and whose removable cost beyond distance $\ell$ from $i$ satisfy
\begin{equation}
 \sum_{j=1}^N \norm{C_j}_1\le\eta,
 \qquad
 \sum_{\substack{1\le j\le N\\ |j-i|>\ell}}
 \norm{Q_j}_1\le\zeta .
 \label{eq:cost-propagation}
\end{equation}
\end{itemize}
If $0<\Theta:=(2\ell+1)\delta+\eta+\zeta<1$, then every such perturbed
generator has a unique stationary state, a Liouvillian gap at least
$\log(1/\Theta)/T$, and
\begin{equation}
 \widetilde d_N(t)\le\frac{c}{\Theta}\,N\,
 e^{-t\log(1/\Theta)/T}.
 \label{eq:localstable-mixing}
\end{equation}
In particular, $\{\Lcal_N\}_N$ is strongly rapidly mixing and has a
stable neighborhood of radius $\epsilon_0$.
\end{proposition}

\begin{proof}
Fix $N$ and an allowed perturbation $\mathcal V$.
For any nonzero removable or residual input piece $Z_i$, set
\[
 X_i:=\frac{Z_i}{\norm{Z_i}_1},
 \qquad
 Y:=\widetilde T_T X_i .
\]
Then $\norm{X_i}_1=1$ and
$\widetilde T_T Z_i=\norm{Z_i}_1 Y$.
We first construct a plan for $Y$ of cost at most $\Theta$.

Let
\[
 \Gamma:=\{j\in\{1,\ldots,N\}: |j-i|\le\ell\},
 \qquad
 R_\Gamma:=\prod_{j\in\Gamma}R_j .
\]
Telescoping the product of the commuting projections $R_j$ gives
\[
 Y=\sum_{j\in\Gamma}\widehat Q_j+R_\Gamma Y,
 \qquad
 \widehat Q_j:=
 \left(\prod_{\substack{k\in\Gamma\\k<j}}R_k\right)(\id-R_j)Y .
\]
Each $\widehat Q_j$ is removable at $j$, since
$R_j(\id-R_j)=0$. By trace-norm contractivity of the $R_k$
and condition~(i),
\[
 \norm{\widehat Q_j}_1
 \le \norm{(\id-R_j)\widetilde T_T X_i}_1
 \le \delta .
\]
Thus the pieces indexed by $\Gamma$ have total cost at most
$|\Gamma|\delta\le(2\ell+1)\delta$.

To decompose the remainder $R_\Gamma Y$, choose the plan
$Y=\sum_j(Q_j^{(0)}+C_j^{(0)})$ supplied by condition~(ii).
Since $R_\Gamma Q_j^{(0)}=0$ for $j\in\Gamma$,
\[
 R_\Gamma Y
 =\sum_{j\notin\Gamma}R_\Gamma Q_j^{(0)}
  +\sum_{j=1}^N R_\Gamma C_j^{(0)} .
\]
Combining this with the telescoping identity gives a plan
$Y=\sum_j(Q_j+C_j)$ with
\[
 Q_j=
 \begin{cases}
   \widehat Q_j, & j\in\Gamma,\\
   R_\Gamma Q_j^{(0)}, & j\notin\Gamma,
 \end{cases}
 \qquad
 C_j=R_\Gamma C_j^{(0)} .
\]
Indeed, commutativity gives $R_jQ_j=0$ and $R_jC_j=C_j$.
Also $\Tr_j C_j=0$: the factors $R_k$ with $k\ne j$ act only
on other sites, and any factor $R_j$ fixes $C_j^{(0)}$.
Hence these pieces satisfy Eq.~\eqref{eq:twotype}.
Using trace-norm contractivity once more and applying the two
bounds in condition~(ii), we obtain
\[
 \begin{aligned}
 \mathcal W(Y)
 &\le \sum_{j\in\Gamma}\norm{\widehat Q_j}_1
      +\sum_{j\notin\Gamma}\norm{Q_j^{(0)}}_1
      +\sum_{j=1}^N\norm{C_j^{(0)}}_1\\
 &\le (2\ell+1)\delta+\zeta+\eta=\Theta .
 \end{aligned}
\]

Multiplying each piece of this plan by $\norm{Z_i}_1$ gives a
plan for $\widetilde T_T Z_i=\norm{Z_i}_1Y$ of cost at most
$\Theta\norm{Z_i}_1$. Now take any admissible input plan for a
Hermitian traceless operator $X$. Applying this construction to
each nonzero input piece and summing the resulting plans gives
a plan for $\widetilde T_TX$ of cost at most $\Theta$ times the
input cost. Taking the infimum over input plans yields
\[
 \mathcal W(\widetilde T_T X)\le\Theta\,\mathcal W(X).
\]
Lemma~\ref{lem:wcontract} therefore gives
\[
 \widetilde d_N(t)
 \le cN\Theta^{\lfloor t/T\rfloor}
 \le \frac{cN}{\Theta}e^{-t\log(1/\Theta)/T}
\]
for the perturbed Lindbladian.
This proves Eq.~\eqref{eq:localstable-mixing} uniformly in $N$
and in the allowed perturbation.
\end{proof}

This proposition gives a sufficient condition for stable rapid
mixing after perturbation: uniform local decay together with bounds on the residual
cost and on the cost that spreads beyond distance $\ell$.
For our construction, it remains to derive these bounds from
the unperturbed dynamics in
Sec.~\ref{sec:st-stable}.

\subsection{A quantum cascade with local feedback}
\label{sec:cascade}
Consider $m$ qubits, $s_j=\ket0\bra1_j$,
$n_j=s_j^\dagger s_j$, and $\widehat n=\sum_j n_j$. Define
\begin{align}
 H_m&=\frac{\ii}{2}\sum_{j=1}^{m-1}
                (s_j^\dagger s_{j+1}-s_{j+1}^\dagger s_j),
 \label{eq:cascadeH}\\
 J_0&=s_1,\quad J_j=s_j-s_{j+1}\ (1\le j<m),\quad J_m=s_m,
 \nonumber\\
 \mathcal C_m&=-\ii[H_m,\,\cdot\,]+\sum_{j=0}^m\Dcal[J_j].
 \label{eq:cascade}
\end{align}
For $m=1$, both endpoint terms are retained, giving
$\mathcal C_1=2\Dcal[s_1]$.

The unidirectional nature of the coupling is evident in the
Heisenberg picture. A direct calculation gives
\begin{equation}
 \mathcal C_m^*(s_j)=
 \begin{cases}
  -s_j+(1-2n_j)s_{j+1}, & 1\le j<m,\\[2pt]
  -s_m, & j=m,
 \end{cases}
 \label{eq:cascade_directionality}
\end{equation}
where $\mathcal C_m^*$ is the Heisenberg adjoint of
$\mathcal C_m$. Thus, site $j+1$ drives site $j$, producing
a cascade in the direction $m\to m-1\to\cdots\to1$.
This absence of reverse influence results from the cancellation
between coherent and dissipative hopping, the familiar
cascaded-system mechanism \cite{Gardiner1993,Carmichael1993}.
Lindbladian dynamics with a cascaded effect is usually unstable to
perturbations that connect the endpoints, like the classical stochastic
model with non-symmetric hopping~\cite{HenkelSchutz1994,HurowitzCohen2016,Rakovszky2024}. To make this perturbation
local, we use a folded cascade model here.

We now introduce the basic properties of this cascade model that we will
use.

\begin{proposition}[Unperturbed quantum module]
\label{prop:cascade}
For every $m\ge1$, $\mathcal C_m$ has the unique stationary
state $P_0=\ket{0^m}\bra{0^m}$ and spectral gap exactly one.
For every density operator $\rho$ and every $t\ge0$,
\begin{equation}
 \tfrac12\norm{e^{t\mathcal C_m}(\rho)-P_0}_1
 \le \sqrt{2^m-1}\,e^{-t/4}.
 \label{eq:cascademix}
\end{equation}
\end{proposition}

\begin{proof}
Let $E_{\eta,\xi}=\ket{\eta}\bra{\xi}$ for
$\eta,\xi\in\{0,1\}^m$, and define
\[
 n(\eta):=\sum_{j=1}^m\eta_j,\quad
 w(\eta):=\sum_{j=1}^m j\eta_j,\quad
 T:=\sum_{j=1}^{m-1}s_j^\dagger s_{j+1}.
\]
Here $n(\eta)$ counts excitations and $w(\eta)$ sums their
positions to label the unidirectional behavior. Using
$\sum_{\ell=0}^m J_\ell^\dagger J_\ell
=2\widehat n-T-T^\dagger$ and substituting $H_m$ into the
generator gives its action on each matrix unit:
\begin{equation}
 \begin{aligned}
 \mathcal C_m(E_{\eta,\xi})
 &=-[n(\eta)+n(\xi)]E_{\eta,\xi}\\
 &\quad+\ket{T\eta}\bra{\xi}+\ket{\eta}\bra{T\xi}\\
 &\quad+\sum_{\ell=0}^m
       \ket{J_\ell\eta}\bra{J_\ell\xi}.
 \end{aligned}
 \label{eq:cascade-nojump}
\end{equation}
We write $\ket{B\eta}:=B\ket{\eta}$ for any operator $B$. Each nonzero
term in $T\ket{\eta}$ moves an excitation from $j+1$ to $j$,
preserving $n(\eta)$ and lowering $w(\eta)$ by one. In the last
line, each $J_\ell$ removes one excitation on each side, so every
nonzero recycling term lowers $n(\eta)+n(\xi)$ by two.

Order the matrix units lexicographically by increasing
\[
 (r,z):=\bigl(n(\eta)+n(\xi),\,w(\eta)+w(\xi)\bigr).
\]
Every hopping term lowers $z$ at fixed $r$, and every recycling
term lowers $r$. With input matrix units represented by columns,
$\mathcal C_m$ is therefore upper block triangular. Within a
fixed $(r,z)$ block, only the first line of
Eq.~\eqref{eq:cascade-nojump} contributes. The diagonal block
is thus $-r$ times the identity. The eigenvalues are consequently
$-r$ for $r=0,\ldots,2m$. Only the vacuum matrix unit
$P_0=\ket{0^m}\bra{0^m}$ has $r=0$, and
$\mathcal C_m(P_0)=0$. Hence $P_0$ is the unique stationary
state. Since $r=1$ occurs, the Liouvillian gap is exactly one.

For the mixing bound, define the weighted occupation
\[
 V_m:=\sum_{j=1}^m 2^{j-1}n_j .
\]
The adjoint generator acts on the local occupations as
\[
 \begin{aligned}
 \mathcal C_m^*(n_j)
 &=-2n_j+s_j^\dagger s_{j+1}+s_{j+1}^\dagger s_j,
 &&1\le j<m,\\
 \mathcal C_m^*(n_m)&=-2n_m .
 \end{aligned}
\]
Positivity of $(s_j-s_{j+1})^\dagger(s_j-s_{j+1})$ gives
\[
 s_j^\dagger s_{j+1}+s_{j+1}^\dagger s_j
 \le n_j+n_{j+1}.
\]
Multiplying by $2^{j-1}$ and summing yields
\begin{equation}
 \begin{aligned}
 \mathcal C_m^*(V_m)
 &\le -2V_m+\sum_{j=1}^{m-1}2^{j-1}(n_j+n_{j+1})\\
 &=-\tfrac12V_m-\tfrac12n_1-2^{m-1}n_m\\
 &\le-\tfrac12V_m .
 \end{aligned}
 \label{eq:weighted}
\end{equation}
For $\rho_t=e^{t\mathcal C_m}(\rho)$, it follows that
\[
 \frac{d}{dt}\Tr(V_m\rho_t)
 \le-\tfrac12\Tr(V_m\rho_t).
\]
Since $0\le V_m\le(2^m-1)I$, integration gives
$\Tr(V_m\rho_t)\le(2^m-1)e^{-t/2}$ for every initial state
$\rho$. Finally, every nonvacuum basis configuration has
weighted occupation at least one, so $I-P_0\le V_m$.
Applying Eq.~\eqref{eq:purebridge} to the vacuum state and using
$I-P_0\le V_m$, we obtain
\begin{equation*}
 \begin{aligned}
 \tfrac12\norm{\rho_t-P_0}_1
 &\le \sqrt{\Tr(V_m\rho_t)}\\
 &\le \sqrt{2^m-1}\,e^{-t/4}.
 \end{aligned}
 \qedhere
\end{equation*}
\end{proof}

Fold a module of length $m=2n$ into $n$ physical sites, each
containing qubits $a_j,b_j$, in the path order
\begin{equation}
 (a_1,\ldots,a_n,b_n,\ldots,b_1).
 \label{eq:fold}
\end{equation}
Qubits interact either on neighboring physical sites
or at the onsite turn $(a_n,b_n)$. The two open ends
$(a_1,b_1)$ are on the same physical site. An onsite perturbation on the open
ends,
\begin{equation}
 h_\epsilon=\ii\epsilon(s_m^\dagger s_1-s_1^\dagger s_m),
 \quad 0<\epsilon<1,
 \label{eq:feedback}
\end{equation}
has norm $\epsilon$ and generator diamond norm at most
$2\epsilon$.

\begin{proposition}[Arbitrarily weak feedback produces a slow mode]
\label{prop:feedback}
Let $m\ge4$ and $\epsilon>0$. Consider the perturbed generator
\begin{equation}
 \begin{gathered}
 \mathcal C_{m,\epsilon}
 =-\ii[H_{m,\epsilon},\,\cdot\,]
  +\sum_{\ell=0}^{m}\Dcal[J_\ell],\\
 H_{m,\epsilon}
 =H_m+\ii\epsilon(s_m^\dagger s_1-s_1^\dagger s_m),
 \end{gathered}
 \label{eq:feedback-generator}
\end{equation}
with the original jump operators $J_\ell$ unchanged.
Its unique stationary state is $P_0=\ket{0^m}\bra{0^m}$.
There exists a normalized one-excitation state $\ket v$
such that, for every $t\ge0$,
\begin{equation}
 \tfrac12
 \norm{e^{t\mathcal C_{m,\epsilon}}
       (\ket v\bra v)-P_0}_1
 =e^{-2g_mt},
 \label{eq:feedback-distance}
\end{equation}
where
\begin{equation}
 0<g_m\le\frac{a_\epsilon}{m-2},
 \qquad
 a_\epsilon=\log\frac{1+\epsilon^2}{\epsilon}.
 \label{eq:slowrate}
\end{equation}
\end{proposition}

\begin{proof}
\emph{Stationary state.} The feedback term is a Hamiltonian that
conserves $\widehat n$, and the jumps are unchanged, so $P_0$ stays
stationary and
$\mathcal C_{m,\epsilon}^*(\widehat n)=-\sum_\ell J_\ell^\dagger J_\ell$.
A stationary state therefore has zero loss rate
$\sum_\ell\Tr(J_\ell^\dagger J_\ell\rho)$, so it is supported on the
common kernel of the $J_\ell$. This kernel is spanned by $\ket{0^m}$,
since $s_1\ket\psi=0$ and $(s_j-s_{j+1})\ket\psi=0$ force
$s_j\ket\psi=0$ for all $j$. Hence the stationary state is still unique.

\emph{The slow mode.} Write
$\mathcal C_{m,\epsilon}(\rho)=A\rho+\rho A^\dagger
+\sum_\ell J_\ell\rho J_\ell^\dagger$ with
$A=-\ii H_{m,\epsilon}-\frac12\sum_\ell J_\ell^\dagger J_\ell$. Both
parts of $A$ conserve $\widehat n$, so $A$ maps the one-excitation space
$\mathcal H_1=\operatorname{span}\{\ket j=s_j^\dagger\ket{0^m}\}$ to
itself, and
\[
 A_\epsilon=A\big|_{\mathcal H_1}
 =-I+S+\epsilon\bigl(\ket m\bra1-\ket1\bra m\bigr),
\]
with $S=\sum_{j<m}\ket j\bra{j+1}$. Every jump maps $\mathcal H_1$ to
the vacuum and annihilates the vacuum. Hence, for $\ket v\in\mathcal H_1$,
\begin{equation}
 \mathcal C_{m,\epsilon}(\ket v\bra v)
 =A_\epsilon\ket v\bra v+\ket v\bra vA_\epsilon^\dagger
 +\bra v\textstyle\sum_\ell J_\ell^\dagger J_\ell\ket v\,P_0 :
 \label{eq:feedback-onestate}
\end{equation}
the jump term only recycles weight into $P_0$ and does not act back on
the one-excitation part.
Write $\ket v=\sum_{j=1}^mv_j\ket j$. Since $(S v)_j=v_{j+1}$, the
components of $A_\epsilon\ket v$ are
\[
 (A_\epsilon v)_j=
 \begin{cases}
 -v_1+v_2-\epsilon v_m, & j=1,\\
 -v_j+v_{j+1}, & 2\le j\le m-1,\\
 -v_m+\epsilon v_1, & j=m .
 \end{cases}
\]
We look for an eigenvector with eigenvalue $-(1-r)$. In the bulk, this
requires $v_{j+1}=rv_j$: the loss at site $j$ is partly refilled by the
cascade from site $j+1$, so a geometric profile decays at the reduced
rate $1-r$. Without feedback, the last line would force $rv_m=0$, and
no such mode exists. With feedback, the two ends require
$\epsilon v_1=rv_m$ and $v_2-\epsilon v_m=rv_1$. Choosing $v_2=\epsilon$,
the bulk and the right end give
\[
 v_j=\epsilon r^{j-2}\ (2\le j\le m),\qquad v_1=r^{m-1},
\]
and the left end becomes
\begin{equation}
 r^{m-2}(r^2+\epsilon^2)=\epsilon .
 \label{eq:feedbackroot}
\end{equation}
The left-hand side increases from $0$ to $1+\epsilon^2>\epsilon$ on
$[0,1]$, so there is a unique root $r\in(0,1)$. Normalizing $\ket v$, we
obtain $A_\epsilon\ket v=-g_m\ket v$ with $g_m=1-r>0$.

By Eq.~\eqref{eq:feedback-onestate} and
$A_\epsilon+A_\epsilon^\dagger
=-\sum_\ell J_\ell^\dagger J_\ell|_{\mathcal H_1}$,
\[
 \begin{aligned}
 \mathcal C_{m,\epsilon}(\ket v\bra v)
 &=-2g_m\ket v\bra v
   -\bra v(A_\epsilon+A_\epsilon^\dagger)\ket v\,P_0\\
 &=-2g_m\bigl(\ket v\bra v-P_0\bigr).
 \end{aligned}
\]
The span of $\ket v\bra v$ and $P_0$ is therefore invariant, and
\begin{equation}
 e^{t\mathcal C_{m,\epsilon}}(\ket v\bra v)
 =e^{-2g_mt}\ket v\bra v+(1-e^{-2g_mt})P_0 .
 \label{eq:feedbackstate}
\end{equation}
Since $\ket v\perp\ket{0^m}$, the trace distance to $P_0$ is exactly
$e^{-2g_mt}$. Finally, Eq.~\eqref{eq:feedbackroot} gives
$-(m-2)\log r=\log[(r^2+\epsilon^2)/\epsilon]\le a_\epsilon$, because
$r<1$. Together with $g_m=1-r\le-\log r$, this yields
Eq.~\eqref{eq:slowrate}.
\end{proof}

It should be mentioned that the stationary state of this cascade model, with
or without the endpoint perturbation, is the vacuum state; it does not
accumulate around the boundary. However, the relaxation of a
single-particle excitation can still be very slow (proportional to the
system size), because the dissipation smooths the differences of the
amplitude rather than damping each site. For a single-particle
excitation that is uniform in the bulk, the dissipation starts only from
the boundary, and the bulk dissipation follows the difference that
propagates from the boundary into the bulk. The slowing down from the
boundary connection comes from the boundary matching with a slowly
decaying mode, whose initial shape is a geometrically decaying boundary
state. It should be mentioned that, even with the boundary perturbation,
the decay time of the slow mode is also proportional to the system size
$m$. However, when there are $B$ decoupled blocks, the permitted error
for one block is required to be of order $\delta/B$ for a global error
$\delta$, and the two situations respond differently to this factor
$1/B$.

Specifically, the mixing estimate of the unperturbed module
has the form
\begin{equation}
d_m(t)
\le \min\{1,e^{\alpha m-\lambda t}\},
 \label{eq:module-unperturbed}
\end{equation}
where $\alpha,\lambda>0$ are independent of $m$.
Consequently, reaching an error $\eta$ requires at most
$O(m+\log(1/\eta))$ time.
For the perturbed slow mode,
reaching the same error instead
requires $\Theta(m\log(1/\eta))$ time.
The size-dependent prefactor in the first estimate produces
an additive time cost, whereas the size-dependent decay rate
in the second multiplies the cost of increasing accuracy.

\begin{figure*}[t]
\centering
\begin{tikzpicture}[
  x=1cm,y=1cm,font=\small,
  cf/site/.style={rounded corners=7pt,draw=black!30,fill=black!3},
  cf/qubit/.style={circle,draw=blue!55!black,fill=white,
    minimum size=7.2mm,inner sep=0pt},
  cf/flow/.style={-{Latex[length=2.0mm,width=1.45mm]},
    line width=.85pt,draw=blue!55!black},
  cf/feedback/.style={densely dashed,line width=.85pt,draw=orange!70!black},
  cf/block/.style={rounded corners=4pt,draw=black!45,line width=.55pt},
  cf/dot/.style={circle,draw=blue!55!black,fill=white,
    minimum size=2.8mm,inner sep=0pt},
  cf/smallflow/.style={-{Latex[length=1.5mm,width=1.1mm]},
    draw=blue!55!black,line width=.7pt},
  cf/title/.style={anchor=west,font=\small\bfseries}
]
\node[cf/title] at (-.92,2.55) {(a) Folded cascade};
\foreach \x/\idx in {0/1,1.65/2,4.85/n}{
  \draw[cf/site] (\x-.47,-.34) rectangle (\x+.47,1.77);
  \node[cf/qubit] (cfA\idx) at (\x,1.36) {$a_{\idx}$};
  \node[cf/qubit] (cfB\idx) at (\x,.07) {$b_{\idx}$};
}
\draw[cf/flow] (cfA2)--(cfA1);
\draw[cf/flow] (cfB1)--(cfB2);
\node (cfTopDots) at (3.25,1.36) {$\cdots$};
\node (cfBotDots) at (3.25,.07) {$\cdots$};
\draw[cf/flow] (cfAn)--(cfTopDots);
\draw[cf/flow] (cfTopDots)--(cfA2);
\draw[cf/flow] (cfB2)--(cfBotDots);
\draw[cf/flow] (cfBotDots)--(cfBn);
\draw[cf/flow] (cfBn)--(cfAn);
\draw[cf/feedback] (cfA1)--(cfB1)
  node[midway,left=2pt,fill=black!3,inner sep=1pt] {$h_\epsilon$};
\node[font=\footnotesize] at (2.43,-.70) {$n=m/2$ physical sites};
\begin{scope}[xshift=7.10cm]
  \node[cf/title] at (-.40,2.55) {(b) Independent copies};
  \foreach \x/\idx in {0/1,2.50/2,6.00/B}{
    \begin{scope}[xshift=\x cm]
      \draw[cf/block] (-.36,-.34) rectangle (1.62,1.77);
      \foreach \z in {0,1.26}{
        \node[cf/dot] at (\z,1.28) {};
        \node[cf/dot] at (\z,.15) {};
      }
      \draw[cf/smallflow] (1.10,1.28)--(.16,1.28);
      \draw[cf/smallflow] (.16,.15)--(1.10,.15);
      \draw[cf/smallflow] (1.26,.31)--(1.26,1.12);
      \draw[cf/feedback] (0,.31)--(0,1.12);
      \node[font=\footnotesize] at (.63,-.70) {Module $\idx$};
    \end{scope}
  }
  \node at (4.88,.71) {$\cdots$};
\end{scope}
\end{tikzpicture}
\caption{(a) A cascade of $m=2n$ qubits folded onto $n$ physical
sites. Solid arrows point from path position $j+1$
to $j$. The dashed link is the perturbed onsite feedback $h_\epsilon$
between the two ends. (b) $B$ independent copies of the same module,
each with its own pair of endpoints.}
\label{fig:folded-cascade-blocks}
\end{figure*}
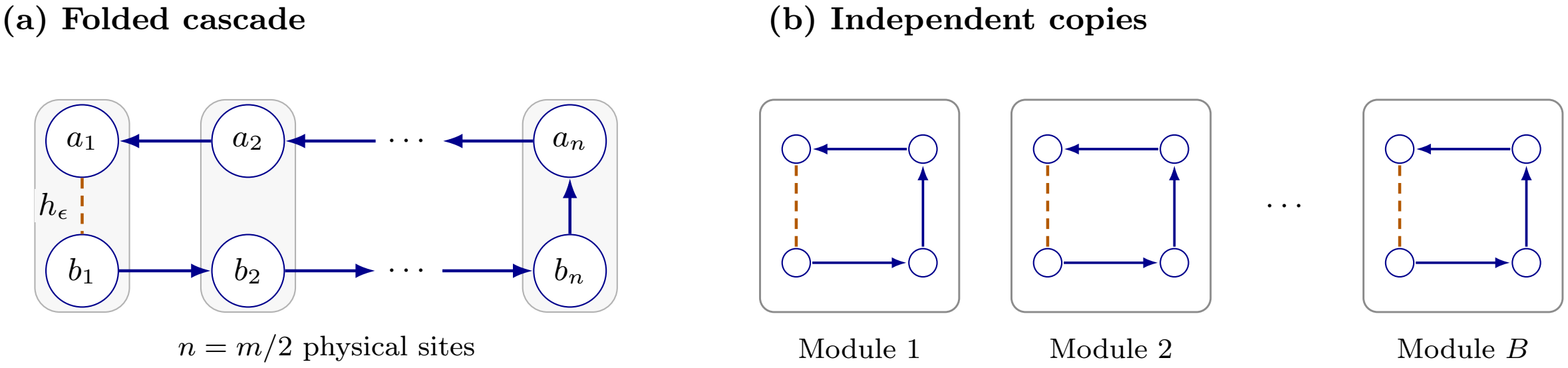

We now consider $B$ independent copies of the folded module,
as shown in Fig.~\ref{fig:folded-cascade-blocks}(b).
To reach a small global error $\delta$, each module must
therefore have a residual excitation weight of order
$\delta/B$.
Thus we have the mixing time in this blocked cascaded model:
\begin{equation}
t_{\rm mix}^{(0)}(\delta)
=O\!\left(m+\log\frac{B}{\delta}\right),
\qquad
t_{\rm mix}^{(\epsilon)}(\delta)
=\Omega\!\left(m\log\frac{B}{\delta}\right).
 \label{eq:replica-heuristic}
\end{equation}
Choosing $B=\exp[\Theta(m)]$ yields an $O(m)$
unperturbed mixing bound and an $\Omega(m^2)$
perturbed mixing lower bound.

The following lemma states both estimates precisely
(Appendix~\ref{app:replicas}).

\begin{lemma}[Replicated modules]
\label{lem:replicas}
Let $\mathcal C=\sum_a\mathcal C_{m_a}$ act on independent cascades
indexed by $a$, and put $\Xi=\sum_a(2^{m_a}-1)$.
(i) For every density matrix $\rho$, $\tfrac12\norm{e^{t\mathcal C}(\rho)-P_0}_1\le\sqrt\Xi\,
e^{-t/4}$.
(ii) Suppose $B$ of the modules have the same length $m\ge4$ and carry
the feedback of Eq.~\eqref{eq:feedback}. Start them in the slow state
$\ket v$ of Proposition~\ref{prop:feedback} and all other qubits in the
vacuum. Then
\begin{equation}
 \tfrac12\norm{\rho_t-P_0}_1=1-\bigl(1-e^{-2g_mt}\bigr)^B,
 \label{eq:replicas-general}
\end{equation}
and at $t_*=(m-2)\log B/(4a_\epsilon)$ this distance is at least
$1-e^{-\sqrt B}$.
\end{lemma}

\subsection{A word-controlled local Lindbladian}
\label{sec:layout}

\paragraph*{Input and mechanism.}

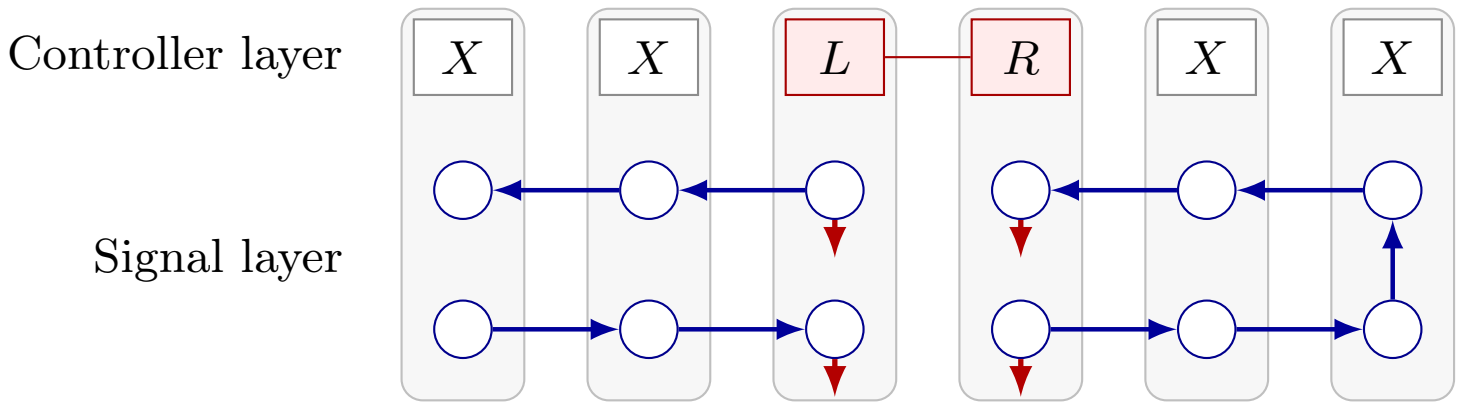
\begin{figure*}[t]
\centering
\begin{tikzpicture}[
  x=1.23cm,y=1cm,font=\small,>=latex,
  site/.style={draw=black!25,fill=black!3,rounded corners=4pt},
  ctrl/.style={draw=black!45,fill=white,minimum width=6.5mm,
               minimum height=5mm,inner sep=0pt},
  tag/.style={ctrl,draw=red!65!black,fill=red!8},
  spin/.style={circle,draw=blue!55!black,fill=white,
               minimum size=3.8mm,inner sep=0pt},
  flow/.style={->,draw=blue!60!black,line width=.85pt},
  loss/.style={->,draw=red!70!black,line width=1pt}
]

\foreach \j in {0,...,5}{
  \draw[site] (\j-.33,-.43) rectangle (\j+.33,2.16);
  \node[spin] (a\j) at (\j,.96) {};
  \node[spin] (b\j) at (\j,.04) {};
}
\node[anchor=east] at (-.55,1.84) {Controller layer};
\node[anchor=east] at (-.55,.50) {Signal layer};

\foreach \j in {0,1,4,5}
  \node[ctrl] at (\j,1.84) {$X$};
\node[tag] (Ltag) at (2,1.84) {$L$};
\node[tag] (Rtag) at (3,1.84) {$R$};
\draw[red!65!black] (Ltag.east)--(Rtag.west);

\foreach \j/\k in {0/1,1/2,3/4,4/5}{
  \draw[flow] (a\k)--(a\j);
  \draw[flow] (b\j)--(b\k);
}
\draw[flow] (b5)--(a5);

\foreach \p in {a2,b2,a3,b3}
  \draw[loss] (\p.south)--++(0,-.25);

\end{tikzpicture}
\caption{A controller layer coupled to a folded signal cascade.
When adjacent controller sites carry $LR$, the two cascade bonds
across that edge are replaced by onsite losses on their four
endpoint qubits (downward arrows).}
\label{fig:stability}
\end{figure*}

Similar to the decision problem of rapid mixing in 1D, we map the word
problem to a class of Lindbladians: every input word corresponds to a
Lindbladian. The picture is that the previous 1D model provides a
controller layer, which decides the evolution of a signal layer
consisting of blocks of the cascade model. When
$\ev(\omega)=e$, the state $\ket{LR}$ appears everywhere
in the evolution of the controller layer. This turns on the onsite
dissipation in the signal layer, which causes a strong onsite
dissipation and makes strong rapid mixing stable. When
$\ev(\omega)\neq e$, no $\ket{LR}$ appears, and the signal
layer follows the blocks of the cascade model, which are unstable to a
local perturbation connecting the endpoints. This picture is shown in Fig.~\ref{fig:stability}

It should be mentioned that we do not choose the controller layer to be
the model for 1D rapid mixing, because that model breaks rapid mixing
when $\ev(\omega)\neq e$. We therefore choose a controller
layer without the erasure source, and add an onsite reset term to keep
the stationary state unique and the dynamics rapidly mixing in every
case. Since the initialization channel is always present, the onsite
reset channel does not obstruct the appearance of $\ket{LR}$ when
$\ev(\omega)=e$. We give the detailed reduction in the
following.

\paragraph*{Local degrees of freedom.}
Each site of the OBC chain $\Lambda_N=\{1,\ldots,N\}$ contains one
controller and two signal qubits:
\begin{equation}
 \begin{gathered}
 \mathcal S=\Sigma\sqcup\{0,L,R,X\},\qquad d_{\rm c}=|\mathcal S|,\\
 \mathsf h_i=\mathbb C^{\mathcal S}\otimes\mathbb C_a^2
                         \otimes\mathbb C_b^2,
 \qquad d=4d_{\rm c}.
 \end{gathered}
 \label{eq:st-control-space}
\end{equation}
Here $0$ is a controller blank, $X$ is a reset separator, and $L,R$
are tags. Signal vacuum states are written $\ket{00}_{\rm s}$ to
distinguish them from the controller blank. The dimension $d$ is
fixed independently of both $\omega$ and $N$.

\paragraph*{Controller initialization and local updates.}
Write $m_\omega:=|\omega|$ for the length of the input word.
For each equal-length rule $u\to v$, insert the unit-rate jump
$\ket v\bra u$ at every allowed translation. We take all relators to be nonempty and include a jump for
$u\to v$ only when $u\ne v$. The entire rule
list is
\begin{align}
 u&\longrightarrow L\omega R,
 &&u\in\mathcal S^{m_\omega+2}\setminus\{L\omega R\},
 \nonumber\\
 r_j^{\pm1}&\longleftrightarrow0^{|r_j|},
 &&j=1,\ldots,s,
 \nonumber\\
 aa^{-1}&\longleftrightarrow00,\quad a0\longleftrightarrow0a,
 &&a\in\Sigma,
 \nonumber\\
 Rb&\longrightarrow0R,
 &&b\in\mathcal S,
 \nonumber\\
 0R&\longrightarrow R0.
 \label{eq:st-controller-rules}
\end{align}
The rules are similar to those of the 1D rapid-mixing construction.
However, there is no erasure symbol $F$; the symbol $X$, unlike $F$, is
turned into other states by initialization. Also, there is no source
channel for $X$ other than the reset below.

Let $\mathcal K_Z^\omega$ collect all rule dissipators supported on
$Z$. Let $\mathcal E_i^{\rm c}$ reset the controller at site $i$:
\begin{equation}
 \mathcal E_i^{\rm c}(Y)
 =(\ket X\bra X)_{{\rm c},i}\otimes\Tr_{{\rm c},i}Y.
 \label{eq:st-reset}
\end{equation}
The partial trace removes only that controller factor. On the full system, this map
acts as the identity on all signal factors. Define
\begin{equation}
 \mathcal K^\omega
 =\kappa_\omega\sum_{i=1}^N(\mathcal E_i^{\rm c}-\id)
   +\sum_Z\mathcal K_Z^\omega.
 \label{eq:st-controller}
\end{equation}
Fix the input word $\omega$. Index the unit-rate controller rules
listed above by $\alpha=1,\ldots,M_\omega$, counting the two
directions of a reversible rule separately and retaining
multiplicities. Let $r_\alpha$ be the number of consecutive sites
on which rule $\alpha$ acts.

Fix a physical site $x$. A translate of rule $\alpha$ starting
at $y$ has support $Z=\{y,\ldots,y+r_\alpha-1\}$. It contains $x$
only if $y\le x\le y+r_\alpha-1$. Thus at most $r_\alpha$
translates of this rule involve $x$.
For the update-matrix estimate, each such channel is weighted
by the number of sites in its support, since a discrepancy at
$x$ can contribute cost at any site in $Z$. Let
$\mathcal K_Z^\omega$ be the sum of the rule dissipators with
support $Z$. Since each dissipator has diamond norm at most two,
by the triangle inequality,
\begin{equation}
 \sup_{N,x}\sum_{Z\ni x}|Z|\,\norm{\mathcal K_Z^\omega}_\diamond
 \le J_{\rm c},
 \qquad
 J_{\rm c}:=2\sum_{\alpha=1}^{M_\omega}r_\alpha^2.
 \label{eq:st-Jc}
\end{equation}
We choose the controller reset rate
\begin{equation}
 \kappa_\omega:=4J_{\rm c}+1.
 \label{eq:st-controller-strength}
\end{equation}
This rate is independent of the chain length $N$.

For a physical edge $e=(i,i+1)$, set
\begin{equation}
 D_e=\ket{LR}\bra{LR}_{e},\qquad O_e=I-D_e.
 \label{eq:st-detector}
\end{equation}
These projectors are used as the switch for the channels in the signal
layer.

\paragraph*{Signal layout.}
Section~\ref{sec:cascade} suggests the layout: modules of length
$\Theta(\log N)$ and so many of these independent cascade models that $\log B=\Theta(\log N)$.
Consider $N>256$, we set
\begin{equation}
 n=\bigl\lfloor\tfrac14\log_2N\bigr\rfloor\ge2,\qquad m=2n,\qquad
 B=\lfloor N/n\rfloor ,
 \label{eq:stage}
\end{equation}
and partition the first $nB$ sites into $B$ consecutive modules of $n$
sites. After partitioning the chain into complete modules of $n$ physical
sites, fewer than $n$ sites remain at the right end. On each
remaining site $i$, the two signal qubits undergo independent onsite
losses generated by $2\Dcal[s_{a,i}]+2\Dcal[s_{b,i}]$.
For $n\ge2$, the definitions of $m$ and $B$ give
\begin{equation}
 2^m\le\min\{B,\sqrt N\},
 \qquad
 \log N<6n\log 2 .
 \label{eq:replicacount}
\end{equation}

\paragraph*{Controlled signal bonds.}
Number the physical sites of the chain from $1$ to $N$ and the
modules from $1$ to $B$. Module $a$ starts at $x_a:=(a-1)n+1$
and occupies the physical sites $x_a,\ldots,x_a+n-1$.
Within this module, the two qubits $a_k$ and $b_k$ share physical
site $x_a+k-1$, for $1\le k\le n$. The path index $j$ runs from
$1$ to $2n$ in the folded order $(a_1,\ldots,a_n,b_n,\ldots,b_1)$.
For each bond $(j,j+1)$ along this path, let $e(j)$ denote the
physical edge on which its controller reads the pair $LR$:
\begin{equation}
 e(j)=
 \begin{cases}
 (x_a+j-1,\,x_a+j),&1\le j<n,\\
 (x_a+n-2,\,x_a+n-1),&j=n,\\
 (x_a+2n-j-1,\,x_a+2n-j),&n<j<2n.
 \end{cases}
 \label{eq:st-edge}
\end{equation}
The first and last cases are the physical edge that the bond itself
crosses; the middle case is the onsite term, which is assigned the edge
immediately to its left. With $D_j=D_{e(j)}$ and
$O_j=I-D_j$, use
\begin{align}
 H_j^{\rm cut}
 &=O_j\otimes\frac{\ii}{2}
       (s_j^\dagger s_{j+1}-s_{j+1}^\dagger s_j),
 \nonumber\\
 J_{j,0}&=O_j\otimes(s_j-s_{j+1}),
 \nonumber\\
 J_{j,1}&=D_j\otimes s_j,\qquad
 J_{j,2}=D_j\otimes s_{j+1}.
 \label{eq:st-controlled-bond}
\end{align}
Keep the fixed losses $s_1,s_m$ at both ends of each module.
Let $\mathcal S_Z$ collect the indexed
Hamiltonian generators and dissipators in
Eq.~\eqref{eq:st-controlled-bond},
including the path-end losses and the isolated losses outside the
modules. The full generator is
\begin{equation}
 \Lcal_N^\omega
 =\mathcal K^\omega\otimes\id_{\rm sig}
   +\sum_Z\mathcal S_Z.
 \label{eq:layoutgenerator}
\end{equation}
All signal supports are onsite or nearest neighbor. The full
interaction range is finite, with support length at most
\begin{equation}
 r_\omega=\max\{2,m_\omega+2,\max_j|r_j|\},
 \label{eq:st-range}
\end{equation}
but it can depend on the input word.

In a controller basis configuration, $D_j=0$ gives the original
cascade bond, which is the case when no $LR$ is present on the edge
$e(j)$, whereas $D_j=1$ replaces that bond by the two losses
$\Dcal[s_j]+\Dcal[s_{j+1}]$.

\subsection{Unperturbed promises}
\label{sec:st-promise}

The controller is a rewriting chain with strong onsite resets,
and the signal layer is a set of cascades whose bonds are switched by
the controller. We first treat the controller alone, then the signal
layer on top of it.

\begin{lemma}[Controller relaxation]
\label{lem:st-controller}
For every input $\omega$ and every $N$, $\mathcal K^\omega$ has a
unique stationary state $\tau_{\omega,N}$, which is diagonal. For every
Hermitian traceless controller operator $Y$,
\begin{equation}
 \norm{e^{t\mathcal K^\omega}Y}_1\le2Ne^{-\gamma_\omega t}\norm Y_1,
 \label{eq:st-controller-trace-contraction}
\end{equation}
and the controller gap is at least $\gamma_\omega:=\kappa_\omega-2J_{\rm c}=2J_{\rm c}+1\ge1$.
\end{lemma}

\begin{proof}
Let $\mathcal W_{\rm c}$ be the transport cost of
Eq.~\eqref{eq:transportcost} for controller operators.
Lemma~\ref{lem:telescope} gives
\begin{equation}
 \norm Y_1\le\mathcal W_{\rm c}(Y)\le2N\norm Y_1 .
 \label{eq:st-controller-cost}
\end{equation}
Each term of Eq.~\eqref{eq:st-controller} enters through
Lemma~\ref{lem:localupdate} and Eq.~\eqref{eq:resetupdate}. A rewriting
term $\mathcal K_Z^\omega$ moves cost from any site of $Z$ to every site
of $Z$ at rate $2\norm{\mathcal K_Z^\omega}_\diamond$. The reset at $i$,
with $\sigma_i=\ket X\bra X$, adds $-\kappa_\omega$ to the diagonal entry
of site $i$. By
Lemma~\ref{lem:updatematrix}, the cost vector evolves under
$Q=-\kappa_\omega I+\sum_ZB_Z$. Column $i$ of $\sum_ZB_Z$ has $\abs Z$
entries $2\norm{\mathcal K_Z^\omega}_\diamond$ for every $Z\ni i$, so its
sum is at most $2\sum_{Z\ni i}\abs Z\norm{\mathcal K_Z^\omega}_\diamond
\le2J_{\rm c}$. Every column sum of $Q$ is therefore at most
$-\kappa_\omega+2J_{\rm c}=-\gamma_\omega$, and
\[
 \mathcal W_{\rm c}\bigl(e^{t\mathcal K^\omega}Y\bigr)
 \le e^{-\gamma_\omega t}\,\mathcal W_{\rm c}(Y).
\]
Together with Eq.~\eqref{eq:st-controller-cost}, this gives
Eq.~\eqref{eq:st-controller-trace-contraction}. Applied at any fixed time
$T$ with $\theta=e^{-\gamma_\omega T}$, Lemma~\ref{lem:wcontract} gives a
unique stationary state $\tau_{\omega,N}$ and a gap of at least
$\gamma_\omega=2J_{\rm c}+1\ge1$. Finally, the rewriting jumps and the
resets map diagonal operators to diagonal operators, so the evolution of
a diagonal initial state stays diagonal and converges to
$\tau_{\omega,N}$. Hence $\tau_{\omega,N}$ is diagonal.
\end{proof}
Next, we study properties of the signal layer.
\begin{lemma}[Triangular structure of the signal layer]
\label{lem:st-triangular}
Order the signal matrix units $\ket\eta\bra\xi$ by the number of
excitations and then by their positions along the signal paths. In this
order $\Lcal_N^\omega$ is block triangular, and its spectrum is
\begin{equation}
 \spec(\Lcal_N^\omega)=\bigcup_{\eta,\xi}
 \bigl(\spec(\mathcal K^\omega)-c_{\eta\xi}\bigr),
 \label{eq:st-spectrum}
\end{equation}
where $c_{\eta\xi}\ge1$ unless $\eta=\xi=0$. Hence $\Delta_N\ge1$.
\end{lemma}

\begin{proof}
Each folded module forms a signal path, and each isolated signal
qubit forms a path of length one. Label a qubit by its path $a$
and its position $j$ along that path. For a signal basis
configuration $\eta$, let $\eta_{a,j}\in\{0,1\}$ denote the
occupation of this qubit, and define
\[
 n(\eta):=\sum_{a,j}\eta_{a,j},
 \qquad
 w(\eta):=\sum_{a,j}j\,\eta_{a,j}.
\]

For each bond $b=(a,j)$ joining positions $j$ and $j+1$, let
$O_b$ be its open-bond projector and set
$T_b:=s_{a,j}^\dagger s_{a,j+1}$. Since $O_b+D_b=I_{\rm c}$,
the diagonal loss on each bond is independent of the controller.
Including the fixed endpoint and isolated-qubit losses, direct
substitution of Eq.~\eqref{eq:st-controlled-bond} gives, for
$X=A\otimes\ket{\eta}\bra{\xi}$ and any controller operator $A$,
\begin{equation}
 \begin{aligned}
 \Lcal_N^\omega(X)
 &=\bigl[\mathcal K^\omega(A)-c_{\eta\xi}A\bigr]
     \otimes\ket{\eta}\bra{\xi}\\
 &\quad+\sum_b O_bA\otimes T_b\ket{\eta}\bra{\xi}\\
 &\quad+\sum_b AO_b\otimes\ket{\eta}\bra{\xi}T_b^\dagger\\
 &\quad+\sum_\mu J_\mu XJ_\mu^\dagger ,
 \end{aligned}
 \label{eq:st-diagblock}
\end{equation}
where $c_{\eta\xi}:=n(\eta)+n(\xi)$ and $\mu$ runs over all
signal-layer jumps.

Order the signal matrix units $\ket{\eta}\bra{\xi}$
lexicographically by increasing $(c_{\eta\xi},w(\eta)+w(\xi))$.
Each nonzero hopping term moves one excitation from $j+1$ to $j$
on the ket or the bra, lowering the second label by one at fixed
$c_{\eta\xi}$. Each nonzero recycling term removes one excitation
on each side, lowering $c_{\eta\xi}$ by two. Thus only the first
line of Eq.~\eqref{eq:st-diagblock} preserves the label.

With input matrix units represented by columns, $\Lcal_N^\omega$
is therefore upper block triangular. Its diagonal block at
$\ket{\eta}\bra{\xi}$ is $\mathcal K^\omega-c_{\eta\xi}\id$,
which gives Eq.~\eqref{eq:st-spectrum}. Only the vacuum matrix
unit has $c_{\eta\xi}=0$. Its block is $\mathcal K^\omega$, with
a simple zero eigenvalue and gap at least one by
Lemma~\ref{lem:st-controller}. Every other block has
$c_{\eta\xi}\ge1$. Since the spectrum of $\mathcal K^\omega$ lies
in the closed left half-plane, every eigenvalue of these shifted
blocks has real part at most $-1$. Hence zero is simple and
$\Delta_N\ge1$.
\end{proof}
Similarly, to analyze the mixing time of the cascade model by weighted signal occupation, we study the evolution of this quantity here.

\begin{lemma}[Weighted signal occupation]
\label{lem:st-weight}
Let $V=\sum_a\sum_{j=1}^{m_a}2^{j-1}n_{a,j}$, where $a$ runs over the
signal paths, including isolated qubits as paths of length one, and let
$P=I_{\rm c}\otimes P_{\rm vac}$. Then we have,
\begin{equation}
 \begin{gathered}
 I-P\le V,\qquad
 (\Lcal_N^\omega)^*(V)\le-\tfrac12V,\qquad
 \norm V_\infty\le2N^2.
 \end{gathered}
 \label{eq:st-global-weight}
\end{equation}
\end{lemma}

\noindent A cut bond replaces the cascade coupling by two losses, which
can only increase the decay of $V$, so the bound of
Proposition~\ref{prop:cascade} survives for every controller state
(Appendix~\ref{app:st-signal}).

\begin{proposition}[Unperturbed relaxation for every input]
\label{lem:layoutpromise}
\label{prop:st-controller}
For every input word $\omega$ and every finite $N$, the
generator $\Lcal_N^\omega$ has the unique stationary state
\begin{equation}
 \rho_{\infty,N}
 =\tau_{\omega,N}\otimes P_{\rm vac},
 \label{eq:st-stationary}
\end{equation}
where $\tau_{\omega,N}$ is the unique diagonal stationary
state of $\mathcal K^\omega$ and $P_{\rm vac}$ is the
vacuum projector of all signal qubits.
The full Liouvillian gap is at least one, and
\begin{equation}
 d_N(t)\le\min\{1,5Ne^{-t/8}\}.
 \label{eq:backgroundmix}
\end{equation}
Consequently, for $0<\delta<1$,
\begin{equation}
 t_{\rm mix}^{(N)}(\delta)
 \le8\log(5N/\delta).
 \label{eq:st-promise-tmix}
\end{equation}
\end{proposition}
\begin{proof}
Write $\Phi_{N,t}:=e^{t\Lcal_N^\omega}$. Every signal Hamiltonian
term and every signal jump annihilates the signal vacuum. Hence,
for every controller operator $A$,
\begin{equation}
 \Lcal_N^\omega(A\otimes P_{\rm vac})
 =\mathcal K^\omega(A)\otimes P_{\rm vac}.
 \label{eq:st-vac-invariant}
\end{equation}
Since $\tau_{\omega,N}$ is stationary for $\mathcal K^\omega$,
the state $\rho_{\infty,N}=\tau_{\omega,N}\otimes P_{\rm vac}$
is stationary for $\Lcal_N^\omega$. Lemma~\ref{lem:st-triangular}
gives a simple zero eigenvalue and $\Delta_N\ge1$, so this
stationary state is unique.

Let $\rho_t:=\Phi_{N,t}(\rho)$ for an arbitrary initial state
$\rho$, and set $P:=I_{\rm c}\otimes P_{\rm vac}$. Write
$\Tr_{\rm sig}$ for the partial trace over all signal qubits.
The channel
\[
 \mathcal E_{\rm sig}(X)
 :=\Tr_{\rm sig}(X)\otimes P_{\rm vac}
\]
replaces the signals by the vacuum and preserves the reduced
controller state. At time $t/2$, insert this replacement to
split the error into two terms:
\begin{equation}
 \begin{aligned}
 \rho_t-\rho_{\infty,N}
 &=\Phi_{N,t/2}\bigl(
   \rho_{t/2}-\mathcal E_{\rm sig}(\rho_{t/2})\bigr)\\
 &\quad+\Phi_{N,t/2}\bigl(\mathcal E_{\rm sig}(\rho_{t/2})
   -\rho_{\infty,N}\bigr).
 \end{aligned}
 \label{eq:st-promise-split}
\end{equation}

\emph{Signal error.}
Let $p:=\Tr[(I-P)\rho_{t/2}]$ be the probability of finding a
signal excitation at time $t/2$. By Lemma~\ref{lem:st-weight},
\[
 p\le\Tr(V\rho_{t/2})
 \le e^{-t/4}\Tr(V\rho)
 \le 2N^2e^{-t/4}.
\]
Since the signal vacuum is pure, $P\rho_{t/2}P$ has the form
$A\otimes P_{\rm vac}$ and is fixed by $\mathcal E_{\rm sig}$.
Thus
\[
 \rho_{t/2}-\mathcal E_{\rm sig}(\rho_{t/2})
 =(\id-\mathcal E_{\rm sig})(\rho_{t/2}-P\rho_{t/2}P).
\]
By trace-norm contractivity and Eq.~\eqref{eq:gentle},
\[
 \begin{aligned}
 &\tfrac12\norm{\Phi_{N,t/2}\bigl(
   \rho_{t/2}-\mathcal E_{\rm sig}(\rho_{t/2})\bigr)}_1\\
 &\quad\le\tfrac12\norm{\rho_{t/2}
                 -\mathcal E_{\rm sig}(\rho_{t/2})}_1\\
 &\quad\le\norm{\rho_{t/2}-P\rho_{t/2}P}_1\\
 &\quad\le 2\sqrt p
 \le 2\sqrt{2}\,Ne^{-t/8}.
 \end{aligned}
\]

\emph{Controller error.}
Let $\rho_{\rm c}:=\Tr_{\rm sig}(\rho_{t/2})$ be the controller
state at time $t/2$. By Eq.~\eqref{eq:st-vac-invariant}, the
signals remain in the vacuum after replacement, so the second
term in Eq.~\eqref{eq:st-promise-split} equals
\[
 \bigl(e^{(t/2)\mathcal K^\omega}(\rho_{\rm c})
       -\tau_{\omega,N}\bigr)\otimes P_{\rm vac}.
\]
Tensoring with $P_{\rm vac}$ preserves the trace norm.
Applying Lemma~\ref{lem:st-controller} to the traceless operator
$\rho_{\rm c}-\tau_{\omega,N}$ and using
$\norm{\rho_{\rm c}-\tau_{\omega,N}}_1\le2$ gives
\[
 \tfrac12\norm{e^{(t/2)\mathcal K^\omega}(\rho_{\rm c})
                  -\tau_{\omega,N}}_1
 \le 2Ne^{-\gamma_\omega t/2}
 \le 2Ne^{-t/8},
\]
where $\gamma_\omega\ge1$.

Combining the two estimates in Eq.~\eqref{eq:st-promise-split}
gives
\[
 \tfrac12\norm{\rho_t-\rho_{\infty,N}}_1
 \le (2\sqrt{2}+2)Ne^{-t/8}
 \le 5Ne^{-t/8}.
\]
Taking the
supremum over $\rho$ yields $d_N(t)\le\min\{1,5Ne^{-t/8}\}$.
Consequently, for $0<\delta<1$,
\[
 t_{\rm mix}^{(N)}(\delta)\le 8\log(5N/\delta).
 \qedhere
\]
\end{proof}

\subsection{The identity branch: local relaxation and stability}
\label{sec:st-stable}

The proof has two steps. First, a finite certificate gives local decay
of the signal occupation at every site. We prove this by a matrix
analysis of the controller (Lemma~\ref{lem:st-certificate}), which we
then carry to the signal layer (Lemmas~\ref{lem:st-joint}
and~\ref{lem:st-blockrow}). Second, we show that this local decay
survives weak perturbations and verify the two conditions of
Proposition~\ref{prop:localstable} (Lemmas~\ref{lem:st-plans}
and~\ref{lem:st-complete}).

\paragraph*{Local decay in the signal layer.}
Let $G_N$ be the evolution generator of the controller on the diagonal space as $(\mathcal K^\omega)^*(\Pi_\eta)=\sum_\xi(G_N)_{\eta\xi}\Pi_\xi$, in the convention of Eq.~\eqref{eq:population}. For an edge $e$,
let $\mathbf D_e$ be the diagonal matrix with entries
$\bra\eta D_e\ket\eta$. The matrix $G_N-\mathbf D_e$ describes the
controller with an additional unit loss whenever the detector $D_e$ is
on.

\begin{lemma}[Controller certificate with detector loss]
\label{lem:st-certificate}
Suppose $\ev(\omega)=e$. There are $\ell_\omega\ge2$ and
$a_\omega\in(0,e^{-1}/2]$, independent of $N$, such that for every edge
$e=(x,x+1)$ with $x+\ell_\omega-1\le N$,
\begin{equation}
 \norm{e^{G_N-\mathbf D_e}}_{\ell^1\to\ell^1}
 \le1-a_\omega.
 \label{eq:st-killed-certificate}
\end{equation}
\end{lemma}

\begin{proof}
\emph{The route.}
Since $\ev(\omega)=e$, choose a finite rewriting sequence that
takes $\omega 0^{\ell-|\omega|}$ to $0^\ell$, where $\ell$ is
its workspace length and $S_\omega$ is its number of local updates.
Set $\ell_\omega:=\ell+2$ to include the two tags. From any
configuration $a_0$ on $I=\{x,\ldots,x+\ell_\omega-1\}$,
initialize $L\omega R$ at $x$, move $R$ right by
$\ell-|\omega|$ sites, apply the $S_\omega$ updates, and move $R$
left through the $\ell$ blanks. This gives a configuration $a_k$
with $LR$ on $e=(x,x+1)$ in at most
$k\le 1+(\ell-|\omega|)+S_\omega+\ell\le K_\omega:=S_\omega+3\ell_\omega$
unit-rate steps inside $I$.

\emph{Applying the two lemmas.} Let $\mathbf D_{e,I}$ be the
diagonal detector matrix on configurations of $I$: its entry at $a$
is one precisely when $a$ has $LR$ at $e$.
Thus $\mathbf D_e=\mathbf D_{e,I}\otimes\mathrm{Id}$, and
\[
 G_N-\mathbf D_e=(G_I-\mathbf D_{e,I})\otimes\mathrm{Id}
 +\mathrm{Id}\otimes G_{I^c}+G_\partial
\]
as in Lemma~\ref{lem:exterior}. The detector depends only on the
configuration in $I$ and $G_{I^c}$ still has zero column sums. Only finitely many translates
of each rule meet $I$. Hence there are constants $\beta_\omega$ and
$\Lambda_\omega$, independent of $N$, that bound the total rate of the
updates crossing the boundary of $I$ and the total exit rate inside $I$,
including resets and the detector. Fix an initial controller configuration $c_0=(a_0,b_0)$.
For any controller configuration $c=(a,b)$, let $a$ and $b$
denote its restrictions to $I$ and $I^c$, respectively. Define
the weight at $c$ and its marginal on $I$ by
\[
 p(c,t):=\bigl(e^{t(G_N-\mathbf D_e)}\bigr)_{c,c_0},
 \qquad
 p_I(a,t):=\sum_b p((a,b),t).
\]

Since the successful route ends at $a_k$ with $LR$ on $e$,
every exterior configuration $b$ gives $(a_k,b)|_e=LR$.
Applying Lemma~\ref{lem:exterior} to the marginal and then
Lemma~\ref{lem:pathweight} to the $k$ updates inside $I$ gives
\begin{equation}
 \begin{aligned}
 \sum_{c:\,c|_e=LR}p(c,t)
 &\ge p_I(a_k,t)\\
 &\ge e^{-\beta_\omega t}
      \bigl(e^{t(G_I-\mathbf D_{e,I})}\bigr)_{a_k,a_0}\\
 &\ge e^{-(\beta_\omega+\Lambda_\omega)t}\frac{t^k}{k!}.
 \end{aligned}
 \label{eq:st-route-weight}
\end{equation}

\emph{Loss of total weight.}
Let $S(t):=\sum_c p(c,t)$. Since $G_N$ has zero column sums,
\[
 \frac{dS(t)}{dt}=-\sum_{c:\,c|_e=LR}p(c,t),\qquad S(0)=1.
\]
Integrating Eq.~\eqref{eq:st-route-weight} and using
$k\le K_\omega$, we obtain
\[
 \begin{aligned}
 1-S(1)
 &\ge \int_0^1 e^{-(\beta_\omega+\Lambda_\omega)t}
                \frac{t^k}{k!}\,dt\\
 &\ge \frac{e^{-(\beta_\omega+\Lambda_\omega)}}{(k+1)!}
 \ge \frac{e^{-(\beta_\omega+\Lambda_\omega)}}{(K_\omega+1)!}
 =:a_\omega .
 \end{aligned}
\]
Thus the column of $e^{G_N-\mathbf D_e}$ indexed by $c_0$ has
sum $S(1)\le1-a_\omega$. This holds for every $c_0$. Since the
matrix is entrywise nonnegative, its induced $\ell^1$ norm is
its largest column sum, proving Eq.~\eqref{eq:st-killed-certificate}.
Finally, $0<a_\omega\le e^{-1}/2$ because $\Lambda_\omega\ge1$
and $K_\omega\ge1$.
\end{proof}

\noindent To use Lemma~\ref{lem:st-certificate} for the signals, we
follow the signal excitation together with the controller configuration.
Let $\rho_t=e^{t\Lcal_N^\omega}(\rho)$. In the following comparison,
$j$ labels a signal position, including its path label implicitly, so
positions in different modules have distinct indices. Let $\nu(j)$
be its successor on that path; terminal and isolated positions have
none. The controller configurations are $\eta\in\mathcal S^N$.
Define the joint weights
$p_j(\eta,t)=\Tr[(\ket\eta\bra\eta\otimes n_j)\rho_t]$, the probability
that the controller is in $\eta$ and position $j$ is excited, and the
column vectors $\mathbf p_j(t)=(p_j(\eta,t))_\eta$, and concatenate
them into $\mathbf p(t):=(\mathbf p_j(t))_j$. Let $\mathbf D_j$ be
the detector matrix of the edge $e(j)$ assigned to the bond from $j$ to
$\nu(j)$, and $\mathbf D_j=\mathrm{Id}$ at terminal and isolated
positions, where the fixed loss acts.

\begin{lemma}[Joint controller--signal comparison]
\label{lem:st-joint}
For every initial density matrix,
\begin{equation}
 \mathbf p_j'(t)
 \le
 (G_N-\mathbf D_j-\mathrm{Id})\mathbf p_j(t)
 +\mathbf p_{\nu(j)}(t)
 \label{eq:st-joint-comparison}
\end{equation}
componentwise, with $\mathbf p_{\nu(j)}=0$ when $j$ has no successor.
Consequently $\mathbf p(t)\le e^{t\mathsf Q_N}\mathbf p(0)$, where
$\mathsf Q_N$ is specified by
\begin{equation}
 (\mathsf Q_N)_{jk}
 =\begin{cases}
 G_N-\mathbf D_j-\mathrm{Id},&k=j,\\
 \mathrm{Id},&k=\nu(j),\\
 0,&\text{otherwise}.
 \end{cases}
 \label{eq:st-Q}
\end{equation}
\end{lemma}

\begin{proof}
Let $\Pi_\eta=\ket\eta\bra\eta$ and $d_j(\eta)=(\mathbf D_j)_{\eta\eta}$,
and recall that
$(\mathcal K^\omega)^*(\Pi_\eta)=\sum_\xi(G_N)_{\eta\xi}\Pi_\xi$.
The signal terms contain the controller only through the diagonal
operators $O_j$ and $D_j$, which commute with $\Pi_\eta$, and
$\Pi_\eta O_j=[1-d_j(\eta)]\Pi_\eta$. Taking $A=\Pi_\eta$ in
Eq.~\eqref{eq:st-adjoint-n} of Appendix~\ref{app:st-signal} gives
\[
 \begin{aligned}
 \frac{d}{dt}p_j(\eta,t)={}&\sum_\xi(G_N)_{\eta\xi}p_j(\xi,t)
 -2p_j(\eta,t)\\
 &+[1-d_j(\eta)]\Tr[(\Pi_\eta\otimes C_j)\rho_t],
 \end{aligned}
\]
with $C_j=s_j^\dagger s_{\nu(j)}+s_{\nu(j)}^\dagger s_j$. Since
$\Pi_\eta\otimes(s_j-s_{\nu(j)})^\dagger(s_j-s_{\nu(j)})\ge0$, the last
trace is at most $p_j(\eta,t)+p_{\nu(j)}(\eta,t)$. This gives Eq.~\eqref{eq:st-joint-comparison}. At
terminal and isolated positions, the end loss gives
$\mathbf p_j'\le(G_N-2\,\mathrm{Id})\mathbf p_j$, the same form with
$\mathbf D_j=\mathrm{Id}$. Applying the comparison principle of
Lemma~\ref{lem:metzler}(iii) in Appendix~\ref{app:proofs} to the differential inequality above gives
\[
 \mathbf p(t)\le e^{t\mathsf Q_N}\mathbf p(0)
\]
componentwise.
\end{proof}

\begin{lemma}[Block-row contraction]
\label{lem:st-blockrow}
Suppose $\ev(\omega)=e$. For a block vector
$\mathbf v=(\mathbf v_j)_j$, with $\mathbf v_j=(v_j(\eta))_\eta$, define
\begin{equation}
 \begin{aligned}
 \norm{\mathbf v}_{\infty,1}&:=\max_j\sum_\eta|v_j(\eta)|,\\
 \norm{M}_{\infty,1}&:=
 \sup_{\mathbf v\ne0}\frac{\norm{M\mathbf v}_{\infty,1}}
                              {\norm{\mathbf v}_{\infty,1}}.
 \end{aligned}
 \label{eq:st-blocknorm}
\end{equation}
The second expression is the induced norm of a block matrix. Then
\begin{equation}
 \begin{gathered}
 \norm{e^{2\mathsf Q_N}}_{\infty,1}
 \le\theta_\omega:=1-\frac{a_\omega e^{-2}}{(2\ell_\omega)!}<1,\\
 \norm{e^{t\mathsf Q_N}}_{\infty,1}\le1\quad(t\ge0).
 \end{gathered}
 \label{eq:st-full-comparison-contraction}
\end{equation}
\end{lemma}

\begin{proof}
Put $A_j:=G_N-\mathbf D_j$. Its off-diagonal entries are
nonnegative and its column sums are nonpositive. Hence
$e^{tA_j}$ is entrywise nonnegative and
$\norm{e^{tA_j}}_{\ell^1\to\ell^1}\le1$ for $t\ge0$.

\emph{Path expansion.}
Here $j$ labels a signal qubit along its path. Set $j_0=j$
and $j_{r+1}=\nu(j_r)$ until reaching the terminal position
$j_{h_j}$. Only the input positions $j_0,\ldots,j_{h_j}$ can
contribute to output position $j$, so all other blocks in row
$j$ of $e^{t\mathsf Q_N}$ vanish.

For $1\le r\le h_j$, iterating along this path gives
\[
 \begin{aligned}
 (e^{t\mathsf Q_N})_{j,j_r}
 &=e^{-t}E_{j,r}(t),\\
 E_{j,r}(t)
 &=\int_{\Delta_r(t)}
   \prod_{\ell=0}^{r}e^{(s_\ell-s_{\ell+1})A_{j_\ell}}
   \,ds_1\cdots ds_r ,
 \end{aligned}
\]
where $s_0=t$, $s_{r+1}=0$, and
$\Delta_r(t)=\{0\le s_r\le\cdots\le s_1\le t\}$.
The factors are ordered from left to right in increasing $\ell$.
The common factor $e^{-t}$ comes from the diagonal shift
$-\mathrm{Id}$. For $r=0$, set $E_{j,0}(t):=e^{tA_j}$.

Each exponential factor has induced $\ell^1$ norm at most one,
and $\Delta_r(t)$ has volume $t^r/r!$. Therefore
\[
 \sum_k\norm{(e^{t\mathsf Q_N})_{jk}}_{\ell^1\to\ell^1}
 \le e^{-t}\sum_{r=0}^{h_j}\frac{t^r}{r!}\le1.
\]
The induced $\norm{\cdot}_{\infty,1}$ norm is bounded by the
largest such block-row sum, proving nonexpansivity.

\emph{Rows with a uniform contraction.}
Set
\[
 M:=e^{\mathsf Q_N},
 \qquad
 R_j:=\sum_k\norm{M_{jk}}_{\ell^1\to\ell^1},
\]
where $k$ runs over all signal positions. The preceding estimate
gives $R_j\le1$ and
$\norm{M_{j,j_r}}_{\ell^1\to\ell^1}\le e^{-1}/r!$.

Call a position controlled if its detector has a complete
workspace or if it is terminal or isolated. At a position $j$
with a complete workspace, $\ev(\omega)=e$ and
Lemma~\ref{lem:st-certificate} give
$\norm{e^{A_j}}_{\ell^1\to\ell^1}\le1-a_\omega$.
At a terminal or isolated position, the fixed losses give
$A_j=G_N-\mathrm{Id}$. Since $e^{G_N}$ is column stochastic,
$\norm{e^{A_j}}_{\ell^1\to\ell^1}=e^{-1}\le1-a_\omega$.
Thus every controlled row satisfies
\[
 \begin{aligned}
 R_j
 &\le e^{-1}\left(1-a_\omega+
                 \sum_{r=1}^{h_j}\frac1{r!}\right)\\
 &\le1-\delta_\omega,
 \qquad \delta_\omega:=e^{-1}a_\omega .
 \end{aligned}
\]

\emph{Combining the two contributions.}
Fix an arbitrary row $j$. Define the sets of path steps
\[
 \begin{aligned}
 \mathcal C_j
 &:=\{r\in\{0,\ldots,h_j\}:j_r\text{ is controlled}\},\\
 \mathcal U_j
 &:=\{0,\ldots,h_j\}\setminus\mathcal C_j.
 \end{aligned}
\]
For $r\in\mathcal C_j$ we use $R_{j_r}\le1-\delta_\omega$,
and for $r\in\mathcal U_j$ we use $R_{j_r}\le1$.
Block multiplication, the triangle inequality, and
submultiplicativity give
\[
 \begin{aligned}
 \sum_k\norm{(M^2)_{jk}}_{\ell^1\to\ell^1}
 &\le\sum_{r=0}^{h_j}
       \norm{M_{j,j_r}}_{\ell^1\to\ell^1}R_{j_r}\\
 &\le e^{-1}(1-\delta_\omega)
       \sum_{r\in\mathcal C_j}\frac1{r!}\\
 &\quad+e^{-1}\sum_{r\in\mathcal U_j}\frac1{r!}\\
 &=e^{-1}\sum_{r=0}^{h_j}\frac1{r!}
   -a_\omega e^{-2}\sum_{r\in\mathcal C_j}\frac1{r!}\\
 &\le1-a_\omega e^{-2}\sum_{r\in\mathcal C_j}\frac1{r!}.
 \end{aligned}
\]

Let $r_*:=\min\mathcal C_j$, which exists because the terminal
position is controlled. The preceding $r_*$ positions are
uncontrolled and hence have incomplete workspaces. They are
distinct signal qubits in the last $\ell_\omega$ physical
sites, each of which carries two signal qubits. Consequently
$r_*\le2\ell_\omega$, and
\[
 \sum_{r\in\mathcal C_j}\frac1{r!}
 \ge\frac1{r_*!}\ge\frac1{(2\ell_\omega)!}.
\]
Since $M^2=e^{2\mathsf Q_N}$, taking the maximum over rows yields
\[
 \norm{e^{2\mathsf Q_N}}_{\infty,1}
 \le1-\frac{a_\omega e^{-2}}{(2\ell_\omega)!}.
\]
This proves Eq.~\eqref{eq:st-full-comparison-contraction}.
\end{proof}

\begin{proposition}[A finite certificate gives local signal relaxation]
\label{prop:st-local-signal}
If $\ev(\omega)=e$, there are $C_\omega,c_\omega>0$, independent
of $N$, position and initial state, such that
\begin{equation}
 T_t^*(n_i^{\rm s})\le f_\omega(t)I,
 \qquad
 f_\omega(t)=C_\omega e^{-c_\omega t},
 \label{eq:st-local-signal}
\end{equation}
where $T_t=e^{t\Lcal_N^\omega}$ and
$n_i^{\rm s}=I-\ket{00}\bra{00}_{{\rm s},i}$.
\end{proposition}

\noindent This follows from Lemmas~\ref{lem:st-joint}
and~\ref{lem:st-blockrow}, with $C_\omega=2/\theta_\omega$ and
$c_\omega=-\tfrac12\log\theta_\omega$ (Appendix~\ref{app:st-blockrow}).

\paragraph*{From local decay to stability.}
For the stability estimate we use two types of local discrepancy. At
site $i$, let $\ket a_{{\rm c},i}$ run over the controller basis states,
and define
\begin{equation}
 \begin{aligned}
 \Delta_i(Y)&=\sum_a\bigl(\ket a\bra a_{{\rm c},i}\otimes I\bigr)\,Y\,
 \bigl(\ket a\bra a_{{\rm c},i}\otimes I\bigr),\\
 \mathcal E_i^{\rm s}(Y)&=\ket{00}\bra{00}_{{\rm s},i}\otimes
 \Tr_{{\rm s},i}Y .
 \end{aligned}
 \label{eq:st-local-maps}
\end{equation}
With the controller reset $\mathcal E_i^{\rm c}$ defined before
Eq.~\eqref{eq:st-controller}, set
\begin{equation}
 R_i=\Delta_i\mathcal E_i^{\rm s},\qquad
 \mathcal E_i=\mathcal E_i^{\rm c}\mathcal E_i^{\rm s}.
 \label{eq:st-projections}
\end{equation}
These are commuting idempotent CPTP maps, and $R_i\mathcal E_i=\mathcal E_iR_i=\mathcal E_i$. The two types of component at site $i$ are
\begin{equation}
 \begin{split}
 \mathcal Q_i&=\{Y=Y^\dagger:R_iY=0\},\\
 \mathcal C_i&=\{Y=Y^\dagger:R_iY=Y,\ \mathcal E_iY=0\}.
 \end{split}
 \label{eq:st-types}
\end{equation}
Explicitly, $R_iY=Y$ means
\begin{equation}
 Y=\sum_a\ket a\bra a_{{\rm c},i}\otimes\ket{00}\bra{00}_{{\rm s},i}
 \otimes Y_a.
 \label{eq:st-Ctype}
\end{equation}
Here $Y_a$ is the operator on all sites other than $i$ obtained
by taking the local matrix element of $Y$ in
$\ket a_{{\rm c},i}\otimes\ket{00}_{{\rm s},i}$.
Each $Y_a$ is Hermitian, and $\mathcal E_iY=0$ is equivalent
to $\sum_aY_a=0$. Thus $\mathcal Q_i$
contains the signal excitations and the controller coherences at $i$,
and $\mathcal C_i$ the classical controller discrepancies at $i$ with
vacuum signals at $i$. Let
$\mathcal W_N$ be the transport cost of the two-type plans of
Eq.~\eqref{eq:twotype} with these projections, where the removable
pieces lie in $\mathcal Q_i$ and the residual pieces in $\mathcal C_i$.

For a two-type plan
\begin{equation}
 \begin{gathered}
 Y(t)=\sum_{j=1}^N\bigl(Q_j(t)+C_j(t)\bigr),\\
 Q_j(t)\in\mathcal Q_j,\qquad C_j(t)\in\mathcal C_j,
 \end{gathered}
 \label{eq:st-plan-t}
\end{equation}
write $u_j(t):=\norm{Q_j(t)}_1$ and
$v_j(t):=\norm{C_j(t)}_1$. Its total cost and total residual
cost are, respectively,
\begin{equation}
 U(t):=\sum_{j=1}^N\bigl(u_j(t)+v_j(t)\bigr),
 \qquad
 C(t):=\sum_{j=1}^N v_j(t).
 \label{eq:st-costs}
\end{equation}

\begin{lemma}[Cost propagation]
\label{lem:st-plans}
For every Hermitian traceless $Y$,
$\norm Y_1\le\mathcal W_N(Y)\le6N\norm Y_1$.
Let $\mathcal V$ be an allowed perturbation with
$\epsilon=\norm{\mathcal V}_{\rm loc}\le1$, and set
$\widetilde T_t=e^{t(\Lcal_N^\omega+\mathcal V_N)}$.
For every $Y_i\in\mathcal Q_i\cup\mathcal C_i$ with
$\norm{Y_i}_1=1$, there exists a propagated plan for
$\widetilde T_tY_i$ satisfying
\begin{equation}
 \begin{aligned}
 U(t)&\le e^{\mu_\omega t},\\
 C(t)&\le e^{-\gamma_\omega t}
           +2\epsilon t e^{\mu_\omega t},\\
 \sum_{\substack{1\le j\le N\\|j-i|>\ell}}
       \bigl(u_j(t)+v_j(t)\bigr)
 &\le e^{\mu_\omega^*t-\ell}
 \end{aligned}
 \label{eq:st-cost-growth}
\end{equation}
for all $t\ge0$ and $\ell\ge0$, where
$\mu_\omega,\mu_\omega^*>0$ are independent of $N$ and
$\mathcal V$.
\end{lemma}

\begin{proof}
\emph{Comparison.} Telescoping a traceless $Y$ with the maps $\mathcal E_i$
(Eq.~\eqref{eq:telescope} in Appendix~\ref{app:wasserstein}) gives $Y=\sum_iY_i$ with $\mathcal E_iY_i=0$ and
$\norm{Y_i}_1\le2\norm Y_1$. Then $(\id-R_i)Y_i\in\mathcal Q_i$ and
$R_iY_i\in\mathcal C_i$, with total cost at most $3\norm{Y_i}_1$, which
gives the factor $6N$.

\emph{Compatibility.} For $Z\subseteq\Lambda_N$, set
$R_Z:=\prod_{j\in Z}R_j$ and
$\mathcal E_Z:=\prod_{j\in Z}\mathcal E_j$.
Products denote composition; these local maps commute, so the order
does not matter. The model satisfies
\begin{equation}
 [\mathcal K_Z,R_j]=0,\quad
 R_Z\mathcal S_Z=\mathcal S_ZR_Z=0,\quad
 R_i\mathcal E^{\rm c}_i=\mathcal E_i .
 \label{eq:st-compatible}
\end{equation}
Each rank-one rewriting jump reads a diagonal source block and
outputs a diagonal target block, and its source projector
$J^\dagger J$ is diagonal. Thus $\mathcal K_Z$ commutes with
controller dephasing and, since it acts only on controllers,
with signal replacement. This gives $[\mathcal K_Z,R_j]=0$.

The identity $\mathcal S_ZR_Z=0$ follows because $R_Z$ replaces
the signals in $Z$ by the vacuum, which every signal Hamiltonian
term and jump annihilates. For the reverse order, the diagonal
controller projections ensure that each diagonal controller
block evolves under a trace-preserving signal generator.
Tracing over the signals in $Z$ therefore gives zero in each
such block. Controller dephasing removes the off-diagonal
blocks, yielding $R_Z\mathcal S_Z=0$.

Finally, $\Delta_i\mathcal E_i^{\rm c}=\mathcal E_i^{\rm c}$
because $\ket X\bra X$ is diagonal. Since the controller and
signal resets commute, $R_i\mathcal E_i^{\rm c}
=\mathcal E_i^{\rm c}\mathcal E_i^{\rm s}=\mathcal E_i$.

\emph{One short step.}
The perturbed generator consists of controller resets,
controller rewriting terms $\mathcal K_Z^\omega$,
controlled signal terms $\mathcal S_Z$, and perturbations
$\mathcal V_Z$:
\[
 \begin{aligned}
 \widetilde{\Lcal}_N^\omega
 &=\kappa_\omega\sum_i(\mathcal E_i^{\rm c}-\id)\\
 &\quad+\sum_Z
   (\mathcal K_Z^\omega+\mathcal S_Z+\mathcal V_Z).
 \end{aligned}
\]
Here $\mathcal K_Z^\omega$ excludes the controller resets.

Let $Y\in\mathcal Q_i$ or $Y\in\mathcal C_i$ be an input
component labeled by site $i$. Choose one local term
\[
 \mathcal X\in
 \{\mathcal K_Z^\omega,\mathcal S_Z,\mathcal V_Z\},
 \qquad i\in Z.
\]
For a time step $h\ge0$, its exact increment is
\[
 \begin{aligned}
 e^{h\mathcal X}Y&=Y+\delta,\\
 \delta
 &:=(e^{h\mathcal X}-\id)Y
   =\int_0^h e^{s\mathcal X}\mathcal X(Y)\,ds.
 \end{aligned}
\]
Since $\mathcal X(Y)$ is Hermitian and
$e^{s\mathcal X}$ is CPTP,
\[
 \begin{aligned}
 \norm{\delta}_1
 &\le\int_0^h
       \norm{e^{s\mathcal X}\mathcal X(Y)}_1\,ds\\
 &\le h\norm{\mathcal X(Y)}_1
 \le h\norm{\mathcal X}_\diamond\norm Y_1.
 \end{aligned}
\]
Moreover, $\mathcal X$ acts only on $Z$ and generates
trace-preserving evolution there, so
\[
 \Tr_Z\delta
 =\Tr_Z(e^{h\mathcal X}Y)-\Tr_ZY=0.
\]
Writing
$\mathcal E_Z=\prod_{j\in Z}\mathcal E_j$ and
$R_Z=\prod_{j\in Z}R_j$, we therefore have
\[
 \mathcal E_Z\delta=0,
 \qquad
 \mathcal E_ZR_Z\delta=\mathcal E_Z\delta=0.
\]
We retain the original component $Y$ at label $i$
and decompose only the increment $\delta$ into
removable and residual pieces.

Telescoping first with
the $R_j$ and then with the $\mathcal E_j$, $j\in Z$,
\begin{equation}
 \begin{aligned}
 \delta&=\sum_{j\in Z}(\id-R_j)\prod_{\substack{k\in Z\\k<j}}R_k\,\delta\\
 &\quad+\sum_{j\in Z}(\id-\mathcal E_j)\prod_{\substack{k\in Z\\k<j}}\mathcal E_k\,R_Z\delta ,
 \end{aligned}
 \label{eq:st-two-type-increment}
\end{equation}
where the terms of the first sum lie in $\mathcal Q_j$, those of the
second in $\mathcal C_j$, and each has trace norm at most
$2\norm\delta_1$.
For $\mathcal X=\mathcal S_Z$,
Eq.~\eqref{eq:st-compatible} gives $R_Z\mathcal S_Z=0$,
and hence
\[
 R_Z\delta
 =\int_0^h R_Z\mathcal S_Z e^{s\mathcal S_Z}Y\,ds=0.
\]
For $\mathcal X=\mathcal K_Z$ and $Y\in\mathcal Q_i$,
we have $R_ZY=0$, since $i\in Z$ and $R_iY=0$.
Commutativity then gives
\[
 R_Z\delta
 =(e^{h\mathcal K_Z}-\id)R_ZY=0.
\]
Thus, in both cases, the increment creates only
$\mathcal Q$-type pieces and no additional
$\mathcal C$-type cost. The reset at $i$ equals
$e^{-\kappa_\omega h}\id+(1-e^{-\kappa_\omega h})\mathcal E^{\rm c}_i$; by
Eq.~\eqref{eq:st-compatible}, $\mathcal E^{\rm c}_i$ vanishes on
$\mathcal C_i$ and preserves $\mathcal Q_i$, so the reset multiplies a
$\mathcal C_i$-component by $e^{-\kappa_\omega h}$. Terms not meeting $i$
preserve both types. Let $A_{\rm c},A_{\rm s},A_{\rm v}$ be the sums over $Z$
of the local update matrices in
Eq.~\eqref{eq:localupdatematrix} associated with
$\mathcal K_Z^\omega,\mathcal S_Z,\mathcal V_Z$,
respectively, and set $A=A_{\rm c}+A_{\rm s}+A_{\rm v}$. Using the costs defined before Lemma~\ref{lem:st-plans},
write $u=(u_j)_{j=1}^N$ and $v=(v_j)_{j=1}^N$ as column
vectors.

The short-step estimates give the comparison matrix
\[
 M_\epsilon=
 \begin{pmatrix}
 A&A\\
 A_{\rm v}&-\kappa_\omega I+A_{\rm c}+A_{\rm v}
 \end{pmatrix}.
\]
Applying the product-limit argument of
Lemma~\ref{lem:updatematrix}, for each $t\ge0$ the
evolved operator admits a plan whose costs satisfy
\[
 \begin{pmatrix}u(t)\\v(t)\end{pmatrix}
 \le e^{tM_\epsilon}
     \begin{pmatrix}u(0)\\v(0)\end{pmatrix}
\]
componentwise.

\emph{Bounds.} The column sums of $A_{\rm c},A_{\rm s},A_{\rm v}$ are at
most $2J_{\rm c},2J_{\rm s},2\epsilon$, where $J_{\rm s}$ bounds the local
strength of the signal terms as $J_{\rm c}$ does for the controller, so
those of $M_\epsilon$ are at
most $\mu_\omega=4(J_{\rm c}+J_{\rm s}+1)$, and
Lemma~\ref{lem:updatematrix} gives $U(t)\le e^{\mu_\omega t}$. The
$\mathcal C$-rows give
$\frac{dC}{dt}\le-\gamma_\omega C+2\epsilon U$, hence the bound on $C(t)$. With the
weights $e^{\abs{j-i}}$, every column sum is multiplied by at most
$e^r$, where $r$ bounds the diameters of the supports. This gives
$\sum_je^{\abs{j-i}}(u_j+v_j)(t)\le e^{\mu^*_\omega t}$ with
$\mu^*_\omega=e^r\mu_\omega$, and hence the tail bound.
\end{proof}

\noindent The blocks of $M_\epsilon$ have a direct meaning. Every term
moves cost into $\mathcal Q$; only the perturbation turns $\mathcal Q$
into $\mathcal C$; and the $\mathcal C$-cost is removed by the resets.
The $\mathcal Q$-block has no decay, because no single local term
removes a signal excitation: its decay is the collective effect of
Proposition~\ref{prop:st-local-signal}.

This is used to check the condition in
Proposition~\ref{prop:localstable}, which holds with $c=6$,
\begin{equation}
 \eta=e^{-\gamma_\omega T}+2\epsilon_0Te^{\mu_\omega T},\qquad
 \zeta=e^{\mu^*_\omega T-\ell}.
 \label{eq:st-eta-zeta}
\end{equation}
The next lemma establishes the local-decay estimate
required by condition (i) in Proposition~\ref{prop:localstable}.

\begin{lemma}[Complete local relaxation under perturbation]
\label{lem:st-complete}
Suppose $\ev(\omega)=e$ and $\epsilon=\norm{\mathcal V}_{\rm loc}\le1$.
For every site $i$, every $t\ge0$, and every Hermitian $Y$,
\begin{equation}
 \begin{gathered}
 \norm{(\id-R_i)\widetilde T_tY}_1
 \le\delta_\epsilon(t)\norm Y_1,\\
 \delta_\epsilon(t)=
 4\sqrt{f_\omega(t)+\epsilon F(t)}
       +2e^{-\kappa_\omega t}+\frac{2\epsilon}{\kappa_\omega},
 \end{gathered}
 \label{eq:st-complete-local}
\end{equation}
where $F(t)=(e^{a_\omega' t}-1)/a_\omega'$ with
$a_\omega'=2(J_{\rm c}+J_{\rm s}+2\kappa_\omega)$.
\end{lemma}

\begin{proof}
Write $T_t=e^{t\Lcal_N^\omega}$ and split
\begin{equation}
 \id-R_i=(\id-\Delta_i)+\Delta_i(\id-\mathcal E^{\rm s}_i),
 \label{eq:st-complete-split}
\end{equation}
into the controller coherence and the signal excitation at $i$.

\emph{Signal excitation.}
For an observable $O$, define
\[
 d_k(O):=\norm{(\id-\mathcal E_k^*)O}_\infty.
\]
Here $\mathcal E_k$ is the full onsite replacement map
defined in Eq.~\eqref{eq:st-projections}.
Thus $d_k(O)$ measures the dependence of $O$ on site $k$.

First consider a local GKSL generator $\mathcal A_Z$.
Since $\mathcal E_Z^*O$ acts trivially on $Z$ and
$\mathcal A_Z^*(I_Z)=0$, we have
\[
 \mathcal A_Z^*O
 =\mathcal A_Z^*(O-\mathcal E_Z^*O).
\]
The difference admits the telescoping decomposition
\[
 O-\mathcal E_Z^*O
 =
 \sum_{k\in Z}
 \left(\prod_{\substack{j\in Z\\j<k}}\mathcal E_j^*\right)
 (\id-\mathcal E_k^*)O.
\]
Every $\mathcal E_j^*$ is unital and completely positive,
and hence contractive in operator norm. Therefore
\[
 \norm{O-\mathcal E_Z^*O}_\infty
 \le\sum_{k\in Z}d_k(O).
\]
Using
$\norm{\mathcal A_Z^*}_{\infty\to\infty}
 \le\norm{\mathcal A_Z}_\diamond$ gives
\begin{equation}
 \begin{aligned}
 \norm{\mathcal A_Z^*O}_\infty
 &\le\norm{\mathcal A_Z}_\diamond
      \norm{O-\mathcal E_Z^*O}_\infty\\
 &\le\norm{\mathcal A_Z}_\diamond
      \sum_{k\in Z}d_k(O).
 \end{aligned}
 \label{eq:st-heisenberg-local}
\end{equation}

We next bound the growth of this dependence under the
unperturbed evolution. Write
$\Lcal_N^\omega=\sum_Z\mathcal A_Z$, including the controller
resets, and put $O_s:=T_s^*n_i^{\rm s}$.
A term with $j\notin Z$ commutes with $\mathcal E_j^*$
and its evolution does not increase $d_j$.
For $j\in Z$, Eq.~\eqref{eq:st-heisenberg-local} and
$\norm{\id-\mathcal E_j^*}_{\infty\to\infty}\le2$
bound the increase of $d_j$ by
$2\norm{\mathcal A_Z}_\diamond\sum_{k\in Z}d_k$.
Summing over the local terms and the sites gives,
almost everywhere in $s$,
\[
 \begin{aligned}
 \frac{d}{ds}\sum_jd_j(O_s)
 &\le
 2\sum_k
 \left(\sum_{Z\ni k}|Z|\norm{\mathcal A_Z}_\diamond\right)
 d_k(O_s)\\
 &\le a_\omega'\sum_kd_k(O_s).
 \end{aligned}
\]
The last inequality uses the local-strength bounds and
$\norm{\kappa_\omega(\mathcal E_k^{\rm c}-\id)}_\diamond
\le2\kappa_\omega$.
Since $d_k(n_i^{\rm s})=\delta_{ki}$,
integrating the differential inequality gives
\[
 \sum_k d_k(T_s^*n_i^{\rm s})\le e^{a_\omega's}.
\]

We now compare the perturbed and unperturbed evolutions.
Duhamel's formula gives
\[
 \widetilde T_t^*n_i^{\rm s}-T_t^*n_i^{\rm s}
 =
 \int_0^t
 \widetilde T_{t-s}^*\mathcal V_N^*T_s^*n_i^{\rm s}\,ds.
\]
By Eq.~\eqref{eq:st-heisenberg-local},
\[
 \begin{aligned}
 \norm{\mathcal V_N^*O}_\infty
 &\le
 \sum_k
 \left(\sum_{Z\ni k}\norm{\mathcal V_Z}_\diamond\right)
 d_k(O)\\
 &\le\epsilon\sum_kd_k(O).
 \end{aligned}
\]
Since $\widetilde T_{t-s}^*$ is contractive in operator norm,
\begin{equation}
 \begin{aligned}
 \bigl\|\widetilde T_t^*n_i^{\rm s}
          -T_t^*n_i^{\rm s}\bigr\|_\infty
 &\le\epsilon\int_0^t
       \sum_kd_k(T_s^*n_i^{\rm s})\,ds\\
 &\le\epsilon\int_0^t e^{a_\omega's}\,ds
 =\epsilon F(t).
 \end{aligned}
 \label{eq:st-local-perturbation}
\end{equation}

Let $\sigma$ be any initial density matrix, and define
\[
 \rho:=\widetilde T_t\sigma,\qquad
 P:=\ket{00}\bra{00}_{{\rm s},i}\otimes I,\qquad
 p:=\Tr[(I-P)\rho].
\]
Proposition~\ref{prop:st-local-signal} and
Eq.~\eqref{eq:st-local-perturbation} imply
\[
 p=\Tr(n_i^{\rm s}\rho)
 \le f_\omega(t)+\epsilon F(t).
\]
Equation~\eqref{eq:gentle} gives
$\norm{\rho-P\rho P}_1\le2\sqrt p$.
Moreover, $\mathcal E_i^{\rm s}\rho-P\rho P$ is positive
with trace $p$, so
\[
 \begin{aligned}
 \norm{(\id-\mathcal E_i^{\rm s})\rho}_1
 &\le\norm{\rho-P\rho P}_1
      +\norm{P\rho P-\mathcal E_i^{\rm s}\rho}_1\\
 &\le2\sqrt p+p\le3\sqrt p.
 \end{aligned}
\]

For an arbitrary Hermitian $Y$, write
$Y=Y_+-Y_-$ with $Y_\pm\ge0$ and
$\Tr Y_++\Tr Y_-=\norm Y_1$.
Applying the preceding bound to the normalized nonzero
parts $Y_\pm/\Tr Y_\pm$, and using contractivity of
$\Delta_i$, gives
\[
 \begin{aligned}
 \norm{\Delta_i(\id-\mathcal E_i^{\rm s})
              \widetilde T_tY}_1
 &\le3\sqrt{f_\omega(t)+\epsilon F(t)}\,\norm Y_1\\
 &\le4\sqrt{f_\omega(t)+\epsilon F(t)}\,\norm Y_1.
 \end{aligned}
\]
This bounds the signal term in
Eq.~\eqref{eq:st-complete-split}.

\emph{Controller coherence.}
Separate the perturbation terms meeting site $i$ by defining
\[
 \mathcal V_{\ni i}:=\sum_{Z\ni i}\mathcal V_Z,
 \qquad
 \mathcal B_i:=\Lcal_N^\omega+\mathcal V_N-\mathcal V_{\ni i}.
\]
The local-strength bound gives
$\norm{\mathcal V_{\ni i}}_\diamond\le\epsilon$.
Also define the generator with the controller reset at $i$
removed:
\[
 \mathcal B_i^{(0)}
 :=\mathcal B_i
   -\kappa_\omega(\mathcal E_i^{\rm c}-\id).
\]
Both $\mathcal B_i$ and $\mathcal B_i^{(0)}$ are GKSL
generators. Every term of $\mathcal B_i^{(0)}$ commutes
with $\Delta_i$, while the controller reset satisfies
\[
 \mathcal E_i^{\rm c}(\id-\Delta_i)
 =(\id-\Delta_i)\mathcal E_i^{\rm c}=0.
\]
Consequently, on the controller-coherence subspace, the
reset acts as $-\kappa_\omega\id$, and
\[
 (\id-\Delta_i)e^{t\mathcal B_i}Y
 =
 e^{-\kappa_\omega t}
 e^{t\mathcal B_i^{(0)}}(\id-\Delta_i)Y.
\]
Trace-norm contractivity therefore gives
\[
 \begin{aligned}
 \norm{(\id-\Delta_i)e^{t\mathcal B_i}Y}_1
 &\le e^{-\kappa_\omega t}
       \norm{(\id-\Delta_i)Y}_1\\
 &\le2e^{-\kappa_\omega t}\norm Y_1.
 \end{aligned}
\]

Restoring the removed perturbation terms, Duhamel's formula
reads
\[
 \widetilde T_tY
 =
 e^{t\mathcal B_i}Y
 +\int_0^t
 e^{(t-s)\mathcal B_i}
 \mathcal V_{\ni i}\widetilde T_sY\,ds.
\]
Applying the preceding coherence estimate to each term
and using $\norm{\widetilde T_sY}_1\le\norm Y_1$, we obtain
\[
 \begin{aligned}
 \norm{(\id-\Delta_i)\widetilde T_tY}_1
 &\le
 \left(
 2e^{-\kappa_\omega t}
 +2\epsilon\int_0^t e^{-\kappa_\omega(t-s)}\,ds
 \right)\norm Y_1\\
 &\le
 \left(
 2e^{-\kappa_\omega t}
 +\frac{2\epsilon}{\kappa_\omega}
 \right)\norm Y_1.
 \end{aligned}
\]
Combining the signal and controller-coherence bounds in
Eq.~\eqref{eq:st-complete-split} proves
Eq.~\eqref{eq:st-complete-local}.
\end{proof}

\begin{proposition}[The identity branch is stable]
\label{lem:layoutstable}
If $\ev(\omega)=e$, then for every fixed finite perturbation
range there are $\epsilon_0,\lambda>0$, independent of $N$, such
that every additive local GKSL perturbation with
$\norm{\mathcal V}_{\rm loc}\le\epsilon_0$ gives a unique
stationary state $\widetilde\rho_{\infty,N}$ and
\begin{equation}
 \widetilde d_N(t)\le\min\{1,8Ne^{-\lambda t}\},\qquad
 \widetilde t_{\rm mix}^{(N)}(\delta)
 \le\lambda^{-1}\log(8N/\delta).
 \label{eq:st-stable-mixing}
\end{equation}
\end{proposition}

\begin{proof}
By Lemmas~\ref{lem:st-plans} and~\ref{lem:st-complete}, the conditions of
Proposition~\ref{prop:localstable} hold with $c=6$ and, for
$\ell=\lceil(\mu^*_\omega+1)T\rceil$,
\[
 \begin{aligned}
 \Theta(T,\epsilon)={}&(2\ell+1)\,\delta_\epsilon(T)\\
 &+e^{-\gamma_\omega T}+2\epsilon Te^{\mu_\omega T}+e^{-T}.
 \end{aligned}
\]
At $\epsilon=0$, $2\ell+1$ grows linearly in $T$, while
$\delta_0(T)=4\sqrt{f_\omega(T)}+2e^{-\kappa_\omega T}$ decays
exponentially. Fix $T$ with $\Theta(T,0)\le1/2$. Since
$\sqrt{f+\epsilon F}\le\sqrt f+\sqrt{\epsilon F}$, the difference
$\Theta(T,\epsilon)-\Theta(T,0)$ is at most
$4(2\ell+1)\sqrt{\epsilon F(T)}+\epsilon H_T$, with
$H_T=2(2\ell+1)/\kappa_\omega+2Te^{\mu_\omega T}$. Choosing
$\epsilon_0\le1$ so that each of these two terms is at most $1/8$ gives
$\Theta\le3/4$. Proposition~\ref{prop:localstable} then gives a unique
stationary state and
$\widetilde d_N(t)\le6N(3/4)^{\lfloor t/T\rfloor}\le8Ne^{-\lambda t}$
with $\lambda=\log(4/3)/T$.
\end{proof}

\subsection{The nonidentity branch: an uncut sector and slow replicas}
\label{sec:st-slow}

\begin{lemma}[Dark controller sector]
\label{lem:st-dark}
If $\ev(\omega)\ne e$, then for every edge $e$,
\begin{equation}
 D_e\tau_{\omega,N}=\tau_{\omega,N}D_e=0.
 \label{eq:st-dark-controller}
\end{equation}
Consequently, for every signal state $\sigma$,
\begin{equation}
 e^{t\Lcal_N^\omega}(\tau_{\omega,N}\otimes\sigma)
 =\tau_{\omega,N}\otimes e^{t\mathcal C_N^{\rm sig}}(\sigma),
 \label{eq:st-exact-sector}
\end{equation}
where $\mathcal C_N^{\rm sig}$ is the tensor sum of the uncut cascades
and isolated losses.
\end{lemma}

\begin{proof}
\emph{Absence of completion.}
By Lemma~\ref{lem:separator}, we can prove that every intact $L$--$R$ interval in every
configuration reachable from $X^N$ has interior value
$\ev(\omega)$.
An adjacent pair $LR$ has empty interior and hence value
$e$. Since $\ev(\omega)\ne e$, no reachable configuration
contains $LR$.

Define the controller evolution
\[
 \tau_t:=
 e^{t\mathcal K^\omega}
 \bigl(\ket{X^N}\bra{X^N}\bigr).
\]
The controller jumps preserve diagonality.
Moreover, the set of reachable configurations is closed
under every enabled update, including resets.
Thus the diagonal operators supported on this set form
an invariant subspace of $\mathcal K^\omega$.
It follows that, for every physical edge $e$,
\[
 D_e\tau_t=\tau_tD_e=0,
 \qquad t\ge0.
\]
By Lemma~\ref{lem:st-controller},
$\tau_t$ converges in trace norm to $\tau_{\omega,N}$.
Taking the limit gives
\[
 D_e\tau_{\omega,N}
 =\tau_{\omega,N}D_e=0,
\]
which proves Eq.~\eqref{eq:st-dark-controller}.

\emph{Signal evolution in the dark sector.}
Since $\mathcal K^\omega(\tau)=0$, and $\tau$ cannot turn on the cut, we obtain
\[
 \Lcal_N^\omega(\tau\otimes\sigma)
 =\tau\otimes\mathcal C_N^{\rm sig}(\sigma)
\]
for every signal operator $\sigma$.

\end{proof}

\begin{proposition}[A nonidentity word has no stable neighborhood]
\label{lem:layoutslow}
If $\ev(\omega)\ne e$, then for every $0<\epsilon<1$ there is
an onsite Hamiltonian perturbation with local strength at most
$2\epsilon$ for which the stationary state remains unique and
\begin{equation}
 \widetilde t_{\rm mix}^{(N)}(1/4)
 \ge\frac{(\log N)^2}{144\,a_\epsilon\log2}
 \qquad(N>256),
 \label{eq:logsquare}
\end{equation}
with $a_\epsilon=\log[(1+\epsilon^2)/\epsilon]$ as in
Eq.~\eqref{eq:slowrate}.
\end{proposition}

\begin{proof}
\emph{Perturbation.} Add the feedback term of Proposition~\ref{prop:feedback}
at the first site of every module. In the folded order, this site holds
both ends $1$ and $m$ of the path, so the term is onsite. It has local
strength at most $2\epsilon$.

\emph{Unique stationary state.} The feedback conserves the signal
excitation number, and the signal jumps remove excitations from every
nonvacuum signal configuration, whatever the controller. As in
Proposition~\ref{prop:feedback}, every stationary state therefore has
vacuum signals, and Lemma~\ref{lem:st-controller} makes it unique. It is
$\tau_{\omega,N}\otimes P_{\rm vac}$.

\emph{Initial state.}
The feedback acts only on signals, so the factorization
of Lemma~\ref{lem:st-dark} still holds, with
$\mathcal C_N^{\rm sig}$ replaced by its perturbed version.
In this sector, the controller remains in $\tau_{\omega,N}$,
every bond is open, and all $B$ modules evolve independently
under $\mathcal C_{m,\epsilon}$.

Choose the initial state
\[
 \rho_0
 =\tau_{\omega,N}
  \otimes\bigotimes_{a=1}^{B}
       \bigl(\ket v\bra v\bigr)_a
  \otimes P_{\rm vac}^{\rm rest},
\]
where $\ket v$ is the slow state of
Proposition~\ref{prop:feedback} and
$P_{\rm vac}^{\rm rest}$ is the vacuum state of the
remaining isolated signal qubits.
Then
\[
 e^{t\widetilde\Lcal}\rho_0
 =\tau_{\omega,N}\otimes\sigma_t,
\]
where $\sigma_t$ is the corresponding signal state.
Tensoring with the fixed density matrix $\tau_{\omega,N}$
does not change the trace norm, so the controller factor
drops out of the distance to the stationary state.

Applying Lemma~\ref{lem:replicas}(ii) at
\[
 t_*=\frac{(m-2)\log B}{4a_\epsilon}
\]
gives
\[
 \begin{aligned}
 \widetilde d_N(t_*)
 &\ge1-\bigl(1-e^{-2g_mt_*}\bigr)^B\\
 &\ge1-e^{-\sqrt B}>\tfrac14.
 \end{aligned}
\]

\emph{Size dependence.} For $n\ge2$, $m-2=2n-2\ge n$ and
$\log B\ge\log(2^{2n}-1)\ge n\log2$, while
Eq.~\eqref{eq:replicacount} gives $\log N<6n\log2$. Hence
\[
 \widetilde t_{\rm mix}^{(N)}(1/4)\ge t_*\ge\frac{n^2\log2}{4a_\epsilon}
 \ge\frac{(\log N)^2}{144\,a_\epsilon\log2}.\qedhere
\]
\end{proof}

\subsection{The reduction and its scope}
\label{sec:st-reduction}

\begin{restated}{thm:stability}{Stability of rapid mixing, precise form}
For the fixed group, the map from $\omega$ to the Lindbladian
in Eq.~\eqref{eq:layoutgenerator} is computable. It defines a
one-dimensional OBC family with fixed local dimension
$4(|\Sigma|+4)$, finite input-dependent interaction range, a
unique stationary state, a uniform Liouvillian gap at least one,
and strong rapid mixing for every input word. For any fixed
perturbation-range bound,
\begin{equation}
 \ev(\omega)=e
 \quad\Longleftrightarrow\quad
 \{\Lcal_N^\omega\}_N\text{ has a stable neighborhood}.
 \label{eq:stabilityreduction}
\end{equation}
Thus stability of strong rapid mixing under the additive local
GKSL perturbations of Eq.~\eqref{eq:localstrength} is undecidable
on this promised class.
\end{restated}
\begin{proof}

\emph{Promises.} For every input word,
Proposition~\ref{lem:layoutpromise} gives the unique stationary state
and strong rapid mixing, and Lemma~\ref{lem:st-triangular} gives the
uniform gap. The local dimension and the interaction range are read from
Eqs.~\eqref{eq:st-control-space} and~\eqref{eq:layoutgenerator}.

\emph{Equivalence.} When $\ev(\omega)=e$,
Proposition~\ref{lem:layoutstable} supplies a positive stability radius
$\epsilon_0$ that is independent of the system size. When
$\ev(\omega)\ne e$, for every proposed radius $\epsilon_1>0$ choose
$0<\epsilon<\min\{1,\epsilon_1/2\}$. The perturbation of
Proposition~\ref{lem:layoutslow} is onsite and has local strength at
most $2\epsilon<\epsilon_1$, so it lies inside that radius, while
Eq.~\eqref{eq:logsquare} contradicts the $O(\log N)$ mixing time implied
by strong rapid mixing. Hence no stable neighborhood exists, which
proves Eq.~\eqref{eq:stabilityreduction}. A decision algorithm for the
promised physical class would therefore decide the word problem for the
fixed group, contrary to its undecidability
\cite{Novikov1955,Boone1959}.
\end{proof}

\section{Discussion}
\label{sec:discussion}

In this paper, we studied the decidability of rapid mixing and of its
stability. In each case, we reduced a known undecidable problem to the
physical one, with a construction that keeps a clear physical picture.
We emphasize three such pictures.

First, the whole proof rests on one correspondence: a finite
certificate of the source problem becomes a local defect of the
dynamics. A certificate creates local sources of relaxation, and the
absence of a certificate leaves only distant sources at the boundary.
We expect that other physical properties that are decided by the
presence or absence of local defects can be undecidable for the same
reason.

Second, for the stability of the mixing time in non-normal open
systems, the cascade model separates two mechanisms clearly. The first is the
unidirectional propagation of the difference between neighboring sites.
It allows unidirectional transport and slow relaxation to coexist with
a unique vacuum stationary state. The second is a slow mode localized
at the boundary, created by an arbitrarily weak feedback between the
endpoints, whose decay rate vanishes as the system size grows, which is a gapless character. The model
also shows that two families with the same scaling of the mixing time
at fixed accuracy can still respond differently to the required
accuracy: the size enters the unperturbed bound as an additive cost,
$O(m+\log(1/\eta))$, but enters the perturbed bound as a factor,
$\Theta(m\log(1/\eta))$. With many replicated modules, this difference can even distinguish different scaling behavior.

Third, we used and extended the picture that uniform local
dissipation at a finite rate stabilizes rapid
mixing~\cite{Montana2026}. In our construction, the local decay is not
produced by a single dissipative term, but emerges from a finite
computation of the controller. To control the perturbation in this
setting, we used the quantum Wasserstein cost together with update
matrices, because its decomposition into locally traceless pieces
matches the intuition of local dissipation. We therefore expect it to
be a useful tool for other stability problems in open systems.

Several questions remain open. A general understanding of when rapid
mixing, or a given mixing rate, is stable is still lacking. Moreover,
our undecidable classes do not fix the onsite dimension and the
interaction range at the same time: Theorem~\ref{thm:2d} fixes the
range, and Theorems~\ref{thm:1d} and~\ref{thm:stability} fix the onsite
dimension. Part of the complexity in our reductions may therefore come
from the freedom left in the other quantity. Whether undecidability
persists in a more constrained class, with both quantities fixed, is
left for future work.

\begin{acknowledgments}
I thank Zongping Gong for suggesting the question of the decidability of rapid mixing, and for his guidance and many discussions throughout this project.

I used ChatGPT (GPT-5.5 and GPT-6 Astra, OpenAI) to assist in
developing the proofs of the undecidability results,
and Claude (Opus 5.5, Anthropic) to polish the
manuscript.
I identified the physical mechanisms underlying the constructions,
reorganized the proofs around them, and formulated their physical
interpretation. I directed the use of these tools, checked all
AI-generated content, and verified all proofs, and I take full
responsibility for the content of this paper.
\end{acknowledgments}

\appendix
\section{General tools for absorbing jump dynamics}
\label{app:proofs}

This appendix completes the proofs of Sec.~\ref{sec:rm-lemmas}, in the
order in which the statements appear there. Inequalities between
population vectors, comparison vectors, and matrices are entrywise;
inequalities between quantum operators are in the positive-semidefinite
sense.

\subsection{Pure-state distance and gentle measurement}
\label{app:purebridge}

We prove Eq.~\eqref{eq:purebridge}. For $0\le A\le I$, the variational
characterization of the trace distance gives
$\abs{\Tr[A(\rho-\sigma)]}\le\tfrac12\norm{\rho-\sigma}_1$; with $A=n_x$
and $\sigma=P_F$, this is the first line of Eq.~\eqref{eq:purebridge}.
For the middle bound, let $\ket\Psi$ purify $\rho$ and put
$p=\bra{F^N}\rho\ket{F^N}$. If $p>0$, the normalized vector
$p^{-1/2}(\bra{F^N}\otimes I)\ket\Psi$ of the purifying system defines a
purification of $P_F$ whose overlap with $\ket\Psi$ is $\sqrt p$. Two pure
states with overlap $\sqrt p$ have trace distance $\sqrt{1-p}$, as one
sees by diagonalizing their two-dimensional span, and the partial trace
does not increase the trace distance. This gives
$\tfrac12\norm{\rho-P_F}_1\le\sqrt{1-p}$; the case $p=0$ is immediate.
The last bound follows from
\begin{equation}
 I-P_F=I-\prod_xE_x\le\sum_x(I-E_x)=\sum_xn_x,
 \label{eq:union-bound}
\end{equation}
which holds in the joint eigenbasis of the commuting projections $E_x$.
The argument applies to any pure product reference state in place of
$P_F$.

We also use the following gentle-measurement bound. Let $P$ be a
projection and $\sigma$ a density matrix with $p=\Tr[(I-P)\sigma]$. Then
\begin{equation}
 \norm{\sigma-P\sigma P}_1\le2\sqrt p .
 \label{eq:gentle}
\end{equation}
Indeed, for a purification $\ket\Psi$ of $\sigma$, the vector
$(P\otimes I)\ket\Psi$ has squared norm $1-p$, the trace norm of
$\ket\Psi\bra\Psi-(P\otimes I)\ket\Psi\bra\Psi(P\otimes I)$ is at most
$2\sqrt p$, and the partial trace does not increase the trace norm.

\subsection{Gap from a positive exit}
\label{app:triangular}

\begin{proof}[Proof of Lemma~\ref{lem:columnsum}]
The matrices $C$ and $C^{\mathsf T}$ have the same eigenvalues. Let
$C^{\mathsf T}v=\lambda v$ with $v\ne0$, and choose $a$ with
$\abs{v_a}=\max_b\abs{v_b}$. Since the off-diagonal entries of $C$ are
nonnegative,
\[
 \operatorname{Re}\lambda
 =C_{aa}+\operatorname{Re}\sum_{b\ne a}C_{ba}\frac{v_b}{v_a}
 \le\sum_bC_{ba}\le-a .
\]
Neither normality nor diagonalizability is used.
\end{proof}

\begin{proof}[Proof of Proposition~\ref{prop:triangular-gap}]
Decompose the operator space as
\[
 \mathcal V_h=\operatorname{span}\{X_{\eta\xi}:f(\eta)+f(\xi)=h\},
 \qquad h=0,\ldots,2N .
\]
By Eq.~\eqref{eq:matrixunit}, a channel $\alpha$ maps $X_{\eta\xi}$ to a
multiple of itself plus, if it acts on both $\eta$ and $\xi$, a multiple
of $X_{\eta'\xi'}$. For $\alpha\in\mathcal J_0$ this gain term stays in
$\mathcal V_h$, and for $\alpha\in\mathcal J_+$ it lies in a space with
larger $h$. With the spaces ordered by $h$, the generator is therefore
block triangular, and its characteristic polynomial is the product of
those of its diagonal blocks $C_h$.

In the matrix-unit basis, the off-diagonal entries of $C_h$ are
nonnegative. The column of an input $X_{\eta\xi}\in\mathcal V_h$ receives
$\chi_\alpha(\eta)\chi_\alpha(\xi)
-\tfrac12[\chi_\alpha(\eta)+\chi_\alpha(\xi)]
=-\tfrac12\abs{\chi_\alpha(\eta)-\chi_\alpha(\xi)}$ from each
$\alpha\in\mathcal J_0$, and only the loss
$-\tfrac12[\chi_\alpha(\eta)+\chi_\alpha(\xi)]$ from each
$\alpha\in\mathcal J_+$. Its column sum is therefore
\[
 -\tfrac12\bigl[r_+(\eta)+r_+(\xi)\bigr]
 -\tfrac12\sum_{\alpha\in\mathcal J_0}
            \abs{\chi_\alpha(\eta)-\chi_\alpha(\xi)} .
\]
If $h<2N$, at least one of $\eta,\xi$ differs from $F^N$, so this sum is
at most $-1/2$, and Lemma~\ref{lem:columnsum} bounds the real parts of
all eigenvalues of $C_h$ by $-1/2$. The last space $\mathcal V_{2N}$ is
spanned by $P_F$, and its block vanishes because no channel acts on
$F^N$. Hence zero is an algebraically simple eigenvalue, $P_F$ is the
unique stationary state, and all other eigenvalues satisfy
$\operatorname{Re}\lambda\le-1/2$. The blocks contain all off-diagonal
matrix units, so coherences are controlled without any dephasing term.
\end{proof}

\subsection{Local decay}
\label{app:localdecay}

\begin{proof}[Proof of Lemma~\ref{lem:localdecay}]
By Eq.~\eqref{eq:matrixunit}, an off-diagonal matrix unit never produces
a diagonal one, and $n_x$ is diagonal. Hence
$\Tr[n_x\Phi_t(X_{\eta\xi})]=0$ for $\eta\ne\xi$, and
\[
 \Tr[n_x\Phi_t(\rho)]=\sum_\eta\bra\eta\rho\ket\eta\,q_x^\eta(t)
 \le Ce^{-ct}
\]
for every density matrix $\rho$, by Eq.~\eqref{eq:localdecay}. Summing
over the $N$ sites and using Eq.~\eqref{eq:purebridge} gives
$\tfrac12\norm{\Phi_t(\rho)-P_F}_1\le\sqrt{CN}\,e^{-ct/2}$, including all
coherences of $\rho$. Taking the supremum over $\rho$, and using
$d(t)\le1$, proves the claim, which is Eq.~\eqref{eq:srm} with
$a=1/2$.
\end{proof}

\subsection{Rate-matrix semigroups and the exterior comparison}
\label{app:pathweight}

\begin{lemma}[Positivity of rate-matrix semigroups]
\label{lem:metzler}
Let $G$ be a rate matrix. (i) $e^{tG}\ge0$ for $t\ge0$. If the column
sums of $G$ vanish (are nonpositive), every column of $e^{tG}$ sums to
one (at most one). (ii) If $G'\ge G$ and both are rate matrices, then
$e^{tG'}\ge e^{tG}$. (iii) If a vector function satisfies
$v'(t)\le Gv(t)$, then $v(t)\le e^{tG}v(0)$.
\end{lemma}

\begin{proof}
(i) For $\Lambda\ge\max_\eta(-G_{\eta\eta})$, the matrix $G+\Lambda I$
is nonnegative, so
$e^{tG}=e^{-\Lambda t}\sum_{j\ge0}t^j(G+\Lambda I)^j/j!\ge0$. With
$\mathbf 1$ the all-ones column vector, the column sums
$s(t)=\mathbf 1^{\mathsf T}e^{tG}$ satisfy
$s'=\mathbf 1^{\mathsf T}Ge^{tG}$, which vanishes (is nonpositive) by
assumption and positivity. (ii) Duhamel's identity gives
$e^{tG'}-e^{tG}=\int_0^te^{(t-s)G'}(G'-G)e^{sG}\,ds\ge0$, since every
factor is nonnegative. (iii) Put $w(t)=e^{tG}v(0)-v(t)$. Then $w(0)=0$
and $w'-Gw=-(v'-Gv)\ge0$, so
$w(t)=\int_0^te^{(t-s)G}(w'-Gw)(s)\,ds\ge0$ by (i).
\end{proof}

\begin{proof}[Proof of Lemma~\ref{lem:exterior}]
Put
$H=G_I\otimes\mathrm{Id}+\mathrm{Id}\otimes G_{I^c}-\beta\,\mathrm{Id}$.
Then $G-H=G_\partial+\beta\,\mathrm{Id}\ge0$, and both $G$ and $H$ are
rate matrices, so Lemma~\ref{lem:metzler}(ii) gives
$e^{tG}\ge e^{tH}=e^{-\beta t}e^{tG_I}\otimes e^{tG_{I^c}}$; the two
factors act on different tensor factors and commute. Apply this to
$p(0)\ge0$ and write configurations as $(a,b)$:
\[
 \begin{aligned}
 p_I(a,t)
 &\ge e^{-\beta t}\sum_{c,d,b}(e^{tG_I})_{ac}(e^{tG_{I^c}})_{bd}
 \,p((c,d),0)\\
 &=e^{-\beta t}\sum_c(e^{tG_I})_{ac}\,p_I(c,0),
 \end{aligned}
\]
where the last step uses the unit column sums of $e^{tG_{I^c}}$, by
Lemma~\ref{lem:metzler}(i). No factorization of $p(0)$ between $I$ and
$I^c$ is assumed, and all exterior channels remain active.
\end{proof}

\section{Proofs for the two-dimensional construction}
\label{app:wang}

\subsection{Compactness, the product alphabet, and the torus}
\label{app:wang-alphabet}

We prove the three facts about Wang tilings used in Sec.~\ref{sec:wang}.

\paragraph*{Compactness.}
If a plane tiling exists, its restrictions lie in
$\mathsf P_R(\mathcal T)$ for every $R$. Conversely, suppose that every
finite square can be tiled. For each $r$, restrict tilings of
sufficiently large squares to the centered square $[-r,r]^2$; there are
finitely many such restrictions. Choosing successively, for
$r=1,2,\ldots$, an infinite subsequence with the same restriction gives
consistent restrictions, which define a plane tiling. This proves
Eq.~\eqref{eq:compactness}.

\paragraph*{The product alphabet.}
In $\mathcal B=\mathcal T\times\mathcal A$ the four edge colors are paired
componentwise, so a $\mathcal B$-pattern is legal if and only if both of
its projections are legal, and
$\Omega(\mathcal B)=\Omega(\mathcal T)\times\Omega(\mathcal A)$. Since
$\Omega(\mathcal A)\ne\varnothing$, the sets $\Omega(\mathcal B)$ and
$\Omega(\mathcal T)$ are empty or nonempty together. If
$\mathsf P_R(\mathcal T)=\varnothing$, every $\mathcal B$-pattern on
$Q_R$ projects to an illegal $\mathcal T$-pattern, so
$\mathsf P_R(\mathcal B)=\varnothing$.

\paragraph*{No matching torus configuration.}
If $\eta$ is a matching $\mathcal B$-configuration on the $L\times L$
torus, then $\widetilde\eta_{(i,j)}=\eta_{(i\bmod L,\,j\bmod L)}$ is a
legal plane tiling, since the seam edges match. It is periodic under
$(L,0)$ and $(0,L)$, and so is its $\mathcal A$-projection, which
contradicts the aperiodicity of $\mathcal A$. Hence every tile-only
configuration on the torus has a mismatched edge, as used in the proof
of Proposition~\ref{prop:wanggap}.

\subsection{Local decay from a finite obstruction}
\label{app:wang-local-decay}

\paragraph*{Adjoint identity.}
The computation leading to Eq.~\eqref{eq:wang-az} does not use the
initial state. It gives the operator identity
$\Lcal^*(E_z)=\sum_{w\sim z}(n_zE_w+M_{z\leftarrow w})$, at every site
for PBC and at every site not on the boundary for OBC; a boundary site
under OBC has the additional term $n_z$ from the boundary erasures. Since
$\Lcal^*(I)=0$, this gives
\begin{equation}
 \Lcal^*(n_z)
 =-\sum_{w\sim z}\bigl(n_zE_w+M_{z\leftarrow w}\bigr)-b_zn_z,
 \label{eq:adjointsurvival}
\end{equation}
where $b_z=1$ at boundary sites under OBC and $b_z=0$ otherwise. In
particular $\Lcal^*(n_z)\le0$, so every $q_z^\eta(t)$ is nonincreasing.

\paragraph*{Invariant subspace.}
Starting from a basis configuration $\eta$, the evolution stays in
$\mathcal K_\eta=\bigotimes_z\operatorname{span}\{\ket{\eta_z},\ket F\}$,
since every jump $J$ and every $J^\dagger J$ preserve this subspace. A
surviving tile therefore keeps its original label.

\begin{proof}[Proof of Lemma~\ref{lem:wang-source}]
Fix $\eta$ and $x$. If $\eta_x=F$, then $q_x^\eta\equiv0$. Otherwise,
choose a translate $a+Q_R$ that contains $x$, inside the sample for OBC;
this is possible since $L>2R+3$. Because the matching rules are
translation invariant, a matching tile-only configuration on $a+Q_R$
would define an element of $\mathsf P_R(\mathcal B)$. Hence the square
contains a site $u$ that either already carries $F$, or is the target of
an enabled mismatch erasure from a neighbor $w$. The site $u$ depends on
$\eta$; the bounds below do not.

\emph{The source.} If $\eta_u=F$, put $q_0\equiv0$. If $\eta_u=a$ and
$\eta_w=b$ mismatch, then on $\mathcal K_\eta$ the mismatch source and
the $F$-conditioned source at $u$ together give
$(\ket a\bra a)_u[(\ket b\bra b)_w+E_w]=n_u$. By
Eq.~\eqref{eq:adjointsurvival}, $q_0=q_u^\eta$ satisfies $q_0'\le-q_0$,
so $q_0(t)\le e^{-t}$: erasure of $u$ at unit rate remains available
even if $w$ is erased first.

\emph{Propagation.} Choose a nearest-neighbor path
$v_0=u,v_1,\ldots,v_m=x$ inside the square, with $m\le2R$, and write
$q_j=q_{v_j}^\eta$. Keeping in Eq.~\eqref{eq:adjointsurvival} only the
$F$-conditioned channel from $v_{j-1}$ to $v_j$ gives
\[
 \begin{aligned}
 q_j'&\le-\Tr[n_{v_j}E_{v_{j-1}}\rho_t]\\
 &=-q_j+\Tr[n_{v_j}n_{v_{j-1}}\rho_t]\le-q_j+q_{j-1},
 \end{aligned}
\]
because $n_{v_{j-1}}-n_{v_j}n_{v_{j-1}}=E_{v_j}n_{v_{j-1}}\ge0$; the
other channels targeting $v_j$ contribute nonpositive terms. Integrating
with $q_j(0)\le1$ and inducting on $j$,
\[
 q_j(t)\le e^{-t}\sum_{\ell=0}^{j}\frac{t^\ell}{\ell!},
 \qquad 0\le j\le m .
\]
Hence
$q_x^\eta(t)\le e^{-t}\sum_{\ell\le m}2^\ell(t/2)^\ell/\ell!
\le2^me^{-t/2}\le2^{2R}e^{-t/2}$. Together with $q_x^\eta\le1$ and
$q_x^\eta(0)=1$, this proves Eq.~\eqref{eq:wang-basis-decay}.
\end{proof}

\begin{proof}[Proof of Proposition~\ref{prop:wangfast}]
Lemma~\ref{lem:wang-source} gives Eq.~\eqref{eq:localdecay} with
$C=2^{2R}$ and $c=1/2$, uniformly in the basis configuration and the
site, and Lemma~\ref{lem:localdecay} gives
Eq.~\eqref{eq:wang-rapid-bound}.
\end{proof}

\subsection{The slow branch}
\label{app:wang-slow}

\begin{proof}[Proof of Proposition~\ref{prop:wangslow}, final step]
The proof in Sec.~\ref{sec:wang} establishes
Eq.~\eqref{eq:lightcone-hyp} with $\Delta=4$, with $S$ the set of
boundary sites of the square. Choose a central site $x$ and
$r=\lfloor L/4\rfloor$, so that $\operatorname{dist}(x,S)\ge r$,
$r\ge L/8$, and $r\ge2$ for $L\ge8$. At $t_0=L/(64e)$,
Lemma~\ref{lem:lightcone} and $r!\ge(r/e)^r$ give
\[
 a_x(t_0)\le\frac{(4t_0)^r}{r!}\le\Bigl(\frac{4et_0}{r}\Bigr)^r
 \le2^{-r}\le\frac14 ,
\]
so $d_L(t_0)\ge1-a_x(t_0)\ge3/4$ by Eq.~\eqref{eq:singlesite}. Since
$d_L$ is nonincreasing, it cannot reach $1/4$ before $t_0$, which is
Eq.~\eqref{eq:wang-slow-mixing-time}.
\end{proof}

\section{Proofs for the one-dimensional construction}
\label{app:word}

\subsection{Padded rewriting certificates}
\label{app:wordcertificate}

Let $\ev(\omega)=e$, and let $m=\abs\omega$. By
Eq.~\eqref{eq:word-finite-certificate}, there is a finite sequence of
insertions and deletions that takes $\omega$ to the empty word, and its
intermediate words have a finite maximal length. Represent unused cells
by the blank $0$. Exchanging $a0$ and $0a$ moves blanks without changing
the order of the letters; replacing a relator or an inverse pair by
blanks realizes a deletion, and the reverse rule realizes an insertion.
With enough blanks, the whole sequence is therefore realized on a padded
interval of some length $\ell\ge\max\{1,m\}$,
\begin{equation}
 \omega0^{\ell-m}=w^{(0)}\to w^{(1)}\to\cdots\to w^{(S_\omega)}=0^\ell,
 \label{eq:paddedcertificate}
\end{equation}
where every arrow is one rule of Eq.~\eqref{eq:wordrewrite} and every
$w^{(j)}$ lies in $(\Sigma\sqcup\{0\})^\ell$. The numbers $\ell$ and
$S_\omega$ are witnesses for the identity branch, not parameters of the
construction. In general no computable bound on $\ell$ exists;
otherwise an exhaustive search would decide the word problem.

\subsection{A finite local route}
\label{app:wordroute}

\begin{proof}[Proof of Lemma~\ref{lem:word-route}]
Fix a padded certificate as in Eq.~\eqref{eq:paddedcertificate}, and set
$\ell_\omega=\ell+2$ and $K_\omega=S_\omega+3\ell_\omega$. Let $a_0$ be a
configuration on $I_x$ with $(a_0)_x\ne F$. If $I_x$ contains an $F$,
propagate it to $x$ in at most $\ell_\omega-1$ steps. If $I_x$ contains
no $F$ but has fewer than $\ell_\omega$ sites, it ends at the physical
endpoint $N$; erase that endpoint and propagate to the left. Otherwise,
initialize $L\omega R$ at $x$ (unless it is already present), move $R$
to the right $\ell-m$ times, apply the $S_\omega$ rewrites, move $R$ to
the left through the $\ell$ blanks, and apply $LR\to FF$:
\[
 L\omega0^{\ell-m}R\to L0^\ell R\to LR0^\ell\to FF0^\ell .
\]
Each step is enabled whatever the other symbols in $I_x$ are, the left
tag stays at $x$ throughout, and the number of steps is at most
$S_\omega+2\ell-m+2\le K_\omega$.
\end{proof}

This is one selected sequence for each starting configuration. It does
not require the other channels to be absent, and it does not imply
arrival at $F$ at a deterministic time; it only provides the positive
weight of Lemma~\ref{lem:pathweight}.

\subsection{Rate bounds for the identity branch}
\label{app:localcertificate}

We give the constants $\Lambda_\omega$ and $\beta_\omega$ used in the
proof of Proposition~\ref{prop:wordfast}. Let $I=I_x$, with $\ell_\omega$
and $K_\omega$ from Lemma~\ref{lem:word-route}, and let $r_\omega$ be the
interaction range. At a fixed starting position and for a fixed
configuration, at most one initialization is enabled. The relators
contribute at most $2s$ enabled channels, since for each relator and
sign either the insertion or the deletion is enabled, but not both.
Inverse pairs contribute at most $\abs\Sigma$, and blank exchange,
growth, return, completion, and propagation at most one each. Hence the
constants
\begin{equation}
 C_0=2s+\abs\Sigma+6,\quad
 \Lambda_\omega=C_0\ell_\omega+2,\quad
 \beta_\omega=2C_0(r_\omega-1)
 \label{eq:rates}
\end{equation}
suffice: the total exit rate of the channels inside $I$, including the
at most two endpoint erasures, is at most $\Lambda_\omega$, and that of
the channels crossing the boundary of $I$, whose left ends lie in a set
of at most $2(r_\omega-1)$ positions, is at most $\beta_\omega$. Enabled
channels are counted with multiplicity, not as distinct targets.

\subsection{The separator invariant}
\label{app:tags}

We complete the proof of Lemma~\ref{lem:tag}, in a form that also covers
the controller of Sec.~\ref{sec:layout}. Let $\mathcal Z$ be a set of
\emph{inert separator} symbols: $\mathcal Z=\{F\}$ in Sec.~\ref{sec:word}
and $\mathcal Z=\{X\}$ in Sec.~\ref{sec:layout}. Call the sites carrying
$L$, $R$, or a symbol in $\mathcal Z$ \emph{separators}. A workspace
$LvR$, $v\in(\Sigma\sqcup\{0\})^*$, as in the proof of
Lemma~\ref{lem:tag}, is the same as a pair of consecutive separators of
types $(L,R)$; we also call it an intact $L$--$R$ interval, and its value
is $\ev(v)$.

\begin{lemma}[Separator invariant]
\label{lem:separator}
Consider any finite sequence of the following updates: (a) the rewriting
rules of Eq.~\eqref{eq:wordrewrite}; (b) initialization, which replaces
a block that contains no $F$ by $L\omega R$; (c) growth $Rb\to0R$ with
$b\ne F$; (d) return $0R\to R0$; (e) replacement of one symbol, or of an
adjacent pair $LR$, by symbols in $\mathcal Z$. If every intact interval
of the initial configuration has value $\ev(\omega)$, the same holds
after the sequence.
\end{lemma}

\begin{proof}
We check that each update preserves the claim.
(a) Rewriting acts only on letters and blanks, has no separator in its
support, and preserves the value of the interval that it modifies.
(b) Initialization may remove several old tags, but it inserts a new $L$
and a new $R$. If $s_-$ and $s_+$ are the nearest surviving separators
on the left and on the right, the only new consecutive pairs are
$(s_-,L)$, $(L,R)$, and $(R,s_+)$. The middle pair has value
$\ev(\omega)$, and neither outer pair has type $(L,R)$. An old intact
interval crossed by the initialization is destroyed, not joined to
another.
(c) If $b$ is a letter or a blank, the separator preceding the moving
$R$ is unchanged, and its interval gains a trailing blank. If $b$ is a
separator, the two consecutive separators $(R,b)$ are replaced by a
single $R$ at the right site. The separator preceding the surviving $R$
is that of the old $R$, so its interval only gains a blank, and the pair
to its right starts with $R$, so it is not intact. Intervals are
discarded, never joined.
(d) The return crosses only a blank, keeps the order of the separators,
and removes a trailing blank.
(e) A symbol in $\mathcal Z$ is a separator of neither type $L$ nor $R$.
Replacing a letter or a blank splits an interval into pairs that involve
the new separator; replacing a tag changes the type of an existing
separator; replacing $LR$ removes an interval with empty interior. None
of these creates a new pair of type $(L,R)$.
\end{proof}

\begin{proof}[Proof of Lemma~\ref{lem:tag}, completed]
Every rule of Eq.~\eqref{eq:word-generator} is of type (a)--(e) with
$\mathcal Z=\{F\}$: completion replaces $LR$, and endpoint erasure and
propagation replace one symbol by $F$. The configuration $0^N$ has no
separators. By Lemma~\ref{lem:separator}, every workspace of every
configuration reachable from $0^N$ has value $\ev(\omega)\ne e$. In
particular, no reachable configuration contains $L0R$ or $LR$, which
completes the argument given in Sec.~\ref{sec:word}.

To pass to the continuous-time evolution, note that the span of the
reachable configurations is invariant under $G_N$, and hence under
$e^{tG_N}$ by the power series in Lemma~\ref{lem:metzler}(i). Starting
from $0^N$, every unreachable configuration, in particular every
configuration that contains $LR$, has weight exactly zero at all times.
The argument does not assign identities to tags and does not assume that
different attempts are independent.
\end{proof}

The growth rule is essential. A shortcut $RL\to00$ would join two
workspaces: in $\langle a\mid a^2\rangle$ with $\omega=a$, it would give
$LaRLaR\to La00aR$, whose interior has value $a^2=e$. With the growth
rule, the same collision gives
$LaRLaR\to La0RaR\to La00RR\to La000R$, and the surviving interior still
has value $a$.

\subsection{The nonidentity branch}
\label{app:wordslow}

\begin{proof}[Proof of Proposition~\ref{prop:wordslow}]
Let $\rho_t=\Phi_{N,t}(\ket{0^N}\bra{0^N})$. It is diagonal and
supported on configurations reachable from $0^N$, and by
Lemma~\ref{lem:tag} completion never acts. A new $F$ therefore arises
only by endpoint erasure or by propagation from a neighboring $F$, and
all other rules keep the set of $F$ sites fixed. By induction, the $F$
sites of every reachable configuration form a prefix and a suffix of the
chain, either of which may be empty.

The ordinary sites thus form one interval, which $F$ can enter only at
its two ends. At each end the only creating channel is the endpoint
erasure or the propagation from the adjacent $F$, each of unit rate, and
each event adds one $F$; even when both ends target the same last site,
the total rate is at most two. With $A_F=\sum_xE_x$,
\[
 \frac{d}{dt}\sum_xa_x(t)=\Tr[\Lcal_N^*(A_F)\rho_t]\le2 ,
\]
where the bound uses that $\rho_t$ is supported on reachable
configurations. Since $a_x(0)=0$, this gives $\sum_xa_x(t)\le2t$. The
observable $M_N=N^{-1}\sum_xn_x$ satisfies $0\le M_N\le I$ and
$\Tr(M_NP_F)=0$, so
\[
 d_N(t)\ge\Tr[M_N(\rho_t-P_F)]
 =1-\frac1N\sum_xa_x(t)\ge1-\frac{2t}{N} ,
\]
which is Eq.~\eqref{eq:word-distance-lower}. For
$t<(1-\varepsilon)N/2$ the right-hand side exceeds $\varepsilon$, which
proves Eq.~\eqref{eq:word-slow-mixing-time}.
\end{proof}

Compared with Lemma~\ref{lem:lightcone}, which gives
$t_{\rm mix}^{(N)}(1/4)\ge cN$ with a smaller constant, the
prefix--suffix structure gives the sharper constant: at most two erasure
fronts are active.

\section{Quantum Wasserstein costs and update matrices}
\label{app:wasserstein}

We prove Lemmas~\ref{lem:telescope}, \ref{lem:localupdate},
and~\ref{lem:updatematrix}, with the plans of Eq.~\eqref{eq:plan}.
Lemma~\ref{lem:wcontract} and Proposition~\ref{prop:localstable} are
proved in Sec.~\ref{sec:wasserstein}. All statements are at a fixed
finite system size; no estimate uniform in the size is needed for the
limits taken below.

\paragraph*{Telescoping.}
Let $\mathcal E_k(Y)=\sigma_k\otimes\Tr_kY$ be replacement maps with
fixed states $\sigma_k$; they are commuting idempotent CPTP maps. For an
ordered set $Z$ of sites, write
$\mathcal E_Z=\prod_{k\in Z}\mathcal E_k$. If $\delta$ is Hermitian with
$\Tr_Z\delta=0$, then
$\mathcal E_Z\delta=\bigotimes_{k\in Z}\sigma_k\otimes\Tr_Z\delta=0$, and
the sum telescopes:
\begin{equation}
 \delta=\sum_{j\in Z}\delta_j,\qquad
 \delta_j=(\id-\mathcal E_j)\prod_{k\in Z,\,k<j}\mathcal E_k\,\delta .
 \label{eq:telescope}
\end{equation}
Each $\delta_j$ is Hermitian with $\Tr_j\delta_j=0$, since
$\mathcal E_j(\id-\mathcal E_j)=0$. CPTP maps do not increase the trace
norm of Hermitian operators, so $\norm{\delta_j}_1\le2\norm\delta_1$.
Thus $\delta$ has a plan with pieces only on the sites of $Z$, each of
cost at most $2\norm\delta_1$.

\begin{proof}[Proof of Lemma~\ref{lem:telescope}]
The lower bound is the triangle inequality. For the upper bound, apply
Eq.~\eqref{eq:telescope} with $Z$ the whole system: a traceless $Y$ has a
plan with $N$ pieces of cost at most $2\norm Y_1$ each.
\end{proof}

\begin{proof}[Proof of Lemma~\ref{lem:localupdate}]
Let $Y=\sum_iY_i$ be a plan. For $i\notin Z$, keep $e^{h\mathcal A_Z}Y_i$
at site $i$: the map $e^{h\mathcal A_Z}$ acts on other sites, so the
piece remains traceless on $i$, and its trace norm does not increase.
For $i\in Z$, write $e^{h\mathcal A_Z}Y_i=Y_i+\delta_i$ with
\[
 \delta_i=\int_0^he^{u\mathcal A_Z}\mathcal A_Z(Y_i)\,du,\qquad
 \norm{\delta_i}_1\le h\norm{\mathcal A_Z}_\diamond\norm{Y_i}_1 .
\]
The local evolution is trace preserving on $Z$, so $\Tr_Z\delta_i=0$,
although $e^{h\mathcal A_Z}-\id$ is not a channel. Keep $Y_i$ at site
$i$, and distribute $\delta_i$ over the sites of $Z$ by
Eq.~\eqref{eq:telescope}. The new piece at $j\in Z$ has cost at most
$2\norm{\delta_i}_1\le2h\norm{\mathcal A_Z}_\diamond\norm{Y_i}_1$.
Summing over $i$ gives $y\le(I+hB_Z)x$.
\end{proof}

\begin{proof}[Proof of Lemma~\ref{lem:updatematrix}]
Take $h=t/n$ and apply Lemma~\ref{lem:localupdate}, or
Eq.~\eqref{eq:resetupdate} for a reset, to each factor of the Lie product
$(\prod_Ze^{h\mathcal A_Z})^n$. For small $h$, every one-step matrix is
nonnegative, so componentwise bounds can be composed. The operator
$(\prod_Ze^{h\mathcal A_Z})^nY$ therefore has a plan with cost vector at
most $M_h^nx$, where $M_h=I+hQ+O(h^2)$ is the product of the one-step
matrices. At fixed size there are finitely many factors, so
$M_{t/n}^n\to e^{tQ}$, and the Lie product converges to $e^{t\Lcal}Y$.
The pieces of these plans are bounded, since their costs are. A
convergent subsequence gives pieces that are traceless on their sites,
sum to $e^{t\Lcal}Y$, and have costs bounded by $e^{tQ}x$.

For the weighted bound, let $z(t)=e^{tQ}x\ge0$. Then
\[
 \frac{d}{dt}\sum_iw_iz_i
 =\sum_i\Bigl(\sum_jw_jQ_{ji}\Bigr)z_i
 \le c\sum_iw_iz_i ,
\]
and integration gives the claim.
\end{proof}

\noindent The same proofs apply to the two-type plans of
Eq.~\eqref{eq:twotype}, with the telescoping of
Eq.~\eqref{eq:st-two-type-increment} in place of
Eq.~\eqref{eq:telescope}; this is the product-limit argument used in the
proof of Lemma~\ref{lem:st-plans}.

\section{Replicated cascade modules}
\label{app:cascade}
\label{app:replicas}

\begin{proof}[Proof of Lemma~\ref{lem:replicas}]
(i) Let $V=\sum_aV_{m_a}$, with the weighted occupation $V_m$ of the
proof of Proposition~\ref{prop:cascade} on each module. Each
$\mathcal C_{m_a}^*$ acts only on its own module, so
Eq.~\eqref{eq:weighted} gives $\mathcal C^*(V)\le-\tfrac12V$. Every
nonvacuum configuration contains an excitation of weight at least one,
so $I-P_0\le V$, and $\norm V_\infty=\Xi$. Hence
$\Tr(V\rho_t)\le e^{-t/2}\Xi$, and Eq.~\eqref{eq:purebridge}, with $P_0$
in place of $P_F$, gives
$\tfrac12\norm{\rho_t-P_0}_1\le\sqrt{\Tr(V\rho_t)}\le\sqrt\Xi\,e^{-t/4}$.
The estimate uses only operator inequalities, so it holds for states
entangled between modules.

(ii) The modules evolve independently, and the modules without feedback
stay in their vacuum. By Eq.~\eqref{eq:feedbackstate}, the state at time
$t$ is the product, over the $B$ selected modules, of
$e^{-2g_mt}\ket v\bra v+(1-e^{-2g_mt})P_0$, tensored with the vacuum. It
has weight $c=(1-e^{-2g_mt})^B$ on the global vacuum, and the rest is a
positive operator orthogonal to it. Its trace distance from $P_0$ is
therefore exactly $1-c$, which is Eq.~\eqref{eq:replicas-general}. At
$t_*$, Eq.~\eqref{eq:slowrate} gives $2g_mt_*\le\tfrac12\log B$, so
$e^{-2g_mt_*}\ge B^{-1/2}$ and $(1-B^{-1/2})^B\le e^{-\sqrt B}$.
\end{proof}

\section{Proofs for the word-controlled construction}
\label{app:controlled}

The proofs for the word-controlled construction are given in
Sec.~\ref{sec:stability}, except for the two below. Signal observables
are tensored with $I_{\rm c}$ when they are regarded as operators on the
full system.

\subsection{The weighted signal occupation}
\label{app:st-signal}

We use the path labels of the proof of Lemma~\ref{lem:st-triangular}:
$(a,j)$ is the qubit at position $j$ of path $a$, a path has length
$m_a$, and a bond $b=(a,j)$, $j<m_a$, joins positions $j$ and $j+1$, with
open-bond projector $O_b$ and $T_b=s_{a,j}^\dagger s_{a,j+1}$. Put
$C_b=T_b+T_b^\dagger$.

\paragraph*{A local adjoint identity.}
Let $A$ be a diagonal controller operator. The signal terms of
Eq.~\eqref{eq:st-controlled-bond} contain the controller only through the
diagonal projections $O_b$ and $D_b=I_{\rm c}-O_b$, which commute with
$A$. On a bond, the open part acts on $n_{a,j}$ as the cascade of
Eq.~\eqref{eq:cascade_directionality} and the cut part as two losses,
while the fixed path-end losses and the isolated losses act as in
$\mathcal C_m$. Evaluating the adjoint term by term therefore gives
\begin{equation}
 (\Lcal_N^\omega)^*(A\otimes n_{a,j})
 =(\mathcal K^\omega)^*(A)\otimes n_{a,j}
 -2A\otimes n_{a,j}+AO_b\otimes C_b ,
 \label{eq:st-adjoint-n}
\end{equation}
with $b=(a,j)$, where the last term is absent at $j=m_a$ and for
isolated qubits. The bond before position $j$ contributes $-A\otimes
n_{a,j}$ whether it is open or cut, since its coherent and dissipative
cross terms cancel; at $j=1$ the fixed path-end loss takes its place. The
bond after position $j$ contributes $-A\otimes n_{a,j}+AO_b\otimes C_b$;
at $j=m_a$ the fixed path-end loss takes its place. With $A=\Pi_\eta$,
Eq.~\eqref{eq:st-adjoint-n} is the identity used in the proof of
Lemma~\ref{lem:st-joint}.

\begin{proof}[Proof of Lemma~\ref{lem:st-weight}]
Take $A=I_{\rm c}$ in Eq.~\eqref{eq:st-adjoint-n}; then
$(\mathcal K^\omega)^*(I_{\rm c})=0$. Since
$(s_{a,j}-s_{a,j+1})^\dagger(s_{a,j}-s_{a,j+1})
=n_{a,j}+n_{a,j+1}-C_b\ge0$ and $0\le O_b\le I_{\rm c}$,
\[
 O_b\otimes C_b\le O_b\otimes(n_{a,j}+n_{a,j+1})
 \le I_{\rm c}\otimes(n_{a,j}+n_{a,j+1}) .
\]
With $n_{a,m_a+1}:=0$, this gives
$(\Lcal_N^\omega)^*(n_{a,j})\le-n_{a,j}+n_{a,j+1}$. Multiplying by
$2^{j-1}$ and summing,
\[
 \begin{aligned}
 (\Lcal_N^\omega)^*(V)
 &\le\sum_a\sum_j2^{j-1}(-n_{a,j}+n_{a,j+1})\\
 &=-\tfrac12V-\tfrac12\sum_an_{a,1}\le-\tfrac12V .
 \end{aligned}
\]
Every nonvacuum signal configuration contains an excitation, and all
weights in $V$ are at least one, so
$I-P\le I_{\rm c}\otimes\sum_{a,j}n_{a,j}\le V$. Finally,
$\norm V_\infty=\sum_a(2^{m_a}-1)\le2N^2$: there are at most $2N$ paths,
and every path has $2^{m_a}\le\sqrt N$ by Eq.~\eqref{eq:replicacount}.
\end{proof}

\subsection{Local signal relaxation}
\label{app:st-blockrow}

\begin{proof}[Proof of Proposition~\ref{prop:st-local-signal}]
By Lemma~\ref{lem:st-blockrow} and the semigroup property,
\[
 \norm{e^{t\mathsf Q_N}}_{\infty,1}
 \le\theta_\omega^{\lfloor t/2\rfloor}
 \le\theta_\omega^{-1}e^{-c_\omega t},
 \qquad c_\omega=-\tfrac12\log\theta_\omega .
\]
For a density matrix $\rho$, every block of $\mathbf p(0)$ has sum
$\Tr(n_j\rho)\le1$, so $\norm{\mathbf p(0)}_{\infty,1}\le1$, and
Lemma~\ref{lem:st-joint} gives
$\Tr(n_j\rho_t)=\sum_\eta p_j(\eta,t)\le\theta_\omega^{-1}e^{-c_\omega t}$.
At each site, $n_i^{\rm s}\le n_{a_i}+n_{b_i}$, where $a_i,b_i$ are the
two signal qubits of site $i$, so
$\Tr[n_i^{\rm s}T_t(\rho)]\le2\theta_\omega^{-1}e^{-c_\omega t}$ for every
density matrix. This is Eq.~\eqref{eq:st-local-signal} with
$C_\omega=2/\theta_\omega$.
\end{proof}

\bibliography{reference}

\end{document}